\documentclass[a4paper, 11pt]{article}
\usepackage{jheppub}

\usepackage{wrapfig}

\hypersetup{
    colorlinks=true,
    linkcolor=blue,
    citecolor=cyan,
    urlcolor=blue,
    }
    
\usepackage{amsthm}
\usepackage{bm}
\usepackage{multirow,booktabs}
\usepackage{longtable} 
\usepackage[table,svgnames]{xcolor}
\usepackage{enumitem}
\usepackage{mathrsfs}
\usepackage{slashed}
\usepackage{mathtools}
\usepackage{bbm}

\edef\restoreparindent{\parindent=\the\parindent\relax}
\usepackage{parskip}
\restoreparindent
\usepackage{placeins}

\renewcommand{\arraystretch}{1.6}
\usepackage{array}
\usepackage{tabularx}

\usepackage{tikz}
\usepackage{tikz-3dplot}
\usetikzlibrary{arrows,arrows.meta,intersections, calc,positioning,decorations.pathreplacing,decorations.pathmorphing,shapes}
\usetikzlibrary{patterns}
\usetikzlibrary{decorations.markings}
\tikzset{
  scalar/.style={draw=black, line width=0.4pt},
  vertex/.style={circle, fill=black, inner sep=0pt, minimum size=3.5pt},
  defect line/.style={draw=black, line width=1.1pt}
}

\def\i{{\rm i}}
\def\d{{\rm d}}

\def\CD{\mathcal{D}}

\def\CI{\mathcal{I}}

\def\CO{\mathcal{O}}

\def\CS{\mathcal{S}}
\def\CT{\mathcal{T}}

\def\BR{\mathbb{R}}
\def\BS{\mathbb{S}}

\def\BZ{\mathbb{Z}}

\def\sfs{\mathsf{S}}
\def\hO{\hat{\mathcal{O}}}
\def\hD{\hat{\Delta}}

\def\hV{\hat{\mathcal{V}}}

\def\hW{\hat{\mathcal{W}}}

\def\ha{\hat{a}}
\def\hb{\hat{b}}

\newcommand{\hphi}{\hat\phi}
\newcommand{\hatt}{\hat t}

\def\SO{\mathrm{SO}}

\def\O{\mathrm{O}}

\def\SP{{\sf{P}}}

\usepackage{lmodern} 
\usepackage{physics}  
\usepackage{subcaption} 
\usepackage{caption}    
\usepackage{tabularx} 

\title{Line and surface defects in the interacting $\O(N)$ model at finite temperature}
\author{Yucheng Li,}
\author{Haruki Nakayama}
\author{and Tatsuma Nishioka}

\affiliation{Department of Physics, The University of Osaka,\\
Machikaneyama-Cho 1-1, Toyonaka 560-0043, Japan}

\preprint{OU-HET-1346}

\abstract{
We consider the interacting $\O(N)$ model with a line defect or a surface defect in $d=4-\epsilon$ dimensions.
The model has non-trivial fixed points for both the bulk and defect couplings, where it becomes a defect conformal field theory (DCFT).
We place these DCFTs on the thermal manifold $\BS^1 \times \BR^{d-1}$, and calculate the thermal one-point functions of the bulk and defect operators to order $\epsilon$.
To this end, we remove the infrared divergences by resummation and resolve the mixing of the defect operators.
In the high-temperature limit, the defect-induced parts of the bulk one-point functions decay exponentially as the distance to the defect increases, as expected from the thermal mass gap.
For the line defect with $N=1$, we interpolate between the $\epsilon$-expansion and the exact results in the $d=2$ Ising model to estimate the conformal dimensions of the low-lying defect primaries in $d=3$.
We find that the estimated value for the second-lowest scalar primary is in good agreement with those obtained by other methods.
For the surface defect, which becomes an interface in $d=3$, we test the conjecture that the theory factorizes into two boundary CFTs by extrapolating our results to $\epsilon=1$.
We find that the conformal dimensions of the interface operators are consistent with the conjecture and provide further evidence for it.
}

\begin{document}

\maketitle

\section{Introduction}
A conformal field theory (CFT) is characterized by the spectrum and the operator product expansion (OPE) coefficients of local operators (see \cite{Rychkov:2016iqz,Simmons-Duffin:2016gjk,Poland:2018epd} for reviews).
While these data remain fundamental even at finite temperature, they are not sufficient to determine the correlation functions.
Since a part of the conformal symmetry is broken at finite temperature, the one-point functions of local operators can be non-vanishing, providing additional data of CFTs \cite{El-Showk:2011yvt,Iliesiu:2018fao}.
These data are subject to the KMS condition and have been explored by the thermal bootstrap \cite{Iliesiu:2018fao,Iliesiu:2018zlz,Petkou:2018ynm,Marchetto:2023xap,Barrat:2024fwq,Barrat:2025nvu}.
In the presence of a conformal defect, which preserves a part of the conformal symmetry, the local operators on the defect can also have non-vanishing thermal one-point functions while those of the bulk operators depend on the position relative to the defect.
These functions capture the response of the defect to temperature and provide a new set of data for defect CFTs (DCFTs).
Their forms are still constrained by the residual symmetry \cite{Barrat:2024aoa,Li:2026udh,Artico:2026rye} up to coefficients and functions of dimensionless ratios, which depend on the details of the theory.

In our previous work \cite{Li:2026udh}, we calculated the thermal DCFT data in several models with free bulk theories (see also the independent work \cite{Artico:2026rye}).
The aim of this paper is to determine these data in the interacting $\O(N)$ model in $d=4-\epsilon$ dimensions with a line defect or a surface defect.
In the presence of boundaries, the thermal and finite-size effects were examined in \cite{Krech:1992zz,Diehl:2006mz} and more recently in \cite{Diatlyk:2024zkk,Chowdhury:2026zvl}.
For the line defect, the thermal one-point coefficients have been calculated only for the lowest few defect operators \cite{Barrat:2024aoa,Barrat:2026ozj}.
We extend these results to higher order in the $\epsilon$-expansion and to defect operators with larger conformal dimensions.
For the surface defect, we obtain the thermal DCFT data, which are new results to our best knowledge.

The line and surface defects we consider are defined by the localized $\phi$ and $\phi^2$ deformations, respectively.
The former breaks the global $\O(N)$ symmetry to the subgroup $\O(N-1)$, while the latter preserves the full $\O(N)$ symmetry.
These defects have been studied extensively at zero temperature, both for the line defect \cite{allais2014magneticdefectlinecritical,Parisen_Toldin_2017,Allais:2014fqa,Cuomo:2021kfm,Rodriguez-Gomez:2022gbz,Gimenez-Grau:2022czc,Gimenez-Grau:2022ebb,Bianchi:2022sbz,Nishioka:2022qmj,Hu:2023ghk,Belton:2025hbu,Girault:2025kzt} and for the surface defect \cite{Shachar:2022fqk,Trepanier:2023tvb,Raviv-Moshe:2023yvq,Giombi:2023dqs,Diatlyk:2024ngd}.
The surface defect has attracted renewed interest in three dimensions $(\epsilon = 1)$, where it becomes an interface.
It is conjectured that the theory with the interface factorizes into two copies of the boundary CFT (BCFT) with the Dirichlet (ordinary) boundary condition \cite{Bray:1977fvl,Krishnan:2023cff,Popov:2025cha} (see also \cite{Raviv-Moshe:2023yvq,deSabbata:2024xwn,Ge:2025fsm} for related works).
This conjecture is supported at zero temperature by the $\epsilon$-expansion \cite{Diatlyk:2024ngd}, and the factorization was confirmed at finite temperature when the bulk theory is free \cite{Li:2026udh}.
The thermal DCFT data obtained in this paper can be used to test the conjecture further in the interacting model.
For the interface wrapping the thermal circle, the theory is expected to factorize into two decoupled BCFTs.
Since each BCFT preserves the $\O(N)$ symmetry, the thermal one-point functions of the $\O(N)$ vectors on each boundary vanish, and so does that of their product.
In the interacting model, the $\O(N)$ singlet primary with the lowest dimension on the interface is expected to be the product of the $\O(N)$ vectors of the lowest dimension on the two boundaries \cite{Diatlyk:2024ngd}.
We test these expectations by extrapolating our results to $\epsilon = 1$.

For the models with free bulk theories in \cite{Li:2026udh}, the thermal DCFT data were obtained exactly as they are Gaussian theories.
In the interacting case, we calculate them perturbatively in the $\epsilon$-expansion, but there are two technical difficulties that arise along the way.
The first one is the infrared (IR) divergences associated with the Matsubara zero mode, which make the naive perturbative expansion invalid \cite{Dolan:1973qd,Weinberg:1974hy,Linde:1980ts}.
The IR divergences can be removed by introducing a thermal mass for the zero mode and resumming a class of Feynman diagrams appropriately \cite{Pisarski:1989,Braaten:1989mz,Braaten:1991,Parwani:1991gq,Gynther:2007bw,Laine:2016hma}.
The thermal DCFT data are then expanded in powers of $\epsilon^\frac{1}{2}$ (up to logarithms) as in the case without defects \cite{Sachdev:1997}.
The second one is the mixing of defect operators with the same quantum numbers and conformal dimensions at $\epsilon = 0$.
To fix the thermal one-point coefficients to order $\epsilon$, one must resolve the mixing by diagonalizing the anomalous dimension matrix at order $\epsilon^2$.
For this reason, we also determine the zero-temperature data of the low-lying defect primaries, including the conformal dimensions and the coefficients of the bulk-defect operator expansion (DOE).

For both line and surface defects, we obtain the thermal one-point functions of the low-lying defect primaries and a few bulk operators to order $\epsilon$.
We consider the line defect wrapping the thermal circle and the surface defect that wraps the thermal circle or is localized at a point on it.
We confirm that the low-temperature expansions of the bulk one-point functions are consistent with the DOE.
In the high-temperature limit, the defect-induced parts of the one-point functions decay exponentially as the distance to the defect increases, as expected from the theory dimensionally reduced on the thermal circle with the thermal mass gap.
This is different from the free $\O(N)$ model with the surface defect, which exhibits a power-law decay due to the massless zero mode \cite{Li:2026udh}.

As an application of these results, we estimate the conformal dimensions of the defect primaries on the line defect in $d=3$ with $N=1$ by interpolating between the $\epsilon$-expansion and the exact results in $d=2$ with the Pad\'e approximation.
We extend the analysis of the lowest operator in \cite{Cuomo:2021kfm}, and find that the estimated value for the second-lowest scalar primary is in good agreement with those obtained by the fuzzy sphere regularization \cite{Hu:2023ghk,Zhou:2023fqu} and the endpoint bootstrap \cite{Lanzetta:2025xfw}.

As another application, we examine the factorization conjecture for the surface defect at $\epsilon = 1$.
We calculate the values of the conformal dimensions, the DOE coefficients, and the thermal one-point coefficients extrapolated to $\epsilon = 1$ by the Pad\'e approximation.
Then, we compare them with those expected from two copies of the Dirichlet BCFT by using the known data from the conformal bootstrap \cite{Gliozzi:2015qsa,Gliozzi:2016cmg}, the Monte Carlo simulation \cite{PhysRevB.83.134425,Toldin:2023fny}, and the fuzzy sphere regularization \cite{Zhou:2024dbt,Dedushenko:2024nwi,Feng:2026iii}.
We find an $\O(N)$ singlet scalar primary on the interface with dimension close to three, which is expected to be the sum of the displacement operators of the two BCFTs.
We also identify a few other interface operators with the boundary operators, and find that their conformal dimensions are close to the expected values.
These results serve as further evidence for the factorization conjecture.
On the other hand, the DOE coefficients of the stress tensor and the thermal one-point coefficient of the lowest $\O(N)$ singlet on the interface deviate from the expected values.
We expect that higher-order terms in $\epsilon$ are necessary to draw a conclusion from these coefficients.

This paper is organized as follows.
Section \ref{sec:Review_DCFT} reviews the general structure of DCFTs at zero and finite temperature.
Section \ref{sec:interacting_O(N)} describes the interacting $\O(N)$ model without defects and the resummation method necessary at finite temperature.
In section \ref{ss:Op_mix}, we explain the general procedure to resolve the operator mixing in the $\epsilon$-expansion.
Sections \ref{sec:line_defect} and \ref{sec:O(N)_phi2_bulk_int} present the DCFT data at zero and finite temperature for the line and surface defects, respectively.
In section \ref{sec:interface}, we examine the factorization conjecture for the surface defect at $\epsilon = 1$.
Section \ref{sec:discussion} is devoted to discussion.
Our notation is summarized in appendix \ref{app:notation}.
In appendix \ref{app:renormalization}, we list the wave-function renormalization and the anomalous dimension matrices of the defect operators.

\section{Defect CFTs}\label{sec:Review_DCFT}
In this section, we review the general structure of defect CFTs at zero and finite temperature.
The correlation functions and the bulk-defect operator expansion have been studied systematically in the embedding space formalism \cite{Billo:2016cpy,Gadde:2016fbj,Lauria:2018klo,Kobayashi:2018okw,Guha:2018snh}, and used in the bootstrap of DCFTs \cite{Liendo:2012hy,Gaiotto:2013nva,Gliozzi:2015qsa,Lemos:2017vnx,Liendo:2019jpu}.
We only summarize the notation and definitions used in this paper, and refer to \cite{Billo:2016cpy,Li:2026udh} for details.

\subsection{DCFT data at zero temperature}

A $p$-dimensional conformal defect $\CD^{(p)}$ in a $d$-dimensional CFT preserves the subgroup $\SO(p+1,1)\times\SO(q)$ of the conformal group $\SO(d+1,1)$ with $q:= d-p$.
We use $\hat x^{\hat a}~(\hat a=0,1,\cdots,p-1)$ for the coordinates on the defect, which is located at $x_\perp^i = 0~(i=p,\cdots,d-1)$.
Our notation is summarized in appendix \ref{app:notation}.
Bulk primaries $\CO_l$ are labeled by the conformal dimension $\Delta_\CO$ and the $\SO(d)$ spin $l$ while defect primaries $\hO_{(s,j)}$ are labeled by the dimension $\hD_{\hO}$ and the transverse $\SO(q)$ spin $s$ and parallel $\SO(p)$ spin $j$.
The correlation functions in the presence of the defect are denoted by $\langle\,\cdots\,\rangle_\CD := \langle\,\cdots\,\CD^{(p)}\,\rangle/\langle\,\CD^{(p)}\,\rangle$.

\subsubsection*{Correlation functions}
For a bulk scalar primary $\CO$, the one-point function in the presence of the defect is fixed by the residual conformal symmetry up to a constant $a_\CO$:
\begin{align}\label{bulk 1-pt scalar}
    \langle\,\CO(x)\,\rangle_{\CD}
        =
            \frac{a_{\CO}}{|x_\perp|^{\Delta_\CO}} \ .
\end{align}
The one-point function of the stress tensor is also fixed up to a constant $a_T$:
\begin{align}\label{bulk 1-pt stress}
    \langle\,T^{\mu\nu}(x)\,\rangle_{\CD}
        =
            \frac{a_T}{q\,|x_\perp|^{d}}\left(\frac{q-1}{d}\,\sfs^{\mu\nu}_1 + \sfs^{\mu\nu}_2\right) \ ,
\end{align}
where $\sfs_{1,2}^{\mu\nu}$ are the tensor structures defined by
\begin{align}\label{tensor basis}
    \sfs_1^{\mu\nu}
        :=
            p\,h^{\mu\nu}_\perp-q\,h^{\mu\nu}\ ,\qquad
    \sfs_2^{\mu\nu}
        :=
            h^{\mu\nu}_\perp-q\,n^\mu n^\nu\ .
\end{align}
Here, $h^{\mu\nu}$ and $h_\perp^{\mu\nu} := \delta^{\mu\nu} - h^{\mu\nu}$ are the projectors onto the directions parallel and transverse to the defect, respectively.
Also, $n^\mu$ is the unit normal vector to the defect.

The displacement operator $\hat D^i$ is a defect primary defined by 
\begin{align}\label{eq:displacement_Ward}
    \partial_\mu T^{\mu\nu}(x)
        =
            \delta^{(q)}(x_\perp)\,\delta^\nu_i\,\hat D^i(\hat x) \ ,
\end{align}
and has the dimension $\hD_{\hat D} = p+1$.

The two-point function of a defect scalar primary $\hO$ is given by
\begin{align}\label{defect 2-pt scalar}
    \langle\,\hO(\hat x)\,\hO(0)\,\rangle_{\CD}
        =
            \frac{C_{\hO}}{|\hat x|^{2\hD_{\hO}}} \ ,
\end{align}
where $C_{\hO}$ is the two-point coefficient of $\hO$.
For a defect primary with spin, the two-point function has an additional tensor structure fixed by the residual conformal symmetry.

The two-point function of a bulk scalar primary $\CO$ and a defect scalar primary $\hO$ takes the form
\begin{align}\label{bulk-defect 2-pt scalar}
    \langle\,\CO(x)\,\hO(0)\,\rangle_{\CD}
        =
            \frac{c_{\CO\hO}}{|x_\perp|^{\Delta_\CO-\hD_{\hO}}\,\left(|\hat x|^2 + |x_\perp|^2\right)^{\hD_{\hO}}} \ .
\end{align}

\subsubsection*{Bulk-defect operator expansion}
A bulk operator can be expanded in terms of defect operators.
This is called the bulk-defect operator expansion (DOE).
The DOE of a bulk scalar primary $\CO$ takes the form:
\begin{align}\label{scalar DOE}
    \CO(x)
        =
            \frac{a_{\CO}}{|x_\perp|^{\Delta_\CO}}\,\hat{\bm{1}}
            + \sum_{\hO_{(s,0)}}\frac{b_{\CO\hO}}{|x_\perp|^{\Delta_\CO-\hD_{\hO}}}\,n_{i_1}\cdots n_{i_s}\,\hO_{(s,0)}^{i_1\cdots i_s}(\hat x)
            + \text{(descendants)} \ ,
\end{align}
where the first term is the contribution of the defect identity.
The DOE coefficient $b_{\CO\hO}$ is related to the two-point coefficient $c_{\CO\hO}$ by
\begin{align}\label{eq:DOE_bulk_defect}
    b_{\CO\hO}
        =
            \frac{c_{\CO\hO}}{C_{\hO}} \ .
\end{align}
For the stress tensor, the DOE reads
\begin{align}\label{stress_DOE}
\begin{aligned}
    T^{\mu\nu}(x)
        &=
            \frac{a_T}{q\,|x_\perp|^{d}}\left(\frac{q-1}{d}\,\sfs^{\mu\nu}_1 + \sfs^{\mu\nu}_2\right)\,\hat{\bm{1}} \\
        &\qquad
            + \sum_{\hO_{(0,0)}}\frac{1}{|x_\perp|^{d-\hD_{\hO}}}\left(b^{(1)}_{T\hO}\,\sfs^{\mu\nu}_1 + b^{(2)}_{T\hO}\,\sfs^{\mu\nu}_2\right)\hO_{(0,0)}(\hat x) \\
        &\qquad
            + \sum_{(s,j)\neq(0,0)}\,\sum_{\hO_{(s,j)}}\frac{1}{|x_\perp|^{d-\hD_{\hO}}}\left[\,\sum_{I}\,b^{(I)}_{T\hO}\,\CS^{\mu\nu}_I\,\right]\hO_{(s,j)}(\hat x)
            + \text{(descendants)} \ .
\end{aligned}
\end{align}
In the third line, only the defect primaries with $j\le 2$ appear in the expansion.
The tensor structures $\CS_I^{\mu\nu}$ and the corresponding DOE coefficients $b^{(I)}_{T\hO}$ for each $(s,j)$ are listed in table \ref{tab:stress_DOE} \cite{Li:2026udh}.

\begin{table}[t]
    \centering
    \renewcommand{\arraystretch}{1.7}
    \begin{tabular}{ccl}
        \toprule
        $(s,j)$ & defect operator & $\sum_I b^{(I)}_{T\hO}\,\CS^{\mu\nu}_I$ \\
        \midrule
        $(s\ge 1,0)$ & $\hO_{(s,0)}^{i_1\cdots i_s}$ & 
        \begin{tabular}[t]{@{}l@{}}
            $\left(b^{(1)}_{T\hO}\,\sfs_1^{\mu\nu} + b^{(2)}_{T\hO}\,\sfs_2^{\mu\nu}\right)\,n_{i_1}\cdots n_{i_s}$\\[2pt]
            $\quad + \,b^{(3)}_{T\hO}\Big(n^{(\mu}\delta^{\nu)}_{i_1}-\dfrac{h^{\mu\nu}_\perp}{q}\, n_{i_1}\Big)\,n_{i_2}\cdots n_{i_s}$\\[2pt]
            $\quad + \,b^{(4)}_{T\hO}\,\delta^\mu_{i_1}\,\delta^\nu_{i_2}\,n_{i_3}\cdots n_{i_s}$
        \end{tabular} \\[4pt]
        $(0,1)$ & $\hO_{(0,1)}^{\ha}$ & $b_{T\hO}\,n^{(\mu}\delta^{\nu)}_{\ha}$ \\
        $(s\ge 1,1)$ & $\hO_{(s,1)}^{i_1\cdots i_s,\,\ha}$ & 
        \begin{tabular}[t]{@{}l@{}}
            $b^{(1)}_{T\hO}\,\delta^{(\mu}_{\ha}n^{\nu)}\,n_{i_1}\cdots n_{i_s}$\\[2pt]
            $\quad + \,b^{(2)}_{T\hO}\,\delta^{(\mu}_{\ha}\,\delta^{\nu)}_{i_1}\,n_{i_2}\cdots n_{i_s}$
        \end{tabular} \\[4pt]
        $(s,2)$ & $\hO_{(s,2)}^{i_1\cdots i_s,\,\ha\hb}$ & $b_{T\hO}\,\delta^\mu_{\ha}\,\delta^\nu_{\hb}\,n_{i_1}\cdots n_{i_s}$ \\
        \bottomrule
    \end{tabular}
    \caption{The defect primaries with spin and the associated tensor structures that appear in the third line of the DOE \eqref{stress_DOE} of the stress tensor.
    For $(s,j)=(1,0)$, the structure with $b^{(4)}_{T\hO}$ is absent.
    The defect primary with $(s,j)=(0,1)$ has dimension $\hD_{\hO} = p+1$.}
    \label{tab:stress_DOE}
\end{table}

\subsection{DCFT data at finite temperature}
Now we place the theory on the thermal manifold $\BS^1_\beta \times \BR^{d-1}$ with the inverse temperature $\beta$.
In the absence of a defect, the thermal one-point functions of a bulk scalar primary and the stress tensor are given by \cite{Iliesiu:2018fao}
\begin{align}\label{thermal 1-pt bulk}
    \begin{aligned}
    \langle\,\CO(x)\,\rangle_\beta
        &=
            \frac{b_\CO}{\beta^{\Delta_\CO}} \ ,\\
    \langle\,T^{\mu\nu}(x)\,\rangle_\beta
        &=
            \frac{b_T}{\beta^{d}}\left(e^\mu e^\nu - \frac{\delta^{\mu\nu}}{d}\right) \ ,
    \end{aligned}
\end{align}
where $e^\mu$ is the future-pointing unit vector along the thermal circle parametrized by $\tau$.

In the presence of a defect, we represent the thermal one-point function as a sum of the bulk part and the defect-induced part:
\begin{align}\label{thermal 1-pt decomposition}
    \langle\,\CO(x)\,\rangle_{\CD,\,\beta}
        =
            \langle\,\CO(x)\,\rangle_\beta + \langle\,\CO(x)\,\rangle_{\CD,\,\beta}^{\text{def}} \ .
\end{align}
Near the defect, the thermal one-point function is obtained by taking the thermal expectation value of the DOE, while far away from the defect, it approaches the bulk part.
The descendants in the DOE do not contribute to the thermal one-point function due to the translational invariance along the defect.

In what follows, we consider two configurations of the defect, one with the defect wrapping around the thermal circle \cite{Li:2026udh,Artico:2026rye} and the other with the defect localized at a point on the thermal circle \cite{Artico:2026rye}.
Following \cite{Artico:2026rye}, we call them the wrapping and localized defects, respectively.

\subsubsection{Wrapping defect}\label{sss:wrapping}
A wrapping defect preserves the translations along the defect and $\SO(p-1)\times \SO(q)$.
For $p\ge 2$, it also preserves the rotation by $\pi$ in the plane spanned by $\tau$ and one of the spatial directions of the defect, which extends $\SO(p-1)$ to $\O(p-1)$.

\subsubsection*{Defect operators}
Defect primaries can have non-vanishing thermal one-point functions only when they have spin $s=0$ and $j$ even \cite{Li:2026udh,Artico:2026rye}:
\begin{align}\label{thermal 1-pt defect wrapping}
    \langle\,\hO_{(0,\,j)}^{\ha_1\cdots\ha_j}(\hat x)\,\rangle_{\CD,\,\beta}
        =
            \frac{\hat b_{\hO}^{\,\text{wrap}}}{\beta^{\hD_{\hO}}}\left(e^{\ha_1}\cdots e^{\ha_j} - \text{traces}\right) \ .
\end{align}
The one-point functions vanish for defect primaries with $s\ge 1$ due to the $\SO(q)$ rotational invariance, and those with odd $j$ by the rotation by $\pi$, which acts as $e^\mu \to - e^\mu$.

\subsubsection*{Bulk operators}
The defect-induced part of the thermal one-point function of a bulk operator is a function of the dimensionless parameter $z:= |x_\perp|/\beta$:
\begin{align}\label{thermal 1-pt bulk wrapping}
    \begin{aligned}
        \langle\,\CO(x)\,\rangle_{\CD,\,\beta}^{\text{def}}
            &=
                \frac{f(z)}{\beta^{\Delta_\CO}} \ , \\
        \langle\,T^{\mu\nu}(x)\,\rangle_{\CD,\,\beta}^{\text{def}}
            &=
                \frac{1}{\beta^{d}}\left[\,\sfs_1^{\mu\nu}\,F_1(z) + \sfs_2^{\mu\nu}\,F_2(z) + \sfs_3^{\mu\nu}\,F_3(z)\,\right] \ ,
    \end{aligned}
\end{align}
where we use the tensor structure $\sfs_3$ defined by
\begin{align}\label{tensor basis thermal}
    \sfs_3^{\mu\nu}
        :=
            h^{\mu\nu} - p\,e^\mu e^\nu \ .
\end{align}
With \eqref{tensor basis}, the tensors $\sfs_{i}^{\mu\nu}~(i=1,2,3)$ are traceless and orthogonal to each other for the wrapping defect.

\subsubsection*{Low-temperature expansion}
It follows from the DOEs for the scalar primary \eqref{scalar DOE} and the stress tensor \eqref{stress_DOE} that
\begin{align}\label{eq:lowT_wrapping}
    \begin{aligned}
        f(z)
            &=
                - b_\CO + \frac{a_\CO}{z^{\Delta_\CO}} + \sum_{\hO_{(0,0)}} b_{\CO\hO}\,\hat b_{\hO}^{\,\text{wrap}}\,z^{\hD_{\hO}-\Delta_\CO} \ , \\
        F_1(z)
            &=
                \frac{b_T}{p\,d} + \frac{(q-1)\,a_T}{q\,d}\,z^{-d} + \sum_{\hO_{(0,0)}} b^{(1)}_{T\hO}\,\hat b_{\hO}^{\,\text{wrap}}\,z^{\hD_{\hO}-d} \ , \\
        F_2(z)
            &=
                \frac{a_T}{q}\,z^{-d} + \sum_{\hO_{(0,0)}} b^{(2)}_{T\hO}\,\hat b_{\hO}^{\,\text{wrap}}\,z^{\hD_{\hO}-d} \ , \\
        F_3(z)
            &=
                \frac{b_T}{p} - \frac{1}{p}\sum_{\hO_{(0,2)}} b_{T\hO}\,\hat b_{\hO}^{\,\text{wrap}}\,z^{\hD_{\hO}-d} \ .
    \end{aligned}
\end{align}

\subsubsection{Localized defect}\label{sss:localized}
A localized defect is inserted at the time slice $\tau=0$ of the thermal circle and extends in $p$ spatial directions.
It breaks the translational invariance along $\tau$, and preserves the translational invariance along the defect and $\SO(p)\times \SO(q-1)$.
For $q\ge 2$, the $\SO(q-1)$ symmetry is extended to $\O(q-1)$ by the rotation by $\pi$ in the plane spanned by $\tau$ and one of the transverse spatial directions  \cite{Artico:2026rye}.
For simplicity, we only consider theories invariant under parity and time reversal, which include the models investigated in this paper.

\subsubsection*{Defect operators}
Defect primaries have non-vanishing thermal one-point functions only when they have even $s$ and $j=0$ \cite{Artico:2026rye}:
\begin{align}\label{thermal 1-pt defect localized}
    \langle\,\hO_{(s,\,0)}^{i_1\cdots i_s}(\hat x)\,\rangle_{\CD,\,\beta}
        =
            \frac{\hat b_{\hO}^{\,\text{loc}}}{\beta^{\hD_{\hO}}}\left(e^{i_1}\cdots e^{i_s} - \text{traces}\right) \ .
\end{align}
The one-point functions of the defect primaries with $j\ge 1$ vanish due to the rotational invariance of $\SO(p)$ while those with odd $s$ vanish by the rotation by $\pi$ in the plane spanned by $\tau$ and one of the transverse spatial directions, which acts as $e^\mu \to - e^\mu$.

\subsubsection*{Bulk operators}
In the localized defect configuration, the bulk thermal one-point function can have a more complicated structure in general.
Since the defect breaks the translational invariance along the time direction, the defect-induced part of the one-point function can depend on the dimensionless parameters defined by
\begin{align}\label{eq:theta_v}
        \theta
            :=
                \frac{2\,\pi\,\tau}{\beta} \ ,
        \qquad
        v
            :=
                \frac{2\,\pi\,|\vec{x}_\perp|}{\beta} \ ,
\end{align}
where by $|\vec{x}_\perp|$ we denote the distance of the operator from the defect in the transverse spatial directions.
As a result, the defect-induced part of the thermal one-point function of a bulk scalar primary takes the form
\begin{align}\label{thermal 1-pt bulk localized}
    \langle\,\CO(x)\,\rangle_{\CD,\,\beta}^{\text{def}}
        =
            \frac{f(\theta, v)}{\beta^{\Delta_\CO}} \ .
\end{align}

For bulk operators with spin, the admissible tensor structures are $e^\mu,n^\mu,h^{\mu\nu},h^{\mu\nu}_\perp$, exactly as in the wrapping defect case.
There are five symmetric tensors of rank two constructed out of these tensors, $h^{\mu\nu}$, $h_\perp^{\mu\nu}$, $n^\mu n^\nu$, $e^\mu e^\nu$, and $e^{(\mu}\,n^{\nu)}$, and they reduce to four independent structures including $\sfs_i~(i=1,2,3)$ in \eqref{thermal 1-pt bulk wrapping} by the traceless condition.\footnote{For $q=2$, the transverse directions are spanned by $e^\mu$ and $\vec{x}_\perp^{\,\mu}$, and $h_\perp^{\mu\nu}$ is a linear combination of $n^\mu n^\nu$, $e^\mu e^\nu$, and $e^{(\mu}\,n^{\nu)}$.
Thus, only three structures are independent.
In this paper, we keep $q$ arbitrary, and take the limit $q\to 2$ at the end.}
The remaining one is built from $e^{(\mu}\,n^{\nu)}$.
For the wrapping defect, it is forbidden by the rotation by $\pi$ that flips the sign of $e^\mu$ while keeping $n^\mu$ invariant.
For the localized defect, the rotation by $\pi$ maps the bulk operator from $\tau$ to $-\tau$ and $e^{(\mu}\,n^{\nu)}$ is not excluded by the symmetry.
Since $n^\mu = (\tau\, e^\mu+\vec{x}_\perp^\mu)/|x_\perp|$ with $x_\perp = (\tau, \vec{x}_\perp)$ and $e^{(\mu}\,n^{\nu)}$ is not traceless, we introduce a new tensor structure by
\begin{align}\label{tensor basis localized}
    \sfs_4^{\mu\nu}
        :=
            \frac{e^{(\mu}\,\vec{x}^{\nu)}_\perp}{|\vec{x}_\perp|} \ ,
\end{align}
which is proportional to the traceless part of $e^{(\mu}\,n^{\nu)}$ up to a linear combination of $\sfs_1$ and $\sfs_3$.
Thus, the thermal one-point function of the stress tensor takes the form:
\begin{align}\label{eq:localized thermal 1-pt of stress}
    \langle\, T^{\mu\nu}(x) \,\rangle^\text{def}_{\mathcal{D},\beta}
        =
            \frac{1}{\beta^d}\left[\,
                \sfs^{\mu\nu}_1\,F_1(\theta,v)
                +
                \sfs^{\mu\nu}_2\,F_2(\theta,v)
                +
                \sfs^{\mu\nu}_3\,F_3(\theta,v)
                +
                \sfs^{\mu\nu}_4\,F_4(\theta,v)
                \,\right] \ .
\end{align}
The tensors $\sfs_{i}^{\mu\nu}~(i=1,2,3,4)$ are traceless, but not orthogonal to each other for the localized defect.
Also, the rotation by $\pi$ implies that $F_{1,2,3}$ are even and $F_4$ is odd in $\theta$.

\subsubsection*{Low-temperature expansion}
For the localized defect, both $\theta$ and $v$ approach zero in the low-temperature limit while their ratio is kept finite.
Instead of using $\theta$ and $v$, it is convenient to introduce a new dimensionless parameter
\begin{align}\label{eq:eta}
    \eta
        :=
            n_\mu\,e^\mu 
        =
            \frac{\theta}{\sqrt{\theta^2 + v^2}} \ ,
\end{align}
and use $z$ and $\eta$ to take the low-temperature limit \cite{Artico:2026rye}.\footnote{Our notation differs from the one in \cite{Artico:2026rye}. They are related by $\theta_\text{our} = 2\,\pi\,w_\text{their}$, $v_\text{our} = 2\,\pi\,z_\text{their}$, $z_\text{our} = \varrho_\text{their}$, and $\eta_\text{our} = \eta_\text{their}$.}
It follows from the DOE for the scalar primary \eqref{scalar DOE} that
\begin{align}\label{eq:lowT_localized}
    f(\theta, v)
        =
            - b_\CO + \frac{a_\CO}{z^{\Delta_\CO}} + \sum_{\hO_{(s,0)}} b_{\CO\hO}\,\hat b_{\hO}^{\,\text{loc}}\,z^{\hD_{\hO}-\Delta_\CO}\,\SP_s(\eta) \ ,
\end{align}
where the sum is taken over the defect primaries with even $s$, and we introduce the function
\begin{align}
    \SP_s(\eta)
        :=
            n_{i_1}\cdots n_{i_s}\left(e^{i_1}\cdots e^{i_s}-\text{traces}\right)
        =
            \frac{s!}{2^s\,(\frac{q}{2}-1)_s}\,C_s^{(\frac{q}{2}-1)}(\eta) \ .
\end{align}
Here, $C_s^{(\nu)}$ is the Gegenbauer polynomial and $(a)_s$ is the Pochhammer symbol.\footnote{The function $\SP_s$ is normalized so that the coefficient of $\eta^s$ is one, and related to $\mathcal{P}_s^{(q)}$ in \cite{Artico:2026rye} by $\mathcal{P}_s^{(q)}(\eta)= \SP_s(\eta)/\SP_s(1)\,$.}
For example, $\SP_0 = 1$ and $\SP_2 = \eta^2 - 1/q$.
For the stress tensor, the DOE \eqref{stress_DOE} yields
\begin{align}\label{eq:lowT_localized_stress}
    \begin{aligned}
        F_1(\theta,v)
            &=
                \frac{b_T}{p\,d} + \frac{(q-1)\,a_T}{q\,d}\,z^{-d} + \sum_{\hO_{(0,0)}} b^{(1)}_{T\hO}\,\hat b_{\hO}^{\,\text{loc}}\,z^{\hD_{\hO}-d} \\
            &\qquad
                + \sum_{\hO_{(2,0)}} \left[\,b^{(1)}_{T\hO}\,\SP_2(\eta) - \frac{b^{(3)}_{T\hO}\,\eta^2 + b^{(4)}_{T\hO}}{p\,q}\,\right]\hat b_{\hO}^{\,\text{loc}}\,z^{\hD_{\hO}-d} + \cdots \ , \\
        F_2(\theta,v)
            &=
                \frac{a_T}{q}\,z^{-d} + \sum_{\hO_{(0,0)}} b^{(2)}_{T\hO}\,\hat b_{\hO}^{\,\text{loc}}\,z^{\hD_{\hO}-d} 
                + \sum_{\hO_{(2,0)}} \left[\,b^{(2)}_{T\hO}\,\SP_2(\eta) + \frac{b^{(3)}_{T\hO}}{q^2}\,\right]\hat b_{\hO}^{\,\text{loc}}\,z^{\hD_{\hO}-d} + \cdots \ , \\
        F_3(\theta,v)
            &=
                \frac{b_T}{p} - \frac{1}{p}\sum_{\hO_{(2,0)}} \left(b^{(3)}_{T\hO}\,\eta^2 + b^{(4)}_{T\hO}\right)\hat b_{\hO}^{\,\text{loc}}\,z^{\hD_{\hO}-d} + \cdots \ , \\
        F_4(\theta,v)
            &=
                \eta\,\sqrt{1-\eta^2}\,\sum_{\hO_{(2,0)}} b^{(3)}_{T\hO}\,\hat b_{\hO}^{\,\text{loc}}\,z^{\hD_{\hO}-d} + \cdots \ ,
    \end{aligned}
\end{align}
where we write the contributions of the defect primaries up to $s=2$.

\section{Interacting $\O(N)$ model}\label{sec:interacting_O(N)}

In this section, we consider the interacting $\O(N)$ model without defects in $d=4-\epsilon$ dimensions.
We first summarize the conformal data for the Wilson-Fisher fixed point at zero temperature in section \ref{ss:WF_fp}.
Then, we describe the resummation needed for calculating one-point functions at finite temperature in section \ref{ss:Thermal_1pt_resum}.

\subsection{Wilson-Fisher fixed point}\label{ss:WF_fp}
We consider the interacting $\O(N)$ model in $d=4-\epsilon$ dimensions:
\begin{align}\label{eq:O(N)_action}
    I_{\text{WF}}
        =
            \int \d^dx\left[\,\frac12\,(\partial\phi)^2 + \frac{\lambda_0}{4!}\,(\phi^2)^2\,\right] \ ,
\end{align}
where $\phi_A,~A=1,\cdots,N$ is the bare $\O(N)$ vector and the mass term is tuned to be zero, since we are interested in the IR fixed point obtained in dimensional regularization with the minimal subtraction scheme.
We suppress the contracted $\O(N)$ indices when no confusion arises, e.g., $\phi^2 := \phi_A\,\phi_A$ and $(\partial\phi)^2 := \partial_\mu\phi_A\,\partial^\mu\phi_A$.

The bare coupling $\lambda_0$ is related to the renormalized coupling $\lambda$ at the renormalization scale $M$ by (see e.g., \cite{Henriksson:2022rnm,Diatlyk:2024ngd})
\begin{align}\label{eq:lambda_counter}
    \begin{aligned}
        \lambda_0
            &=
                M^{\epsilon}\left(\lambda + \frac{\delta_1 \lambda}{\epsilon} + \frac{\delta_2 \lambda}{\epsilon^2} + \cdots\right) \ ,\\
                \delta_1 \lambda
            &=
                \frac{N+8}{48\,\pi^2}\,\lambda^2 - \frac{3\,N+14}{1536\,\pi^4}\,\lambda^3 + O(\lambda^4) \ , \\
        \delta_2 \lambda
            &=
                \frac{(N+8)^2}{2304\,\pi^4}\,\lambda^3 + O(\lambda^4) \ .
    \end{aligned}
\end{align}
The beta function of the coupling is
\begin{align}
    \beta_{\lambda}
        =
            -\epsilon\,\lambda + \frac{N+8}{48\,\pi^2}\,\lambda^2
            - \frac{3\,N+14}{768\,\pi^4}\,\lambda^3 + O(\lambda^4) \ ,
\end{align}
which has the Wilson-Fisher fixed point
\begin{align}\label{eq:O(N)_fixed_point}
    \lambda_\ast
        =
            \frac{48\,\pi^2}{N+8}\,\epsilon
            + \frac{144\,\pi^2\,(3\,N+14)}{(N+8)^3}\,\epsilon^2
            + O(\epsilon^3) \ .
\end{align}

At one-loop order, the bulk fundamental field $\phi_A$ is not renormalized, and is equivalent to the renormalized one $[\phi_A]$ with conformal dimension:
\begin{align}
    \Delta_{\phi}
        =
            \frac{d-2}{2} + O(\epsilon^2)
        =
            1 - \frac{\epsilon}{2} + O(\epsilon^2) \ .
\end{align}
The corresponding two-point function is
\begin{align}
    \langle\,[\phi_A](x)\,[\phi_B](0)\,\rangle
        =
            \delta_{AB}\,\frac{C_{\phi}}{|x|^{2\Delta_\phi}} \ ,
\end{align}
where the two-point coefficient $C_{\phi}$ is given in terms of the Euler–Mascheroni constant $\gamma_\text{E}$ by
\begin{align}
    C_{\phi}
        =
            \frac{1}{4\,\pi^2}\left(1 + \frac{\log(\pi\, e^{\gamma_{\text{E}}})}{2}\,\epsilon + O(\epsilon^2)\right) \ .
\end{align}
On the other hand, the bare $\O(N)$ singlet $\phi^2$ is related to the renormalized one by
\begin{align}\label{eq:Z_phi2}
    \phi^2(x)
        =
            Z_{\phi^2}\,[\phi^2](x)
    \ ,
\end{align}
where $Z_{\phi^2}$ is the wave-function renormalization
\begin{align}\label{Z_phi2}
    Z_{\phi^2}
        :=
            1 - \lambda\,\frac{(N+2)}{48\,\pi^2}\,\frac{1}{\epsilon} + O(\lambda^2) \ .
\end{align}
The anomalous dimension of $[\phi^2]$ is
\begin{align}
    \gamma_{\phi^2}
        =
            \beta_{\lambda}\frac{\partial \log Z_{\phi^2}}{\partial \lambda}
        =
            \frac{N+2}{48\,\pi^2}\,\lambda + O(\lambda^2) \ .
\end{align}
At the Wilson-Fisher fixed point $\lambda = \lambda_\ast$, the conformal dimension of $[\phi^2]$ is
\begin{align}
    \Delta_{\phi^2}
        =
            d-2+\gamma_{\phi^2}
        =
            2-\frac{6}{N+8}\,\epsilon + O(\epsilon^2) \ .
\end{align}
The corresponding two-point function is
\begin{align}
    \langle\,[\phi^2](x)\,[\phi^2](0)\,\rangle
        =
            \frac{C_{\phi^2}}{|x|^{2\Delta_{\phi^2}}} \ ,
\end{align}
where
\begin{align}
    C_{\phi^2}
        =
            \frac{N}{8\,\pi^4}\left(1 - \frac{N + 2 - 6\,\log(\pi\, e^{\gamma_{\text{E}}})}{N+8}\,\epsilon + O(\epsilon^2)\right) \ .
\end{align}

\subsection{Thermal one-point functions and resummation}\label{ss:Thermal_1pt_resum}

We put the theory on the thermal manifold $\BS^1_\beta\times \BR^{d-1}$ with the inverse temperature $\beta$.
The free propagator is
\begin{align}\label{O(N)_free_propagator}
    \langle \,\phi_A(x)\,\phi_B(y)\,\rangle_{\beta,\, \text{free}}
        =
          \delta_{AB}\,G_\beta(x-y)  \ ,
\end{align}
where $\omega_n := 2\,\pi\,n/\beta$ and
\begin{align}
    G_\beta(x)
        :=
            \frac{1}{\beta}\,
            \sum_{n\in \BZ}\,\int\frac{\d^{d-1}\vec{p}}{(2\,\pi)^{d-1}}\,\frac{e^{\i\,\omega_n\,\tau}\,e^{\i\,\vec{p}\cdot\vec{x}}}{\vec{p}^{\,2} + \omega^2_n} \ .
\end{align}
A field on the thermal circle in $d$ dimensions is equivalent to an infinite number of massive fields labeled by $n$ with mass $\omega_n$ in $d-1$ dimensions.
Among them is the Matsubara zero mode with $n=0$, which causes the IR problem as seen below.

\begin{figure}[th]
\centering
\begin{minipage}[b]{.45\linewidth}\centering
    \begin{tikzpicture}[scale=.95,line width=.8pt]
         \draw (0,.75) circle (.65);
         \fill (0,.1) circle (2pt);
         \node[below] at (0,0) {$x$};
         \path[use as bounding box] (-1,-.65) rectangle (1,2.05);
        \end{tikzpicture}\\[3pt]
        \textbf{1.}  Self-contracted free propagator
    \end{minipage}\hfill
    \begin{minipage}[b]{.45\linewidth}\centering
    \begin{tikzpicture}[line width=.8pt]
     \draw (0,.43) circle (.43);
     \draw (0,1.29) circle (.43);
     \fill (0,0) circle (2pt);
     \node[below] at (0,-.1) {$x$};
     \node[right] at (.43,.86) {$-\lambda_0$};
     \path[use as bounding box] (-1,-.65) rectangle (1,1.76);
    \end{tikzpicture}\\[3pt]
    \textbf{2.}  Leading tadpole diagram
\end{minipage}
\caption{The filled dot at
$x$ denotes the insertion of the external operator $\phi^2(x)$.}
\label{fig:naive diagrams}
\end{figure}
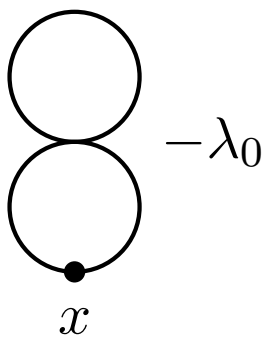

We first demonstrate the necessity of the resummation using the thermal one-point function of $\phi^2(x)$.
At zeroth order in $\lambda_0$, it is given by the first diagram in figure \ref{fig:naive diagrams}, which equals $N\,G_\beta(0)$ with
\begin{align}
    G_\beta(0)
        =
            \frac{\Gamma\left(1-\frac{\epsilon}{2}\right)\,\zeta(2-\epsilon)}{2\,\pi^{2-\frac{\epsilon}{2}}\,\beta^{2-\epsilon}}
        =
            \frac{1}{12\,\beta^{2-\epsilon}}\left(\, 1 + O(\epsilon)\,\right) \ .
\end{align}
Here, only the non-zero modes contribute as the zero-mode part has no scale and vanishes in the dimensional regularization.

At first order in $\lambda_0$, the second diagram in figure \ref{fig:naive diagrams} contributes:
\begin{align}
    - N\,\Pi_0\,\int\d^d y\,G_\beta(x-y)^2
        =
        \frac{N}{\beta}\,\sum_{n\in \BZ}
        \int \frac{\d^{d-1}\vec{p}}{(2\,\pi)^{d-1}}\,
        \frac{1}{\vec{p}^{\,2} + \omega_n^2}\,(- \Pi_0)\,\frac{1}{\vec{p}^{\,2} + \omega_n^2} \ ,
\end{align}
where $\Pi_0$ is the loop attached to the vertex
\begin{align}
    \Pi_0 
        =
            \frac{N+2}{6}\,\lambda_0\,G_\beta(0) \ .
\end{align}
Thus, adding a tadpole is equivalent to inserting the constant $-\Pi_0$ into the propagator to which it is attached.

At higher orders, there are diagrams with $k$ tadpoles inserted on the loop passing through $x$.
Summing over these diagrams with those in figure \ref{fig:naive diagrams} yields
\begin{align}\label{phi2_naive_geometric}
    \begin{aligned}
    \langle\,\phi^2(x)\,\rangle_\beta
        &\supset
             \frac{N}{\beta}\,\sum_{n\in\BZ}\,\int \frac{\d^{d-1}\vec{p}}{(2\,\pi)^{d-1}}\,
                \frac{1}{\vec{p}^{\,2}+\omega_n^2}
                \sum_{k=0}^\infty
                \left(\frac{-\Pi_0}{\vec{p}^{\,2}+\omega_n^2}\right)^k \\
        &=
            \frac{N}{\beta}\,\sum_{n\in\BZ}\,\int \frac{\d^{d-1}\vec{p}}{(2\,\pi)^{d-1}}\,
            \frac{1}{\vec{p}^{\,2} + \omega_n^2 + \Pi_0}
            \ ,
    \end{aligned}
\end{align}
where the geometric series converges for $\Pi_0 < \vec{p}^{\,2} + \omega_n^2$.
Thus the tadpoles shift the mass of the Matsubara modes.
Since $\Pi_0/\omega_n^2 = O(\lambda_0)$ for the non-zero modes, the series converges for every momentum.
On the other hand, the series for the zero mode does not converge at small momentum.
Correspondingly, the momentum integral $\int\d^{d-1}\vec{p}\,(\vec{p}^{\,2})^{-(k+1)}$ in \eqref{phi2_naive_geometric} is IR divergent for $k\ge 1$.
Hence, we should use the second line and regard $\sqrt{\Pi_0}$ as the thermal mass for the zero mode to remove the IR divergences.
Indeed, without the thermal mass, the free energy has IR divergences in the three- and four-loop diagrams that cannot be removed by renormalization \cite{Laine:2016hma,Gynther:2007bw}.

To systematically incorporate the thermal mass, we introduce a mass parameter $m_T$ for the zero mode and rewrite the Lagrangian as follows:
\begin{align}\label{eq:rearranged Lagrangian}
    \mathcal{L}
        =
            \frac{1}{2}\,\left[\,(\partial\phi)^2+m^2_T\,(\phi^{n=0})^2\,\right]
            +
            \delta\,\left[\,\frac{\lambda_0}{4!}\,(\phi^2)^2-\frac{1}{2}\,m^2_T\,(\phi^{n=0})^2\,\right] \ ,
\end{align}
where $\phi^{n=0}_A$ stands for the Matsubara zero mode, and we introduce $\delta$ to systematically keep track of the order of the perturbative expansion.
The power of $\delta$ counts the number of the couplings $\lambda_0$ and the insertion of the subtracted mass.
We set $\delta = 1$ at the end of the calculation.
The terms in the first square brackets are treated as the free part, while those in the second square brackets are regarded as the interaction terms.\footnote{It is also possible to add and subtract the induced mass term for all the Matsubara modes, as in \cite{Parwani:1991gq}.
}
With this prescription, the free propagator is given by \eqref{O(N)_free_propagator} with the replacement $\omega_0 \to m_T$.
We do not identify $m_T^2$ with $\Pi_0$ at this stage, and will show that they agree at leading order later.

\begin{figure}[th]
\centering
    \begin{tikzpicture}[scale=.95,line width=.8pt]
     \draw (0,.65) circle (.65);
     \draw[fill=white] (-.085,1.215) rectangle (.085,1.385);
     \node[above] at (0,1.39) {$m^2_T\,\delta_{n,0}$};
     \fill (0,0) circle (2pt);
     \node[below] at (0,-.1) {$x$};
     \path[use as bounding box] (-1,-.65) rectangle (1,2.05);
    \end{tikzpicture}\\[3pt]
    \textbf{3.} Subtracted mass insertion
\caption{The square dot stands for the subtracted mass term for the Matsubara zero mode.}
\label{fig:subtracted_mass}
\end{figure}
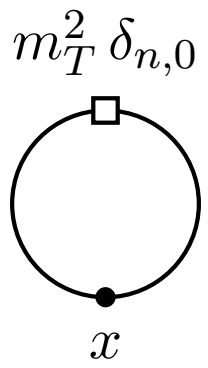

The rearranged Lagrangian \eqref{eq:rearranged Lagrangian} resums the tadpoles on every zero-mode propagator.
Once the zero mode is massive, each additional loop of the zero mode costs a factor of order $\lambda/(m_T\,\beta)$, while each additional loop of the non-zero modes costs a factor of order $\lambda$.
The former is of order $\sqrt\lambda$ for $m_T$ of order $\sqrt{\Pi_0}$.
Thus, higher-order diagrams are subleading, and no other diagrams need resummation \cite{Parwani:1991gq}.

We now calculate the thermal one-point function of $\phi^2$ with the rearranged Lagrangian \eqref{eq:rearranged Lagrangian}.
To first order in $\delta$, the two diagrams in figure \ref{fig:naive diagrams} give
\begin{align}
    \begin{aligned}
        \begin{tikzpicture}[scale=.95,line width=.8pt, baseline={([yshift=-.5ex]current bounding box.center)}]
         \draw (0,.75) circle (.65);
         \fill (0,.1) circle (2pt);
         \path[use as bounding box] (-1,-.65) rectangle (1,2.05);
        \end{tikzpicture}
            &=
                \frac{N}{\beta}\,\int \frac{\d^{d-1}\vec{p}}{(2\,\pi)^{d-1}}\left[\,\frac{1}{\vec{p}^{\,2}+m^2_T}+\sum_{n\neq0}\frac{1}{\vec{p}^{\,2}+\omega^2_n}\,\right]\\
            &=
                N\,\frac{\Gamma\left(\frac{\epsilon-1}{2}\right)}{(4\,\pi)^{\frac{3-\epsilon}{2}}}\,\left[\,
                \frac{m^{1-\epsilon}_T}{\beta}
                +
                \frac{2\,(2\,\pi)^{1-\epsilon}\,
                \zeta(\epsilon-1)}{\beta^{2-\epsilon}}
                \,\right]\ ,\\
        \begin{tikzpicture}[line width=.8pt, baseline={([yshift=1.ex]current bounding box.center)}]
         \draw (0,.43) circle (.43);
         \draw (0,1.29) circle (.43);
         \fill (0,0) circle (2pt);
         \path[use as bounding box] (-1,-.65) rectangle (1,1.76);
        \end{tikzpicture}
        &=
            -
            \lambda_0\,\frac{N+2}{6}\frac{\Gamma\left(\frac{1+\epsilon}{2}\right)}{(4\,\pi)^{\frac{3-\epsilon}{2}}}\,\left[\, \frac{1}{m^{1+\epsilon}_T\,\beta}
                + 
                \frac{2\,\zeta(1+\epsilon)}{(2\,\pi)^{1+\epsilon}}\,\beta^\epsilon\,\right]\times
            \begin{tikzpicture}[scale=.95,line width=.8pt, baseline={([yshift=-.5ex]current bounding box.center)}]
             \draw (0,.75) circle (.65);
             \fill (0,.1) circle (2pt);
             \path[use as bounding box] (-1,-.65) rectangle (1,2.05);
            \end{tikzpicture}\ ,
    \end{aligned}
\end{align}
while the diagram in figure \ref{fig:subtracted_mass} is given by
\begin{align}        
        \begin{tikzpicture}[scale=.95,line width=.8pt, baseline={([yshift=-1.ex]current bounding box.center)}]
         \draw (0,.65) circle (.65);
         \draw[fill=white] (-.085,1.215) rectangle (.085,1.385);
         \fill (0,0) circle (2pt);
         \path[use as bounding box] (-1,-.65) rectangle (1,2.05);
        \end{tikzpicture}
            =
                N\,\frac{\Gamma\left(\frac{1+\epsilon}{2}\right)}{(4\,\pi)^{\frac{3-\epsilon}{2}}}\,\frac{m^{1-\epsilon}_T}{\beta}\ .
\end{align}
The first diagram is of zeroth order in $\delta$, while the second and third diagrams are of first order.
We have set $\delta = 1$ in these expressions.
In the $\epsilon \to 0$ limit, the first and third diagrams are finite while the second one (the leading tadpole diagram) has a pole:
\begin{align}
        \langle\, \phi^2(x)\,\rangle_\beta
        =
           \left[\, 1 -
            \frac{\gamma_{\phi^2}}{\epsilon}\right]\times
            \begin{tikzpicture}[scale=.95,line width=.8pt, baseline={([yshift=-.5ex]current bounding box.center)}]
             \draw (0,.75) circle (.65);
             \fill (0,.1) circle (2pt);
             \path[use as bounding box] (-1,-.65) rectangle (1,2.05);
            \end{tikzpicture}
            +
            (\text{finite terms})
            \ .
\end{align}
This pole can be removed by multiplying by $Z_{\phi^2}^{-1}$ given in \eqref{Z_phi2} as the UV divergences are insensitive to the temperature.
The thermal one-point function of the renormalized operator becomes
\begin{align}
    \begin{aligned}
        \langle\, [\phi^2] \,\rangle_\beta
            &= 
                \frac{N}{\beta^{2-\epsilon}(\beta M)^{\gamma_{\phi^2}}}
                \Bigg[ \left( \frac{1}{12} - \frac{m_T\,\beta}{4\,\pi} \right)
                \left( 1 - \gamma_{\phi^2}\left( \frac{\pi}{m_T\,\beta} - \frac{ \log(4\,\pi\,e^{-\gamma_\text{E}})}{2} \right) \right)
                + \frac{m_T\,\beta}{8\pi} \\
            &\qquad
                + \frac{\epsilon}{12}\left( \frac{\log(\pi\,e^{\gamma_\text{E}})}{2} - \frac{\zeta'(2)}{\zeta(2)} \right)
                + \frac{\epsilon\, m_T\,\beta}{8\,\pi}\left( \log(m_T\,\beta) - 2 - \frac{\log(\pi\,e^{-\gamma_\text{E}})}{2} \right) \Bigg]
                + O(\delta^2, \lambda\,\epsilon, \epsilon^2) \ .
    \end{aligned}
\end{align}

The thermal mass $m_T$ is introduced as a free parameter to remove the IR divergence, so the one-point function should be independent of $m_T$ if the higher-order corrections are taken into account.
Following \cite{Stevenson:1981vj,Chiku:1998kd}, we fix $m_T$ by demanding that the derivative of the one-point function vanishes:
\begin{align}
    \frac{\partial \langle \,[\phi^2]\,\rangle_\beta}{\partial m_T} 
        = 
            0 \ .
\end{align}
This condition yields
\begin{align}\label{eq:thermal_mass}
    m_T^2
        =
            \lambda\,\frac{N+2}{72\,\beta^2} \left[\, 1 + O(\lambda, \epsilon\log\lambda)\, \right] \ ,
\end{align}
which agrees with $\Pi_0$ at leading order, and with the value obtained by the other methods \cite{Parwani:1991gq,Laine:2016hma}.
With this choice of $m_T$, the neglected terms of order $\delta^2$ contribute at $O(\lambda^\frac{3}{2})$.

At the Wilson-Fisher fixed point, the thermal one-point function takes the form:
\begin{align}\label{eq:bulk homogeneous phi2}
    \begin{aligned}
        \langle \,[\phi^2]\,\rangle_\beta
            =
                \frac{b_{\phi^2}}{\beta^{\Delta_{\phi^2}}\,M^{\gamma_{\phi^2}}} \ ,
    \end{aligned}
\end{align}
where
\begin{align}\label{eq:bulk homogeneous phi2 coeff}
    \begin{aligned}
    b_{\phi^2}
        =
            \frac{N}{12}&
                \left[\,1
                    - 
                    \epsilon^\frac{1}{2}\,\sqrt{\frac{6\,(N+2)}{N+8}} \right.\\
                &\qquad\left.
                    +
                    \,\epsilon\,\left(\frac{\log(\pi\,e^{\gamma_\text{E}})}{2} - \frac{\zeta'(2)}{\zeta(2)}
                    +
                    \frac{N+2}{2\,(N+8)}\left(\,\log(4\,\pi\,e^{-\gamma_\text{E}}) + 6\,\right)
                    \right)
                     \right.\\
            &\qquad\qquad \left.        
                    +
                    O\left(\epsilon^{\frac{3}{2}}\log\epsilon\right)\,
                    \right] \ .
    \end{aligned}
\end{align}

Note that this result differs from the naive calculation without resummation in two ways.
First, the term proportional to $\epsilon^\frac{1}{2}$ comes from the zero mode with the thermal mass.
It is not analytic in the coupling and cannot be obtained at any finite order of the naive perturbation theory.
Second, the term of order $\epsilon$ has the additional constant $6$ which arises from the zero mode in the tadpole diagram.

We next turn to the thermal one-point function of the stress tensor.
Using the bulk equation of motion, it is written as
\begin{align}
    T^{\mu\nu}
        =
            \partial^\mu\phi\,\partial^\nu\phi
            -
            \frac{\delta^{\mu\nu}}{4}\,(\partial\phi)^2
            +
            \left(\xi-\frac{1}{8}\right)\,\delta^{\mu\nu}(\partial^2\phi^2)
            -\xi\,\partial^\mu\partial^\nu\phi^2 \ ,
\end{align}
with $\xi := \frac{d-2}{4(d-1)}$.
The thermal one-point function of the stress tensor can be calculated with the same set of diagrams by the point-splitting method.
We find 
\begin{align}\label{eq:thermal 1-pt of homogeneous stress}
    \langle\, T^{\mu\nu}\,\rangle_\beta
        =
            \frac{b_T}{\beta^d}\,\left(e^\mu e^\nu-\frac{\delta^{\mu\nu}}{d}\right)\ ,
\end{align}
where the thermal one-point coefficient is given by
\begin{align}\label{eq:bulk homogeneous stress}
    b_T
        =
            -\frac{2\,\pi^2\,N}{45}\left[\,1 + \epsilon\,\left(\frac{\log(\pi\,e^{\gamma_\text{E} })}{2}-\frac{3}{4}-\frac{\zeta'(4)}{\zeta(4)}-\frac{5\,(N+2)}{4\,(N+8)}\,\right)\,\right]
            +
            O(\epsilon^{\frac{3}{2}})\ .
\end{align}
The contributions of the zero mode depend on $m_T$ and are of order $\epsilon^\frac{3}{2}$.
Hence, $b_T$ is independent of the choice of $m_T$ up to order $\epsilon$, and the resummation does not affect it at this order.

In the following sections, we calculate the thermal one-point functions of $[\phi^2]$ and $T^{\mu\nu}$ in the presence of defects up to order $\epsilon$.
They consist of the bulk parts given in \eqref{eq:bulk homogeneous phi2} and \eqref{eq:bulk homogeneous stress} and the defect-induced parts.
The latter and the thermal one-point functions of the defect primaries must also be calculated using the rearranged Lagrangian \eqref{eq:rearranged Lagrangian}.

\section{Operator mixing in the $\epsilon$-expansion}\label{ss:Op_mix}

Operators with the same quantum numbers and dimension at $\epsilon =0$ can mix with each other under renormalization.
In the $\O(N)$ model, the mixing happens for composite operators.
In this section, we review how to diagonalize mixing operators in perturbation theory.
The following procedure applies to both bulk and defect operators.

\subsection{General procedure}
Let $\CO_i$ $(i=1,\cdots,n)$ be a set of bare operators which mix with each other.
We denote the renormalized couplings by $g_a$.
The renormalized operators $[\CO_i]$ are defined by
\begin{align}
    \CO_i
        =
            Z_{ij}\,[\CO_j] \ ,
\end{align}
where $Z$ is the wave-function renormalization matrix
\begin{align}
    Z
        =
            {\bf 1}_n -\frac{z^{(1)}}{\epsilon}-\frac{z^{(2)}}{\epsilon} - \cdots \ ,
\end{align}
and $z^{(k)}$ is the order $k$ term in $g_a$.
Note that $z^{(2)}$ contains a term proportional to $1/\epsilon$ in addition to a term independent of $\epsilon$, so that $Z$ has a double pole at second order.

The matrix $Z$ is determined by the condition that the correlation functions of $[\CO_i]$ be finite.
The two-point functions are
\begin{align}\label{eq:G_matrix}
    G_{ij}(x)
        :=
            \langle\,[\CO_i](x)\,[\CO_j](0)\,\rangle
        =
            (Z^{-1})_{ik}\,(Z^{-1})_{jl}\,\langle\,\CO_k(x)\,\CO_l(0)\,\rangle \ ,
\end{align}
where
\begin{align}
    Z^{-1}
        =
            {\bf 1}_n + \frac{z^{(1)}}{\epsilon} + \frac{z^{(2)}}{\epsilon} + \frac{\left(z^{(1)}\right)^2}{\epsilon^2} + \cdots \ .
\end{align}
Since $G_{ij}$ is symmetric, there are $n(n+1)/2$ conditions on $z^{(k)}$ at each order $k$ in $g_a$.
These conditions are not sufficient to fix $z^{(k)}$ completely as they are not symmetric matrices in general.
For bilinear operators in $\phi_A$, one can use the three-point functions $\langle\,\phi_A\,\phi_B\,[\CO_i]\,\rangle$ as additional conditions.
The mixing with a descendant yields further constraints on $Z$.
Suppose that a linear combination $c_i\,\CO_i$ with constant coefficients $c_i$ is a descendant of another operator $\CO'$.
Let $Z_{\CO'}$ be the wave-function renormalization for $\CO'$.
Since the correlation functions of the descendant are the derivatives of those of $\CO'$, the descendant is renormalized by the same factor $Z_{\CO'}$. 
We thus find
\begin{align}\label{eq:descendant_constraint}
    c_i\,Z_{ij} = Z_{\CO'}\,c_j\ .
\end{align}
These conditions can partly replace those from the three-point functions.

The anomalous dimension matrix $\gamma$ is defined by
\begin{align}
    \gamma
        := Z^{-1}\,\frac{\d Z}{\d \log M}\ ,    
\end{align}
where the derivative is taken with the bare couplings fixed.
It follows that
\begin{align}\label{eq:anom_matrix_identity}
    \frac{\d}{\d \log M}\,[\CO_i] 
        = -\gamma_{ij}\,[\CO_j]\ .
\end{align}

Let $\kappa_a\,\epsilon$ be the mass dimension of the bare coupling $g_{0a}$, i.e., $g_{0a} = M^{\kappa_a\,\epsilon}\,(g_{a} +\cdots)$ and $\Delta^{\mathrm{cl}}_i$ be the classical dimension of $\CO_i$ in $d=4-\epsilon$ dimensions.
Then, we find
\begin{align}\label{eq:dg_dZ}
    \begin{aligned}
        \frac{\d g_a}{\d \log M}
            &= -\kappa_a\,\epsilon\,g_a + \cdots\ ,\\
        \frac{\partial Z_{ij}}{\partial \log M}
            &= \left(\Delta^{\mathrm{cl}}_i-\Delta^{\mathrm{cl}}_j\right)\,Z_{ij}\ ,
    \end{aligned}
\end{align}
where no summation is taken over $a$, $i$, and $j$.
The second relation follows from dimensional analysis.
Using \eqref{eq:anom_matrix_identity} and \eqref{eq:dg_dZ} with the finiteness of $\gamma$, we find that $\gamma$ is determined by the simple poles of $Z$ \cite{tHooft:1973mfk}:
\begin{align}\label{eq:gamma_from_z}
    \gamma_{ij}
        = \mathcal{D}_{ij}\,\left(\,z^{(1)}_{ij} + z^{(2)}_{ij}\Big|_{\epsilon^0}\,\right) + \cdots\ ,
\end{align}
where
\begin{align}
    \mathcal{D}_{ij}
        := \sum_a \kappa_a\,g_a\,\frac{\partial}{\partial g_a} - \frac{\Delta^{\mathrm{cl}}_i-\Delta^{\mathrm{cl}}_j}{\epsilon}\ ,
\end{align}
and no summation is taken over $i$ and $j$.
In the minimal subtraction scheme, $\gamma$ is independent of $\epsilon$ as a function of $g_a$, and the ellipsis in \eqref{eq:gamma_from_z} represents the terms of third and higher order in $g_a$.

At the fixed point $g_a = g_{a\ast}$, the conformal dimensions are the eigenvalues of the following matrix:
\begin{align}
    \mathbf{\Delta}
        :=
            \mathbf{\Delta}^\text{cl} + \gamma(g_\ast) \ ,
\end{align}
where $\mathbf{\Delta}^\text{cl}:= \text{diag}(\Delta_1^\text{cl}, \cdots, \Delta_n^\text{cl})$.
To diagonalize $\mathbf{\Delta}$, we introduce a new basis for the operators
\begin{align}
    [\tilde{\CO}_i]
        =
            R_{ij}\,[\CO_j] \ ,
\end{align}
where the matrix $R$ diagonalizes the dimension matrix:
\begin{align}\label{eq:RDRinv}
    R\,\mathbf{\Delta}\,R^{-1} 
        = 
            \text{diag}\left(\tilde\Delta_1,\cdots,\tilde\Delta_n\right)\ .
\end{align}
After diagonalization, $[\tilde{\CO}_i]$ has the conformal dimension $\tilde\Delta_i$.

We now diagonalize the matrix $\mathbf{\Delta}$ in the $\epsilon$-expansion.
Let $\Delta_0$ be the common dimension of $\CO_i$ at $\epsilon=0$.
Then, we expand
\begin{align}\label{eq:g_gamma_D_expansions}
    \begin{aligned}
                g_{a\ast}
            &=
                \epsilon\,g_{a,1} + \epsilon^2\,g_{a,2} + O(\epsilon^3) \ , \\
        \gamma(g_\ast)
            &=
                \epsilon\,\gamma_1 + \epsilon^2\,\gamma_2 + O(\epsilon^3) \ , \\
        R
            &=
                R_0+ \epsilon\,R_1 + O(\epsilon^2) \ , \\
        \tilde\Delta_i
            &=
                \Delta_0 + \epsilon\,a_i + \epsilon^2\,b_i + O(\epsilon^3) \ .
    \end{aligned}
\end{align}
Substituting the expansion of $g_{a\ast}$ into \eqref{eq:gamma_from_z}, we find
\begin{align}\label{eq:gamma_12}
    \begin{aligned}
        (\gamma_1)_{ij}
            &=
                \mathcal{D}_{ij}\,z^{(1)}_{ij}\,\Big|_{g_a = g_{a,1}} \ , \\
        (\gamma_2)_{ij}
            &=
                \mathcal{D}_{ij}\,\left(\,z^{(2)}_{ij}\Big|_{\epsilon^0}\,\right)\Big|_{g_a = g_{a,1}}
                +
                \mathcal{D}_{ij}\,z^{(1)}_{ij}\,\Big|_{g_a = g_{a,2}} \ ,
    \end{aligned}
\end{align}
where no summation is taken over $i$ and $j$.
Since $\Delta^\text{cl}_i$ are linear in $\epsilon$ and equal to $\Delta_0$ at $\epsilon=0$, it follows that
\begin{align}\label{eq:Delta_expansion}
    \mathbf{\Delta}
            =
                \Delta_0\,{\bf 1}_n + \epsilon\,\left(\partial_\epsilon\mathbf{\Delta}^\text{cl} + \gamma_1\right) + \epsilon^2\,\gamma_2 + O(\epsilon^3) \ .
\end{align}
With \eqref{eq:RDRinv}, \eqref{eq:g_gamma_D_expansions} and \eqref{eq:Delta_expansion}, we find at order $\epsilon$
\begin{align}\label{eq:R0_solution}
    a_i\,\delta_{ij}
        =
            \left[R_0\left(\partial_\epsilon\mathbf{\Delta}^\text{cl} + \gamma_1\right)R_0^{-1}\right]_{ij} \ ,
\end{align}
which fixes $R_0$ and $a_i$.
By assuming that $a_i$ are distinct, we also find at order $\epsilon^2$
\begin{align}\label{eq:order2_diagonalization}
    b_i\,\delta_{ij}
        =
            \left(R_0\,\gamma_2\,R_0^{-1}\right)_{ij}
            +
            (a_j-a_i)\left(R_1\,R_0^{-1}\right)_{ij} \ ,
\end{align}
whose diagonal and off-diagonal components give
\begin{align}\label{eq:R1_solution}
    b_i
        =
            \left(R_0\,\gamma_2\,R_0^{-1}\right)_{ii} \ ,
    \qquad
    \left(R_1\,R_0^{-1}\right)_{ij}
        =
            \frac{\left(R_0\,\gamma_2\,R_0^{-1}\right)_{ij}}{a_i-a_j}
    \quad (i\neq j) \ .
\end{align}

The diagonalization simplifies when the set of operators contains a descendant.
Suppose that $c_i\,\CO_i$ is a descendant of $\CO'$ with $m$ derivatives.
Then, the constraint \eqref{eq:descendant_constraint} implies that $c_i\,[\CO_i]$ is the same descendant of $[\CO']$.
It is thus one of the diagonalized operators $[\tilde\CO_i]$ with the dimension $\Delta_{\CO'}+m$, where $\Delta_{\CO'}$ is the conformal dimension of $[\CO']$.
Hence, one of the eigenvalues $\tilde\Delta_i$ is known without diagonalizing $\mathbf{\Delta}$.

In the new basis $[\tilde\CO_i]$, the two-point functions become diagonal:
\begin{align}
    \langle\,[\tilde\CO_i](x)\,[\tilde\CO_j](0)\,\rangle
        =
            \left(R\,G(x)\,R^{T}\right)_{ij}
        =
            \delta_{ij}\,\frac{C_i}{|x|^{2\tilde\Delta_i}} \ ,
\end{align}
where we suppress the tensor structures for operators with spin.\footnote{The off-diagonal components should vanish as the operators $[\tilde\CO_i]$ have different conformal dimensions.
This relation may be used as a consistency check of $R$.}
By expanding $G = G_0 + \epsilon\,G_1 + O(\epsilon^2)$ and $C_i = C_{i,0} + \epsilon\,C_{i,1} + O(\epsilon^2)$ at the fixed point and substituting into the above relation, we obtain
\begin{align}\label{eq:C_i}
    \begin{aligned}
        C_{i,0}
            &=
                |x|^{2\Delta_0}\,\left(R_0\,G_0(x)\,R_0^{T}\right)_{ii} \ , \\
        C_{i,1}
            &=
                |x|^{2\Delta_0}\,\left(R_0\,G_1(x)\,R_0^{T}\right)_{ii}
                + 2\,\Big[\left(R_1\,R_0^{-1}\right)_{ii} + a_i\,\log|x|\,\Big]\,C_{i,0} \ .
    \end{aligned}
\end{align}
Note that the right-hand sides are independent of $x$.
The logarithmic term in $C_{i,1}$ cancels the one in $G_1(x)$.

The correlation functions linear in $[\tilde\CO_i]$, such as bulk-defect two-point functions and thermal one-point functions, follow from those of $[\CO_j]$ by the rotation:
\begin{align}\label{eq:linear_rotation}
    \langle\,\cdots\,[\tilde\CO_i]\,\rangle
        =
            \big[\,(R_0)_{ij} + \epsilon\,(R_1)_{ij}\,\big]\,\langle\,\cdots\,[\CO_j]\,\rangle + O(\epsilon^2) \ .
\end{align}
At order $\epsilon$, they need $R_1$, and hence $\gamma_2$ through the relation \eqref{eq:R1_solution}.
In contrast, the two-point coefficient $C_i$ depends on $R_1$ only through the normalization of $[\tilde\CO_i]$, as seen in \eqref{eq:C_i}.

\subsection{Example}
We illustrate the diagonalization procedure for the bulk operators in the $\O(N)$ model:
\begin{align}
    \CO_1
        :=
            \partial_{\langle\mu}\phi\,\partial_{\nu\rangle}\phi \ ,
    \qquad
    \CO_2
        :=
            \phi\,\partial_{\langle\mu}\partial_{\nu\rangle}\phi \ ,
\end{align}
where the angle brackets are the traceless symmetrization of the indices.
They are the $\O(N)$ singlets of spin two and have the classical dimension $\Delta^\text{cl} = 4- \epsilon$, so there is an operator mixing between them.

We will determine $Z$ at first order in $\lambda$ from the two-point functions \eqref{eq:G_matrix} and the descendant constraint \eqref{eq:descendant_constraint}.
We denote by $\langle\,\cdots\,\rangle^{(k)}$ the term of order $\lambda^k$ in the correlation functions of the bare operators.

First, we note that $\CO_c :=2\,\CO_1 + 2\,\CO_2 = \partial_{\langle\mu}\partial_{\nu\rangle}\phi^2$ is a descendant of $\CO' = \phi^2$, so we can substitute $c_1=c_2=2$ and $Z_{\CO'} = Z_{\phi^2}$ into the descendant condition \eqref{eq:descendant_constraint} to find
\begin{align}\label{eq:example_descendant}
    Z_{11} + Z_{21}
        =
            Z_{12} + Z_{22}
        =
            Z_{\phi^2} \ ,
\end{align}
with $Z_{\phi^2}$ given in \eqref{Z_phi2}.

\begin{figure}[t]
    \centering
    \begin{tikzpicture}[line width=.8pt]
        \draw (-.9,0) circle (.9);
        \draw (.9,0) circle (.9);
        \fill (-1.8,0) circle (2pt);
        \fill (1.8,0) circle (2pt);
        \fill (0,0) circle (1.2pt);
        \node[left] at (-1.85,0) {$\CO_i(x)$};
        \node[right] at (1.85,0) {$\CO_j(0)$};
        \node[left] at (0,0) {\small $y$};
    \end{tikzpicture}
    \caption{The diagram for $\langle\,\CO_i(x)\,\CO_j(0)\,\rangle^{(1)}$.
    The two fields in each operator are contracted with the quartic vertex at $y$.}
    \label{fig:example_2pt}
\end{figure}
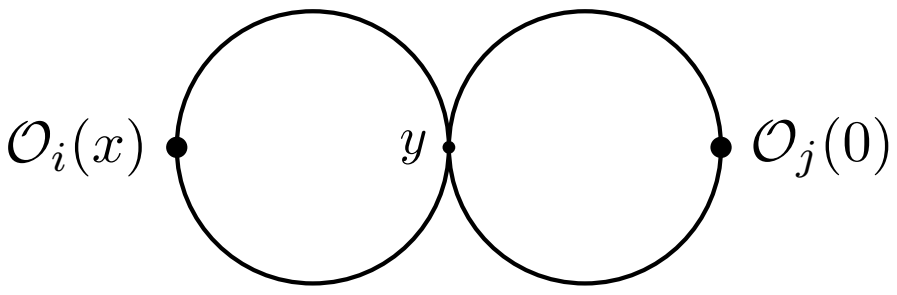

Next, we turn to the two-point functions.
Expanding \eqref{eq:G_matrix} to first order in $\lambda$, we find
\begin{align}\label{eq:example_G_expansion}
    G_{ij}
        =
            \langle\,\CO_i\,\CO_j\,\rangle^{(0)}
            +
            \langle\,\CO_i\,\CO_j\,\rangle^{(1)}
            +
            \frac{1}{\epsilon}\left[\,
                z^{(1)}_{ik}\,\langle\,\CO_k\,\CO_j\,\rangle^{(0)}
                +
                z^{(1)}_{jk}\,\langle\,\CO_i\,\CO_k\,\rangle^{(0)}
            \,\right]
            + O(\lambda^2) \ .
\end{align}
Note that the pole in $\epsilon$ must be canceled by $\langle\,\CO_i\,\CO_j\,\rangle^{(1)}$.
At first order in $\lambda$, the only non-vanishing diagram is the one in figure \ref{fig:example_2pt}.
The other contractions involve a tadpole, which vanishes for massless fields in dimensional regularization.
In the diagram, the two fields in $\CO_i(x)$ are contracted with the same point $y$.
The operator $\CO_i(x)$ then enters through the product of two free propagators with derivatives, which satisfies
\begin{align}\label{eq:example_identity}
    \begin{aligned}
        \partial_{\langle\mu}\frac{1}{|x|^{d-2}}\,\partial_{\nu\rangle}\frac{1}{|x|^{d-2}}
            &=
                \alpha_1\,\partial_{\langle\mu}\partial_{\nu\rangle}\frac{1}{|x|^{2(d-2)}} \ ,
        &\qquad
        \alpha_1
            &:=
                \frac{d-2}{4\,(d-1)} \ , \\
        \frac{1}{|x|^{d-2}}\,\partial_{\langle\mu}\partial_{\nu\rangle}\frac{1}{|x|^{d-2}}
            &=
                \alpha_2\,\partial_{\langle\mu}\partial_{\nu\rangle}\frac{1}{|x|^{2(d-2)}} \ ,
        &\qquad
        \alpha_2
            &:=
                \frac{d}{4\,(d-1)} \ .
    \end{aligned}
\end{align}
The left-hand sides are the contributions of $\CO_1$ and $\CO_2$, and the right-hand sides are those of $\CO_c = \partial_{\langle\mu}\partial_{\nu\rangle}\phi^2$ multiplied by $\alpha_i$.
Hence, $\CO_i$ can be replaced by $\alpha_i\,\CO_c$ whenever its two fields are contracted with $\phi^2$ at another point.
For the diagram in figure \ref{fig:example_2pt}, where the quartic vertex is $(\phi^2)^2$, we find
\begin{align}\label{eq:example_reduction}
    \langle\,\CO_i\,\CO_j\,\rangle^{(1)}
        =
            \alpha_i\,\alpha_j\,\langle\,\CO_c\,\CO_c\,\rangle^{(1)} \ .
\end{align}
The same replacement applies to the tree-level two-point function with $\CO_c$, since $\CO_c$ is a derivative of $\phi^2$:
\begin{align}\label{eq:example_tree}
    \langle\,\CO_i\,\CO_c\,\rangle^{(0)}
        =
            \alpha_i\,\langle\,\CO_c\,\CO_c\,\rangle^{(0)} \ .
\end{align}
Since $Z_{\phi^2}$ is the wave-function renormalization for $\CO_c$, it follows from the finiteness of the two-point function of the renormalized operator $[\phi^2]$ that
\begin{align}\label{eq:Oc_relations}
    \langle\,\CO_c\,\CO_c\,\rangle^{(1)} = -\frac{2\,z^{(1)}_{\phi^2}}{\epsilon}\,\langle\,\CO_c\,\CO_c\,\rangle^{(0)} + O(\epsilon^0) \ ,
\end{align}
where
\begin{align}
    z^{(1)}_{\phi^2} := \frac{N+2}{48\,\pi^2}\,\lambda \ .
\end{align}
Substituting \eqref{eq:example_reduction} and \eqref{eq:Oc_relations} into \eqref{eq:example_G_expansion} and requiring $G_{ij}$ to be finite, we find
\begin{align}\label{eq:example_2pt}
    z^{(1)}_{ik}\,\langle\,\CO_k\,\CO_j\,\rangle^{(0)}
    +
    z^{(1)}_{jk}\,\langle\,\CO_i\,\CO_k\,\rangle^{(0)}
        =
            2\,z^{(1)}_{\phi^2}\,\alpha_i\,\alpha_j\,\langle\,\CO_c\,\CO_c\,\rangle^{(0)}
\end{align}
at $\epsilon = 0$.
Using \eqref{eq:example_tree} and $\CO_c = 2\,\CO_1 + 2\,\CO_2$, we can write the right-hand side of \eqref{eq:example_2pt} in terms of the tree-level two-point functions of $\CO_i$:
\begin{align}
    2\,z^{(1)}_{\phi^2}\,\alpha_i\,\alpha_j\,\langle\,\CO_c\,\CO_c\,\rangle^{(0)}
        =
            2\,z^{(1)}_{\phi^2}\,\sum_{l=1}^2\left[\,
                \alpha_i\,\langle\,\CO_l\,\CO_j\,\rangle^{(0)}
                +
                \alpha_j\,\langle\,\CO_i\,\CO_l\,\rangle^{(0)}
            \,\right] \ .
\end{align}
By substituting this into \eqref{eq:example_2pt} and comparing both sides, we find
\begin{align}
    z^{(1)}_{11} 
        = 
            z^{(1)}_{12} 
        = 
            \frac{1}{3}\,z^{(1)}_{\phi^2}\ ,\qquad 
    z^{(1)}_{21} 
        = 
            z^{(1)}_{22} 
        = 
            \frac{2}{3}\,z^{(1)}_{\phi^2} \ ,
\end{align}
which satisfies the descendant condition \eqref{eq:example_descendant}.

Given $z^{(1)}$, we move to fixing the anomalous dimension by following the general procedure.
In the present case, we have $\kappa_\lambda = 1$ and $\Delta^\text{cl}_1 = \Delta^\text{cl}_2 = d = 4-\epsilon$, so that $\mathcal{D}_{ij} = \lambda\,\partial_\lambda$.
Then, using \eqref{eq:gamma_12} with the fixed point value \eqref{eq:O(N)_fixed_point}, we find
\begin{align}
    \partial_\epsilon\mathbf{\Delta}^\text{cl} + \gamma_1
        =
            -{\bf 1}_2 + \frac{N+2}{3\,(N+8)}
            \begin{pmatrix}
                ~1~ & ~1~ \\
                ~2~ & ~2~
            \end{pmatrix} \ .
\end{align}
This matrix can be diagonalized by choosing $R_0$ to be
\begin{align}
    R_0 
        =
            \begin{pmatrix}
                ~2~ & ~2~ \\
                ~2~ & -1~
            \end{pmatrix} \ .
\end{align}
By substituting into \eqref{eq:R0_solution}, we find
\begin{align}
    a_1
        =
            -\frac{6}{N+8} \ ,
    \qquad
    a_2
        =
            -1 \ . 
\end{align}
Thus, at first order we obtain the diagonalized operators
\begin{align}
    \begin{aligned}
        [\tilde \CO_1 ]
            &=
                2\,[\CO_1] + 2\,[\CO_2]
            =
                \partial_{\langle\mu}\partial_{\nu\rangle}  [\phi^2] \ , \\
        [\tilde \CO_2 ]
            &=
                2\,[\CO_1] - [\CO_2] \ .                
    \end{aligned}
\end{align}
$[\tilde \CO_1 ]$ has dimension $\tilde\Delta_1 = 4 + \epsilon\,a_1 = \Delta_{\phi^2} + 2$ as expected.
$[\tilde \CO_2 ]$ has dimension $\tilde\Delta_2 = 4 +\epsilon\,a_2 = d$, and is proportional to the stress tensor at leading order in $\epsilon$.
Indeed, the traceless part of the stress tensor is $T_{\langle\mu\nu\rangle} = (1-2\,\xi)\,\CO_1 - 2\,\xi\,\CO_2$, which reduces to $\frac{1}{3}\left(2\,\CO_1 - \CO_2\right)$ at $\epsilon=0$.

In this example, both scaling operators (the stress tensor and descendant of $[\phi^2]$) are known in advance, and the diagonalization reproduces them correctly.
A mixing between primary operators will appear for the defect operators in the subsequent sections.

\section{Line defect from localized $\phi$ deformation}\label{sec:line_defect}

In this section, we deform the $\O(N)$ model by the bulk field $\phi_1$ localized on a one-dimensional world line \cite{Allais:2014fqa,Cuomo:2021kfm} (see also related works \cite{allais2014magneticdefectlinecritical,Parisen_Toldin_2017,Gimenez-Grau:2022czc,Rodriguez-Gomez:2022gbz,Gimenez-Grau:2022ebb,Bianchi:2022sbz,Nishioka:2022qmj,Barrat:2024aoa,Belton:2025hbu,Hu:2023ghk}):
\begin{align}\label{eq:action_line}
    I
        =
            I_{\text{WF}} + I_{\text{line}} \ ,\qquad
    I_{\text{line}}
        =
            h_0\int \d\tau\,\phi_1 \ .
\end{align}
By the defect insertion, the $\O(N)$ symmetry is explicitly broken to the subgroup $\O(N-1)$.
This theory is classically conformal when $d=4$.
The bare coupling and the renormalized coupling are related through \cite{Cuomo:2021kfm}
\begin{align}\label{eq:h_counter}
\begin{aligned}
    h_0
        &=
            M^\frac{\epsilon}{2}\left(h + \frac{\delta_1 h}{\epsilon} + \frac{\delta_2 h}{\epsilon^2} + \cdots\right) \ ,\\ 
    \delta_1 h
        &=
            \frac{\lambda\,h^3}{192\,\pi^2} + \frac{\lambda^2}{256\,\pi^4}\,\left(\frac{N+2}{72}\,h - \frac{N+8}{108}\,h^3 - \frac{h^5}{48}\right) + O(\lambda^3) \ , \\
    \delta_2 h
        &=
            \frac{\lambda^2}{256\,\pi^4}\,\left(\frac{N+8}{108}\,h^3 + \frac{h^5}{96}\right) + O(\lambda^3) \ .
\end{aligned}
\end{align}
The beta function of the defect coupling is given by
\begin{align}
    \beta_{h}
        =
            -\frac{\epsilon}{2}\, h + \frac{\lambda\,h^3}{96\,\pi^2} + \frac{\lambda^2}{256\,\pi^4}\left(\frac{N+2}{36}\,h - \frac{N+8}{36}\,h^3 - \frac{h^5}{12}\right) + O(\lambda^3) \ .
\end{align}
At the Wilson-Fisher fixed point \eqref{eq:O(N)_fixed_point} for the bulk coupling $\lambda$,  the defect coupling has the fixed point:
\begin{align}
    h_{\ast}
        =
            \sqrt{N+8}\left(1 + \epsilon\,\frac{4\,N^2 + 45\,N + 170}{4\,(N+8)^2} + O(\epsilon^2)\right)\ .
\end{align}
Note that $h_\ast$ is of order one in the $\epsilon$-expansion.
We thus organize the perturbative expansion by the power of $\lambda$ while keeping all orders in $h$.

At finite temperature, we only consider the wrapping line defect.

\subsection{DCFT data at zero temperature}
We now present the DCFT data of the model at zero temperature, which are relevant to the following subsections.

For the wrapping line defect, only the defect primaries with transverse spin $s=0$ can have non-vanishing thermal one-point functions (see section \ref{sss:wrapping}).
In the present case, they must also be singlets under the unbroken $\O(N-1)$
 symmetry and even under the reflection $\tau \to - \tau$, which the line defect preserves.
We thus focus on such operators with conformal dimensions at most four at $\epsilon = 0$.
They are built out of the limit of the bulk field $\phi_A$ and its transverse derivatives:
\begin{align}\label{eq:line_hphi}
    \hphi_A(\tau)
        :=
            \lim_{|x_\perp|\to 0}\,\phi_A(\tau, x_\perp) \ ,
    \qquad
    \partial_i\hphi_A(\tau)
        :=
            \lim_{|x_\perp|\to 0}\,\partial_i\phi_A(\tau, x_\perp) \ .
\end{align}
Composite operators can also be constructed from the defect operators with the parallel derivatives, such as $\partial_\tau\hphi_1\,\partial_\tau\hphi_1$.
We list these low-lying operators in table \ref{tab:line_defect_primary}, with their conformal dimensions, two-point coefficients, and thermal one-point coefficients.

\begin{table}[ht]
    \centering
    \begin{tabular}{ccccc}
    \toprule
        operators & primaries & $\hD_{\hO}$ & $C_{\hO}$ & $\hat b_{\hO}^{\,\text{wrap}}$ \\
    \midrule
        $\hphi_1$ & $[\hphi_1]$ & \eqref{eq:dim_phi_1} \cite{Cuomo:2021kfm} & \eqref{eq:coeff_2pt_phi_1} \cite{Gimenez-Grau:2022czc} & \eqref{eq:b_phi1} \cite{Barrat:2026ozj} \\
    \cmidrule(lr){1-5}
        $\hphi_1^2$,~ $\hphi^2$ & $\hat s_\pm$ & \eqref{eq:dim_s_pm} & \eqref{eq:coeff_2pt_spm} & \eqref{eq:b_spm} \\
    \cmidrule(lr){1-5}
        $\hphi_1^3$,~ $\hphi^2\,\hphi_1$,~ $\partial_\tau^2\hphi_1$ & $\hat s'_\pm$ & \eqref{eq:dim_s'_pm} & \eqref{eq:coeff_2pt_s'pm} & \eqref{eq:b_s'pm} \\
    \cmidrule(lr){1-5}
        $\hphi_1^4$,~ $\partial_\tau\hphi_1\,\partial_\tau\hphi_1$, & $\hat s''_\pm$ $(N=1)$ & \eqref{dim_s''_pm} & \eqref{eq:coeff_2pt_s''_pm} & \eqref{eq:b_s''pm} \\
        $\partial_i\hphi_1\,\partial_i\hphi_1$,~ $\partial_\tau^2(\hphi_1^2)$ & $\hat s''_0$ $(N=1)$ & \eqref{dim_s''_0} & \eqref{eq:coeff_2pt_s''_0} & \eqref{eq:b_s''0} \\
    \bottomrule
    \end{tabular}
    \caption{The low-lying defect operators on the line defect.
    Here, $\hphi^2 = \hphi_A\,\hphi_A$ includes the $\hphi_1$ component.
    The operators in the first column mix under renormalization in each set.
    The second column shows the defect primaries obtained by the diagonalization at the fixed point.
    The last two sets have a descendant.
    The other columns refer to the conformal dimensions, the two-point coefficients, and the thermal one-point coefficients.
    The last set is for $N=1$, where $\hphi^2 = \hphi_1^2$ and the primaries $\hat s_-$ and $\hat s'_-$ are absent.}
    \label{tab:line_defect_primary}
\end{table}

We diagonalize the mixing of the operators inside each set in table \ref{tab:line_defect_primary} by following the procedure in section \ref{ss:Op_mix}.
For the operators of dimension four at $\epsilon = 0$, we only consider the case with $N=1$ for simplicity.
We will provide the explicit forms of the defect primaries, the conformal dimensions, and the two-point coefficients in section \ref{ss:line_def_op}.

\subsubsection{Bulk one-point functions}\label{sss:line_bulk_1pt}
The one-point functions of the bulk scalars $[\phi_A]$, $[\phi^2]$ and the stress tensor take the forms of \eqref{bulk 1-pt scalar} and \eqref{bulk 1-pt stress}, respectively.
By the $\O(N-1)$ symmetry, only $[\phi_1]$ can have a non-vanishing one-point function.
The coefficients for $[\phi_1]$ and $[\phi^2]$ are \cite{Cuomo:2021kfm}
\begin{align}\label{eq:line_scalar_1pt}
\begin{aligned}
    a_{\phi_1}
        &=
            -\frac{\sqrt{N+8}}{4\,\pi}\left[\,1 + \epsilon\left(\frac{\log(4\,\pi\,e^{\gamma_\text{E}})}{4} + \frac{N^2-3\,N-22}{4\,(N+8)^2}\right)\right] + O(\epsilon^2) \ , \\
    a_{\phi^2}
        &=
            \frac{N+8}{16\,\pi^2}\left[\,1 + \epsilon\left(\frac{3\,\log(4\,\pi\,e^{\gamma_\text{E}})}{N+8} - \frac{N^2+23\,N+54}{2\,(N+8)^2}\right)\right] + O(\epsilon^2) \ .
\end{aligned}
\end{align}
For the stress tensor, we find the one-point coefficient
\begin{align}\label{eq:line_stress_1pt}
    a_T
        =
            \frac{N+8}{48\,\pi^2}\left[\,1 + \epsilon\left(\frac{\log(4\,\pi\,e^{\gamma_\text{E}})}{2} - \frac{N^2+73\,N+322}{6\,(N+8)^2}\right)\right] + O(\epsilon^2) \ ,
\end{align}
which agrees with the analytic bootstrap result in \cite{Gimenez-Grau:2022ebb} (see also \cite{Bianchi:2022sbz}).
For $N=1$, these coefficients agree with those in the free scalar theory with the localized $\phi$ deformation with $h = 3$ at $\epsilon = 0$ \cite{Li:2026udh}.
While $h$ is an exactly marginal coupling in the free theory, it is fixed to $h_\ast$ by the bulk interaction in the present case.

\subsubsection{Defect-defect two-point functions}\label{ss:line_def_op}
We present the conformal dimensions and the two-point coefficients of the defect primaries in table \ref{tab:line_defect_primary}.
We defer the details of the wave-function renormalization and the anomalous dimension matrices to appendix \ref{app:line_defect}.

In what follows, we classify the defect primaries by their conformal dimensions $\hD_0$ at $\epsilon = 0$.

\subsubsection*{Operator with $\hD_0 = 1$}
There is a unique scalar $\O(N-1)$ singlet $[\hphi_1]$, whose conformal dimension is calculated in \cite{Cuomo:2021kfm}:
\begin{align}\label{eq:dim_phi_1}
    \hD_{\hphi_1}
        =
            1 + \epsilon - \epsilon^2\,\frac{3\,N^2+49\,N+194}{2\,(N+8)^2} + O(\epsilon^3) \ .
\end{align}
The two-point coefficient is given by \cite{Gimenez-Grau:2022czc}
\begin{align}\label{eq:coeff_2pt_phi_1}
    C_{\hphi_1}
        =
            \frac{1}{4\,\pi^2}\left(1 - \epsilon\,\frac{3+2\,\log(\pi\,e^{\gamma_{\mathrm{E}}})}{2} + O(\epsilon^2)\right) \ .
\end{align}

\subsubsection*{Operators with $\hD_0 = 2$}
There are two scalar $\O(N-1)$ singlets, $\hphi_1^2$ and $\hphi^2$, which are degenerate in the $\epsilon \to 0$ limit.\footnote{We consider the parity-even operators under $\tau \to -\tau$. Thus, the parity-odd descendant $\partial_{\tau}\hphi_1$ does not mix.}
The mixing is resolved at leading order in  \cite{Cuomo:2021kfm}.
We extend this result to the next order to find the two primaries
\begin{align}\label{eq:def_s_pm}
    \hat s_\pm
        =
            -[\hphi_1^2]
            +
            \left[\,\frac{N+16\mp\sqrt{S_{\hat s}}}{4\,(N+8)}
            +
            \epsilon\,\frac{P_{\hat s}}{24\,(N+8)^3}\left(N\mp\frac{N^2+12\,N-32}{\sqrt{S_{\hat s}}}\right)\right][\hphi^2]
            +
            O(\epsilon^2) \ ,
\end{align}
where 
\begin{align}\label{eq:line_S_P_s}
    S_{\hat s}
        =
            N^2+40\,N+320 \ ,
    \qquad
    P_{\hat s}
        =
            \pi^2\,(N+8)(N+10)-6\,N^2-147\,N-594 \ .
\end{align}
For $N=1$, $\hat s_-$ vanishes as $\hphi^2 = \hphi_1^2$, and only $\hat s_+$ remains.

The conformal dimensions are given by
\begin{align}\label{eq:dim_s_pm}
\begin{aligned}
    \hD_{\hat s_\pm}
        &=
            2 + \epsilon\,\frac{3\,N+20\pm\sqrt{S_{\hat s}}}{2\,(N+8)} \\
        &\quad
            - \frac{\epsilon^2}{12\,(N+8)^3}\,\Bigg[\,20\,\pi^2\,(N+8)^2+3\left(7\,N^3+164\,N^2+1360\,N+3728\right) \\
        &\qquad
            \pm \frac{8\,\pi^2\,(3\,N+35)(N+8)^2+3\left(5\,N^4+244\,N^3+3932\,N^2+25528\,N+60864\right)}{\sqrt{S_{\hat s}}}\,\Bigg] \\
        &\quad
            + O(\epsilon^3)\ .
\end{aligned}
\end{align}
The two-point coefficients are
\begin{align}\label{eq:coeff_2pt_spm}
    C_{\hat{s}_{\pm}}
        &=
            \frac{N\,S_{\hat{s}} \mp (N^2 + 12\,N-32)\sqrt{S_{\hat{s}}}}{64\,\pi^4\,(N+8)^{2}}
            \notag\\
            &\quad\cdot\left[
            1 
            -\epsilon\,\left(\frac{5\,N+36\pm\sqrt{S_{\hat{s}}}}{2\,(N+8)}
            - \frac{\left(N^2 + 12\,N-32\mp N\sqrt{S_{\hat{s}}}\right)P_{\hat{s}}}{6\,(N+8)^2 S_{\hat{s}}} \right.\right. \notag\\
            &\qquad\qquad \left.\left.
                        + \frac{3\,N+20 \pm \sqrt{S_{\hat{s}}}}{2\,(N+8)}\,\log(\pi\,e^{\gamma_{\mathrm{E}}})\right)\right] + O(\epsilon^2) \ .
\end{align}

\subsubsection*{Operators with $\hD_0 = 3$}
There are three scalar singlets $\hphi_1^3$, $\hphi^2\,\hphi_1$, and $\partial_{\tau}^2\hphi_1$, from which two primaries $\hat{s}'_{\pm}$ and one descendant $\partial_{\tau}^2[\hphi_1]$ are constructed after diagonalizing their mixing.\footnote{The parity-odd descendant operators $\partial_{\tau}\hat{s}_{\pm}$ do not mix.}
The conformal dimensions of the two primaries are deduced at one-loop level in \cite{Belton:2025hbu}. 
Here, we present the explicit forms of these operators to $O(\epsilon)$:
\begin{align}\label{eq:def_s'_pm}
\begin{aligned}
    \hat s'_\pm
        &=
            [\hphi_1^3]
            -
            \left[\,\frac{N+14\mp\sqrt{S_{\hat s'}}}{4\,(N+8)}
            +
            \epsilon\,\frac{P_{\hat s'}}{24\,(N+8)^3}\left(N+2\mp\frac{N^2+4\,N-68}{\sqrt{S_{\hat s'}}}\right)\right][\hphi^2\,\hphi_1] \\
        &\qquad
            +
            \epsilon\,\frac{N^2+4\,N-68\mp(N+2)\sqrt{S_{\hat s'}}}{192\,\pi^2\,(N+8)^2}\,\partial_\tau^2[\hphi_1]
            +
            O(\epsilon^2) \ ,
\end{aligned}
\end{align}
where 
\begin{align}\label{eq:line_S_P_sp}
    S_{\hat s'}
        =
            N^2+52\,N+388 \ ,
    \qquad
    P_{\hat s'}
        =
            \pi^2\,(N+2)(N+8)-6\,(N^2+21\,N+71) \ .
\end{align}
For $N=1$, $\hat s'_-$ vanishes and only $\hat s'_+$ remains.

The conformal dimensions are given by
\begin{align}\label{eq:dim_s'_pm}
\begin{aligned}
    \hD_{\hat{s}'_{\pm}}
        &=
            3
            + \epsilon\, \frac{5\,N + 46\pm\sqrt{S_{\hat{s}'}}}{2\, (N+8)} \\
        &\quad
            -\frac{\epsilon^2}{4\,(N+8)^3}\,\Bigg[\,24\,\pi^2 (N+8)^2 + 13\,N^3 + 357\, N^2+3090\, N + 8888 \\
        &\quad
            \pm
            \frac{4\,\pi^2\, (5\,N+58)(N+8)^2 + 5\,N^4 + 259\, N^3 + 4320\,N^2 + 30028\,N + 78032}{\sqrt{S_{\hat{s}'}}}\,\Bigg]\\
        &\quad
            + O(\epsilon^3) \ .
    \end{aligned}
\end{align}
The two-point coefficients are 
\begin{align}\label{eq:coeff_2pt_s'pm}
\begin{aligned}
    C_{\hat{s}'_{\pm}}
        &=
            \frac{(N+2)\, S_{\hat{s}'} \mp  (N^2 + 4\,N - 68) \sqrt{S_{\hat{s}'}}}{256\,\pi^6\, (N+8)^2} \\ 
        &\cdot
        \left[1 - \epsilon\,\left(\frac{8\,N + 70\pm\sqrt{S_{\hat{s}'}}}{2\,(N+8)} - \frac{\left(N^2 + 4\,N-68\mp(N+2)\sqrt{S_{\hat{s}'}}\right)P_{\hat{s}'}}{6\,(N+8)^2\,S_{\hat{s}'}} \right.\right. \\
            &\qquad \left.\left. + \frac{5\,N + 46\pm\sqrt{S_{\hat{s}'}}}{2\,(N+8)}\,\log(\pi\,e^{\gamma_{\mathrm{E}}})\right)\right] + O(\epsilon^2) \ .
\end{aligned}
\end{align}

\subsubsection*{Operators with $\hD_0 = 4$ $(N=1)$}
For simplicity, we now restrict our analysis to the $N=1$ case,\footnote{For $N\ge2$, there are seven primaries of dimension four at $\epsilon=0$. Their conformal dimensions at $O(\epsilon)$ are given by the roots of a polynomial of degree seven in \cite{Belton:2025hbu}, while the explicit forms of the primaries are not known to our knowledge.} where there is operator mixing between $\hphi_1^4$, $\partial_\tau\hphi_1\,\partial_\tau\hphi_1$, $\partial_i\hphi_1\,\partial_i\hphi_1$, and $\partial_\tau^2(\hphi_1^2)$.\footnote{The parity-odd descendant operators $\partial_{\tau}\hphi_1^3$ and $\partial_{\tau}^3\hphi_1$ do not mix.}
From these four operators, we find three primaries $\hat{s}''_{\pm},~\hat{s}''_{0}$ and one descendant $\partial_{\tau}^2\hphi_1^2$, with the relation 
\begin{align}
\begin{aligned}
    \hat s''_\pm
        &=
            [\partial_i\hphi_1\,\partial_i\hphi_1]
            +
            \left(16\pm3\,\sqrt{29}\right)\left[\,1 - \epsilon\left(\frac{8}{15}\mp\frac{9181-960\,\pi^2}{90\,\sqrt{29}}\right)\right]\left([\partial_\tau\hphi_1\,\partial_\tau\hphi_1]-\frac{1}{5}\,\partial_\tau^2[\hphi_1^2]\right) \\
        &\qquad
            -
            \epsilon\,\frac{259\pm47\,\sqrt{29}}{300}\,\partial_\tau^2[\hphi_1^2]
            +
            \epsilon\,\frac{2\,\pi^2}{63}\left(25\pm\frac{123}{\sqrt{29}}\right)[\hphi_1^4]
            +
            O(\epsilon^2) \ ,
\end{aligned}\label{eq:def_s''_pm} \\
\begin{aligned}
    \hat s''_0
        &=
            [\hphi_1^4]
            +
            \frac{\epsilon}{\pi^2}\left[\,\frac{67}{4872}\left([\partial_\tau\hphi_1\,\partial_\tau\hphi_1]-\frac{1}{5}\,\partial_\tau^2[\hphi_1^2]\right)
            -
            \frac{23}{4872}\,[\partial_i\hphi_1\,\partial_i\hphi_1]
            -
            \frac{1}{120}\,\partial_\tau^2[\hphi_1^2]\,\right]
            +
            O(\epsilon^2) \ .
\end{aligned}\label{eq:def_s''_0}
\end{align}

The conformal dimensions of the three primaries are 
\begin{align}
    \hD_{\hat{s}''_{\pm}}
        &=
            4 + \epsilon\,\frac{7\pm\sqrt{29}}{6} + \epsilon^2\,\frac{18067\mp 6625\,\sqrt{29} -24\pi^2 \left(261 \mp 5\,\sqrt{29}\right)}{18792} + O(\epsilon^3) \ , \label{dim_s''_pm}\\
    \hD_{\hat{s}''_{0}}
        &=
            4 +6\,\epsilon - \left(\frac{263}{27}+2\,\pi^2\right) \epsilon^2 + O(\epsilon^3) \ .\label{dim_s''_0}
\end{align}
At $N=1$, three of the seven primaries in \cite{Belton:2025hbu} remain, and their conformal dimensions agree with \eqref{dim_s''_pm} and \eqref{dim_s''_0} at $O(\epsilon)$.

The two-point coefficients are given by
\begin{align}
    C_{\hat{s}''_{\pm}}
        &=
            \frac{9\,(87\pm 16\,\sqrt{29})}{5\pi^4}\,\Bigg[\,1 + \epsilon\,\Bigg(\frac{256817\pm 55521\,\sqrt{29}-1920\pi^2\,(16 \pm 3\,\sqrt{29})}{15660}
            \notag \\
        &\qquad
            - \frac{7\pm\sqrt{29}}{6}\,\log(\pi\,e^{\gamma_{\mathrm{E}}})\Bigg)\Bigg]
            + O(\epsilon^2) \ ,
            \label{eq:coeff_2pt_s''_pm} \\
    C_{\hat{s}''_{0}}
        &=
            \frac{3}{32\,\pi^8}
            \left[1-\epsilon\left(8+6\,\log(\pi\,e^{\gamma_{\mathrm{E}}})\right)\right]
            + O(\epsilon^2) \ .
            \label{eq:coeff_2pt_s''_0}
\end{align}
The descendant is $\partial_\tau^2[\hphi_1^2]$ with dimension $\hD_{\hat s_+}+2$.

\subsubsection{Bulk-defect two-point functions and DOE coefficients}
We list the DOE coefficients of $[\phi_1]$, $[\phi^2]$, and $T^{\mu\nu}$ for the defect primaries in table \ref{tab:line_defect_primary}.
These coefficients are obtained from the corresponding bulk-defect 
two-point coefficients $c_{\CO\hO}$ by using \eqref{eq:DOE_bulk_defect} with the two-point coefficients $C_{\hO}$ obtained in section \ref{ss:line_def_op}.
The results are summarized in table \ref{tab:line_DOE}.

\begin{table}[ht]
    \centering
    \renewcommand{\arraystretch}{1.4}
    \setlength{\tabcolsep}{4pt}
    \begin{tabular}{cccl}
    \toprule
        $\hO$ & $b_{\phi_1\hO}$ & $b_{\phi^2\hO}$ & \multicolumn{1}{c}{$b_{T\hO}$} \\
    \midrule
        $\hat{\bm{1}}$ & $a_{\phi_1}$: \eqref{eq:line_scalar_1pt} & $a_{\phi^2}$: \eqref{eq:line_scalar_1pt} & $a_T$: \eqref{eq:line_stress_1pt} \\
    \cmidrule(lr){1-4}
        $[\hphi_1]$ & $1+\epsilon\,\frac{3\,\log(4\,\pi\,e^{\gamma_\text{E}})-3}{4}$ \cite{Gimenez-Grau:2022ebb} & \eqref{eq:line_DOE_phi1} \cite{Gimenez-Grau:2022ebb} & $b^{(1)}=\epsilon\,\frac{\sqrt{N+8}}{18\,\pi}$,~ $b^{(2)}$: \eqref{eq:line_DOE_phi1} \\
    \cmidrule(lr){1-4}
        $\hat s_\pm$ & $\epsilon\,\frac{\pi}{\sqrt{N+8}}\left(1\pm\frac{3\,N+32}{\sqrt{S_{\hat s}}}\right)$ \cite{Girault:2025kzt} & \eqref{eq:line_DOE_phi2_s} \cite{Girault:2025kzt} & $b^{(1)}=-b^{(2)}=\frac{\epsilon}{18}\left(1\pm\frac{3\,N+32}{\sqrt{S_{\hat s}}}\right)$ \\
    \cmidrule(lr){1-4}
        $\hat s'_\pm$ & $\pm\epsilon\,\frac{8\,\pi^2}{3\,\sqrt{S_{\hat s'}}}$ & $\mp\epsilon\,\frac{40\,\pi\,\sqrt{N+8}}{3\,\sqrt{S_{\hat s'}}}$ & $b^{(1)}=-4\,b^{(2)}=\pm\epsilon\,\frac{16\,\pi\,\sqrt{N+8}}{27\,\sqrt{S_{\hat s'}}}$ \\
    \cmidrule(lr){1-4}
        $\hat s''_\pm$ $(N=1)$ & $-\epsilon\,\frac{\pi}{36}\left(1\mp\frac{5}{\sqrt{29}}\right)$ & \eqref{eq:line_DOE_s''} & $b^{(1)}$: \eqref{eq:line_DOE_s''},~ $b^{(2)}=\frac{\epsilon}{216}\left(1\mp\frac{31}{3\,\sqrt{29}}\right)$ \\
        $\hat s''_0$ $(N=1)$ & $O(\epsilon^2)$ & $\epsilon\,\frac{52\,\pi^2}{203}$ & $b^{(1)}=-\epsilon\,\frac{10\,\pi^2}{609}$,~ $b^{(2)}=O(\epsilon^2)$ \\
    \bottomrule
    \end{tabular}
    \caption{The DOE coefficients of $[\phi_1]$, $[\phi^2]$, and $T^{\mu\nu}$ up to $O(\epsilon)$.
    The first row shows the coefficients of the defect identity in the DOEs \eqref{scalar DOE} and \eqref{stress_DOE}.
    Here, $b^{(I)}$ stands for $b^{(I)}_{T\hO}$, and $S_{\hat s}$ and $S_{\hat s'}$ are defined in \eqref{eq:line_S_P_s} and \eqref{eq:line_S_P_sp}, respectively.
    }
    \label{tab:line_DOE}
\end{table}

The conservation law of the stress tensor relates the coefficients $b^{(1)}_{T\hO}$ and $b^{(2)}_{T\hO}$ for a defect primary $\hO$ with spin $(s,j)=(0,0)$ as \cite{Li:2026udh}
\begin{align}\label{eq:stress_DOE_conservation}
    p\,(\hD_{\hO}-d)\,b^{(1)}_{T\hO}
        =
            (q-1)(\hD_{\hO}-p)\,b^{(2)}_{T\hO} \ .
\end{align}
In the present case, we have $p=1$ and $q=3-\epsilon$.
This explains why $b^{(1)}_{T\hat s_\pm}=-b^{(2)}_{T\hat s_\pm}$ at $O(\epsilon)$ and why $b^{(2)}_{T\hat s''_0}$ is of order $\epsilon^2$.

\noindent
In what follows, we present the coefficients omitted in table \ref{tab:line_DOE}.

\noindent
For $[\hphi_1]$, we find the DOE coefficients
\begin{align}\label{eq:line_DOE_phi1}
    \begin{aligned}
        b_{\phi^2\hphi_1}
            &=
                -\frac{\sqrt{N+8}}{2\,\pi}\,\Bigg[\,1+\epsilon\,\Bigg(\frac{N+14}{2\,(N+8)}\,\log(4\,\pi\,e^{\gamma_\text{E}}) 
                -
                \frac{6\,N^2+91\,N+278}{4\,(N+8)^2}\Bigg)\Bigg]
                +
                O(\epsilon^2) \ , \\
        b^{(2)}_{T\hphi_1}
            &=
                -\frac{\sqrt{N+8}}{12\,\pi}\left[\,1+\epsilon\left(\log(4\,\pi\,e^{\gamma_\text{E}})-\frac{19\,N+86}{4\,(N+8)^2}\right)\right]
                +
                O(\epsilon^2) \ .
    \end{aligned}
\end{align}

\noindent
For $\hat s_\pm$, we find
\begin{align}\label{eq:line_DOE_phi2_s}
    \begin{aligned}
        b_{\phi^2\hat s_\pm}
            &=
                \mp\frac{2\,(N+8)}{\sqrt{S_{\hat s}}}\,\Bigg[\,1+\epsilon\,\Bigg(\frac{3\,N+32\pm\sqrt{S_{\hat s}}}{4\,(N+8)}\,\log(4\,\pi\,e^{\gamma_\text{E}}) 
                -
                \frac{(N^2+12\,N-32)\,P_{\hat s}}{6\,(N+8)^2\,S_{\hat s}}\Bigg)\Bigg]
                +
                O(\epsilon^2) \ ,
    \end{aligned}
\end{align}
where $S_{\hat s}$ and $P_{\hat s}$ are defined in \eqref{eq:line_S_P_s}.
This result agrees with that in \cite{Girault:2025kzt} except for one term of $O(\epsilon)$.\footnote{
In \cite{Girault:2025kzt}, the operators are normalized to have unit two-point coefficients, and the DOE coefficient of $[\phi^2]$ is denoted by $\mu^{\Phi^2}_{\hat s_\pm}$.
In our notation, this coefficient is given by
\begin{align*}
    \begin{aligned}
        \frac{c_{\phi^2\hat s_\pm}}{\sqrt{C_{\phi^2}\,C_{\hat s_\pm}}}
            &=
                \mp\frac{\sqrt{N\sqrt{S_{\hat s}}\mp(N^2+12\,N-32)}}{\sqrt{2\,N}\,S_{\hat s}^\frac{1}{4}}\,\Bigg[\,1-\epsilon\,\Bigg(\frac{(3\,N+32\pm\sqrt{S_{\hat s}})(1-\log 4)}{4\,(N+8)} \\
            &\qquad
                +
                \frac{\left(N^2+12\,N-32\pm N\sqrt{S_{\hat s}}\right)P_{\hat s}}{12\,(N+8)^2\,S_{\hat s}}\Bigg)\Bigg]
                +
                O(\epsilon^2) \ .
    \end{aligned}
\end{align*}
Up to the overall sign of $\hat s_+$, it agrees with (D.7) of \cite{Girault:2025kzt} except for the last term of $O(\epsilon)$.
This term comes from the $O(\epsilon)$ corrections to the linear combinations in \eqref{eq:def_s_pm}, which are given only at leading order in \cite{Girault:2025kzt}.
The DOE coefficient of $[\phi_1]$ agrees with (7.23) of \cite{Girault:2025kzt} up to the same sign.}

\noindent
For $\hat s''_\pm$ with $N=1$, we find
\begin{align}\label{eq:line_DOE_s''}
    \begin{aligned}
        b_{\phi^2\hat s''_\pm}
            &=
                \frac{1}{6}\left(1\mp\frac{5}{\sqrt{29}}\right)\Bigg[\,1+\epsilon\,\Bigg(\frac{11\pm\sqrt{29}}{12}\,\log(4\,\pi\,e^{\gamma_\text{E}}) \\
            &\qquad
                +
                \frac{56\,\pi^2\,(5\pm\sqrt{29})}{261}
                -
                \frac{66355\pm13793\,\sqrt{29}}{6264}\Bigg)\Bigg]
                +
                O(\epsilon^2) \ , \\
        b^{(1)}_{T\hat s''_\pm}
            &=
                \frac{1}{36}\left(1\mp\frac{7}{\sqrt{29}}\right)\Bigg[\,1+\epsilon\,\Bigg(\frac{13\pm\sqrt{29}}{12}\,\log(4\,\pi\,e^{\gamma_\text{E}}) \\
            &\qquad
                +
                \frac{40\,\pi^2\,(7\pm\sqrt{29})}{261}
                -
                \frac{167497\pm23866\,\sqrt{29}}{15660}\Bigg)\Bigg]
                +
                O(\epsilon^2) \ .
    \end{aligned}
\end{align}

\subsection{Thermal one-point functions}
We calculate the thermal one-point functions of the defect and bulk operators for the wrapping line defect.

\subsubsection{Defect operators}\label{sss:line_thermal_defect}

The thermal one-point coefficients $\hat b_{\hO}^{\,\text{wrap}}$ of the defect operators are defined by \eqref{thermal 1-pt defect wrapping}.
The coefficients of $[\hphi_1]$ and $\hat s_\pm$ have been calculated in \cite{Barrat:2026ozj} up to $O(\epsilon)$ and $O(\epsilon^\frac{1}{2})$, respectively.
We extend these results to $O(\epsilon)$ for $\hat s_\pm$, and to the operators with larger conformal dimensions.

In what follows, we present the coefficients of the defect primaries shown in table \ref{tab:line_defect_primary} up to $O(\epsilon)$.
The $O(\epsilon^\frac{1}{2})$ terms originate from the thermal mass of the Matsubara zero mode introduced in section \ref{ss:Thermal_1pt_resum}.

\subsubsection*{Operator with $\hD_0 = 1$}
For $[\hphi_1]$, we find
\begin{align}\label{eq:b_phi1}
    \hat b_{\hphi_1}^{\,\text{wrap}}
        =
            \epsilon^\frac{1}{2}\,\frac{\sqrt{N+2}}{2\,\sqrt{6}}
            -
            \epsilon\,\frac{N+2}{4\,\sqrt{N+8}}
            +
            O(\epsilon^\frac{3}{2}\log\epsilon) \ .
\end{align}
This coefficient vanishes at $\epsilon = 0$, and its leading term is due to the thermal mass.
When divided by $\sqrt{C_{\hphi_1}}$, it reproduces (3.26) of \cite{Barrat:2026ozj}.

\subsubsection*{Operators with $\hD_0 = 2$}
For $\hat s_\pm$, we find
\begin{align}\label{eq:b_spm}
    \begin{aligned}
        \hat b_{\hat s_\pm}^{\,\text{wrap}}
            ={}&
                \frac{N^2+12\,N-32\mp N\sqrt{S_{\hat s}}}{48\,(N+8)}\,\Bigg[\,1
                -
                \epsilon^\frac{1}{2}\,\sqrt{\frac{6\,(N+2)}{N+8}} \\
            &\quad
                +
                \frac{\epsilon}{N+8}\,\Bigg(\frac{5\,N+4}{2}
                +
                \frac{N+2}{2}\,\log(4\,\pi\,e^{-\gamma_\text{E}})
                \mp
                \frac{N\,P_{\hat s}}{6\,(N+8)\,\sqrt{S_{\hat s}}} \\
            &\qquad
                +
                \frac{N+16\pm\sqrt{S_{\hat s}}}{4}\left(\frac{N}{2}
                -
                \log(\pi\,e^{\gamma_\text{E}})
                +
                2\,\frac{\zeta'(2)}{\zeta(2)}\right)\Bigg)\Bigg]
                +
                O(\epsilon^\frac{3}{2}\log\epsilon) \ ,
    \end{aligned}
\end{align}
where $S_{\hat s}$ and $P_{\hat s}$ are defined in \eqref{eq:line_S_P_s}.
When divided by $\sqrt{C_{\hat s_\pm}}$, they reproduce (3.28) of \cite{Barrat:2026ozj} up to $O(\epsilon^\frac{1}{2})$.

\subsubsection*{Operators with $\hD_0 = 3$}
For $\hat s'_\pm$, we find
\begin{align}\label{eq:b_s'pm}
    \begin{aligned}
        \hat b_{\hat s'_\pm}^{\,\text{wrap}}
            ={}&
                -\frac{N^2+4\,N-68\mp(N+2)\sqrt{S_{\hat s'}}}{576\,(N+8)}\,\Bigg[\,\epsilon^\frac{1}{2}\,\sqrt{6\,(N+2)} \\
            &\qquad
                -
                \epsilon\,\frac{9}{\sqrt{N+8}}\left(N+2-\frac{24}{\pi^2}\,\zeta(3)\right)\Bigg]
                +
                O(\epsilon^\frac{3}{2}\log\epsilon) \ ,
    \end{aligned}
\end{align}
where $S_{\hat s'}$ is defined in \eqref{eq:line_S_P_sp}.
These coefficients also start at order $\epsilon^\frac{1}{2}$.

\subsubsection*{Operators with $\hD_0 = 4$ $(N=1)$}
For $\hat s''_\pm$ and $\hat s''_0$ with $N=1$, we find
\begin{align}\label{eq:b_s''pm}
    \begin{aligned}
        \hat b_{\hat s''_\pm}^{\,\text{wrap}}
            ={}&
                -\frac{\pi^2\,(5\pm\sqrt{29})}{10}\,\Bigg[\,1
                +
                \epsilon\,\Bigg(\frac{156890\pm47935\,\sqrt{29}}{21924}
                -
                \frac{8\,\pi^2\,(29\pm7\,\sqrt{29})}{261} \\
            &\qquad
                -
                \frac{7\pm\sqrt{29}}{12}\left(\log(\pi\,e^{\gamma_\text{E}})
                -
                2\,\frac{\zeta'(4)}{\zeta(4)}\right)\Bigg)\Bigg]
                +
                O(\epsilon^\frac{3}{2}\log\epsilon) \ ,
    \end{aligned}
\end{align}
and
\begin{align}\label{eq:b_s''0}
    \begin{aligned}
        \hat b_{\hat s''_0}^{\,\text{wrap}}
            ={}&
                \frac{1}{48}\,\Bigg[\,1
                -
                2\,\sqrt{2}\,\epsilon^\frac{1}{2}
                +
                \epsilon\,\Bigg(\frac{25714}{9135}
                +
                \frac{2}{3}\,\log(2\,\pi)
                -
                3\,\log(\pi\,e^{\gamma_\text{E}}) \\
            &\qquad
                +
                \frac{20}{3}\,\frac{\zeta'(2)}{\zeta(2)}
                -
                \frac{4}{3}\,\frac{\zeta'(4)}{\zeta(4)}\Bigg)\Bigg]
                +
                O(\epsilon^\frac{3}{2}\log\epsilon) \ .
    \end{aligned}
\end{align}

\subsubsection{Bulk operators}\label{sss:line_thermal_bulk}
We turn to the thermal one-point functions of the bulk operators $[\phi_1]$, $[\phi^2]$, and $T^{\mu\nu}$.
They are decomposed into bulk and defect-induced parts of the form \eqref{thermal 1-pt decomposition}.
The bulk part for $[\phi_1]$ vanishes due to the $\O(N)$ symmetry of the bulk theory while those for $[\phi^2]$ and $T^{\mu\nu}$ are given in \eqref{eq:bulk homogeneous phi2} and \eqref{eq:thermal 1-pt of homogeneous stress}.
On the other hand, the defect-induced parts are non-vanishing even for $[\phi_1]$ as the line defect breaks the $\O(N)$ symmetry to the subgroup $\O(N-1)$.
In what follows, we calculate the functions $f(z)$ and $F_i(z)$ that characterize the defect-induced part \eqref{thermal 1-pt bulk wrapping}.

\subsubsection*{Bulk operator: $[\phi_1]$}
\begin{figure}[!ht]
    \centering
    \begin{tikzpicture}[scale=1.1]
        \begin{scope}
            \draw[line width=1.6pt] (-0.8,0) -- (0.8,0);
            \draw[line width=0.6pt] (0,1) -- (0,0);
            \fill (0,0) circle [radius=0.05];
            \draw[fill=white] (0,1) circle [radius=0.05];
            \node at (0,-0.4) {\textbf{1}};
        \end{scope}
        \begin{scope}[xshift=2.6cm]
            \draw[line width=1.6pt] (-0.8,0) -- (0.8,0);
            \draw[line width=0.6pt] (0,1) -- (0,0);
            \fill (0,0) circle [radius=0.05];
            \draw[fill=white] (-0.06,0.44) rectangle (0.06,0.56);
            \draw[fill=white] (0,1) circle [radius=0.05];
            \node at (0,-0.4) {\textbf{2}};
        \end{scope}
        \begin{scope}[xshift=5.2cm]
            \draw[line width=1.6pt] (-0.8,0) -- (0.8,0);
            \draw[line width=0.6pt] (0,1) -- (0,0);
            \draw[line width=0.6pt] (0.4,0) -- (0,0.5) -- (-0.4,0);
            \fill (0,0.5) circle [radius=0.05];
            \fill (0.4,0) circle [radius=0.05];
            \fill (-0.4,0) circle [radius=0.05];
            \fill (0,0) circle [radius=0.05];
            \draw[fill=white] (0,1) circle [radius=0.05];
            \node at (0,-0.4) {\textbf{3}};
        \end{scope}
        \begin{scope}[xshift=7.8cm]
            \draw[line width=1.6pt] (-0.8,0) -- (0.8,0);
            \draw[line width=0.6pt] (0,1) -- (0,0);
            \draw[line width=0.6pt] (0.2,0.5) circle [radius=0.2];
            \fill (0,0.5) circle [radius=0.05];
            \fill (0,0) circle [radius=0.05];
            \draw[fill=white] (0,1) circle [radius=0.05];
            \node at (0,-0.4) {\textbf{4}};
        \end{scope}
    \end{tikzpicture}
    \caption{The diagrams that contribute to the thermal one-point function of $[\phi_1]$ up to $O(\epsilon)$.
    The line defect is shown as the thick line, and the open circle denotes the external operator.
    The square stands for the subtracted mass term as in figure \ref{fig:subtracted_mass}.}
    \label{fig:line_thermal_phi1}
\end{figure}
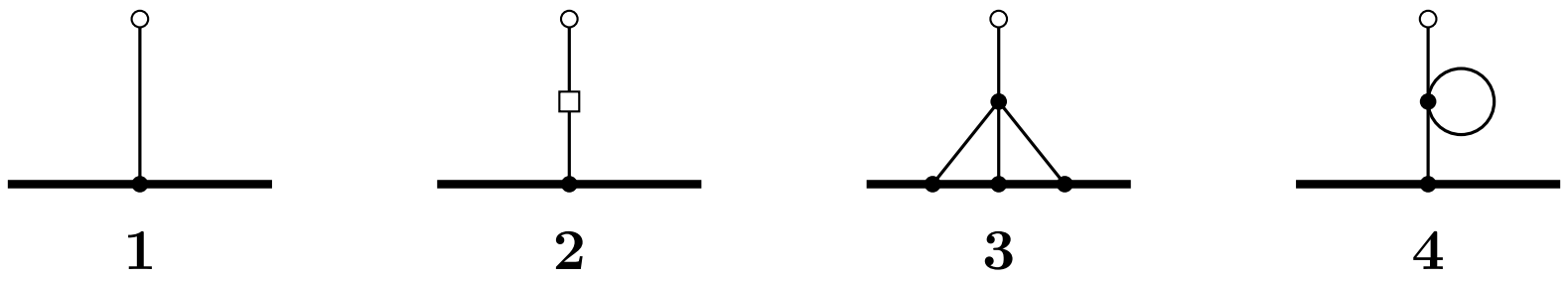

Up to $O(\epsilon)$, the four diagrams in figure \ref{fig:line_thermal_phi1} contribute to the thermal one-point function of $[\phi_1]$.
The fourth diagram is IR divergent without the thermal mass of the Matsubara zero mode, and we need the resummation described in section \ref{ss:Thermal_1pt_resum}.

By expanding the one-point function in $\epsilon$ with fixing $z$, we find
\begin{align}\label{eq:bulk_1pt_phi_line}
    f(z)
        =
            \frac{a_{\phi_1}}{z^{\Delta_\phi}}
            +
            \epsilon^\frac{1}{2}\,\frac{\sqrt{N+2}}{2\,\sqrt{6}}
            -
            \epsilon\,\frac{(N+2)(3+\pi\,z)}{12\,\sqrt{N+8}}
            +
            O(\epsilon^\frac{3}{2}\log\epsilon) \ ,
\end{align}
where $a_{\phi_1}$ is given in \eqref{eq:line_scalar_1pt}.\footnote{
This one-point function was calculated in \cite{Barrat:2024aoa} by treating the thermal mass as a perturbation to first order, which gives only the term linear in $z$ among the temperature-dependent terms.
The coefficient of this term is different from ours, since the thermal mass used there differs from \eqref{eq:thermal_mass}.
Our thermal mass agrees with the one in \cite{Barrat:2026ozj} at leading order.}
This is consistent with the form \eqref{eq:lowT_wrapping} obtained from the DOE, where the term independent of $z$ and the term linear in $z$ are the contributions of the defect primaries $[\hphi_1]$ and $\hat s_\pm$, respectively.

\subsubsection*{Bulk operators: $[\phi^2]$ and $T^{\mu\nu}$}
\begin{figure}[!ht]
    \centering
    \begin{tikzpicture}[scale=1.1]
        \begin{scope}
            \draw[line width=1.6pt] (-1,0) -- (1,0);
            \draw[line width=0.6pt] (0.5,0) -- (0,1.2) -- (-0.5,0);
            \draw[fill=gray!50] (0.25,0.6) circle [radius=0.14];
            \draw[fill=gray!50] (-0.25,0.6) circle [radius=0.14];
            \fill (0.5,0) circle [radius=0.05];
            \fill (-0.5,0) circle [radius=0.05];
            \draw[fill=white] (0,1.2) circle [radius=0.05];
            \node at (0,-0.4) {\textbf{1}};
        \end{scope}
        \begin{scope}[xshift=4cm]
            \draw[line width=1.6pt] (-1,0) -- (1,0);
            \draw[line width=0.6pt] (0,0.9) circle [radius=0.3];
            \draw[line width=0.6pt] (0.4,0) -- (0,0.6) -- (-0.4,0);
            \fill (0,0.6) circle [radius=0.05];
            \fill (0.4,0) circle [radius=0.05];
            \fill (-0.4,0) circle [radius=0.05];
            \draw[fill=white] (0,1.2) circle [radius=0.05];
            \node at (0,-0.4) {\textbf{2}};
        \end{scope}
    \end{tikzpicture}
    \caption{The diagrams that contribute to the defect-induced parts of the thermal one-point functions of $[\phi^2]$ and $T^{\mu\nu}$ up to $O(\epsilon)$.
    The lines with the gray blobs stand for the sum of the diagrams in figure \ref{fig:line_thermal_phi1}.}
    \label{fig:line_thermal_phi2}
\end{figure}
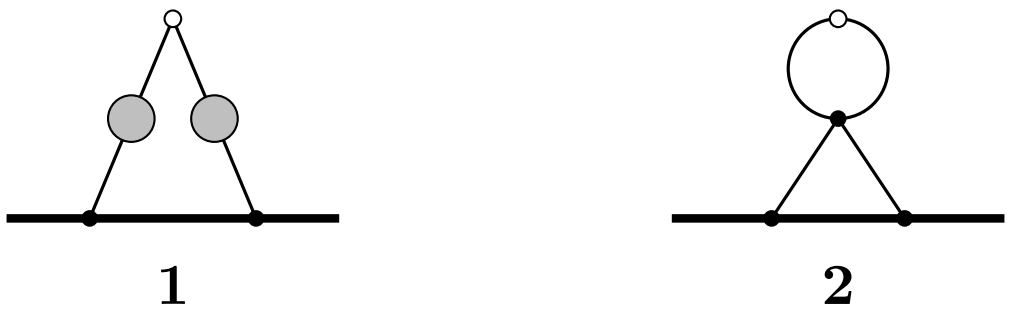

Up to $O(\epsilon)$, the two types of diagrams in figure \ref{fig:line_thermal_phi2} contribute to the defect-induced parts of the thermal one-point functions of $[\phi^2]$ and $T^{\mu\nu}$.
The tensor structure $\sfs_3^{\mu\nu}$ vanishes for $p=1$, and only $F_1(z)$ and $F_2(z)$ remain in \eqref{thermal 1-pt bulk wrapping}.

By expanding the one-point functions in $\epsilon$ with $z$ fixed, we find
\begin{align}\label{eq:line_bulk_wrap}
    \begin{aligned}
        f(z)
            &=
                \frac{a_{\phi^2}}{z^{\Delta_{\phi^2}}}
                -
                \epsilon^\frac{1}{2}\,\frac{\sqrt{(N+2)(N+8)}}{4\,\sqrt{6}\,\pi\,z}
                +
                \epsilon\,(N+2)\,g(z)
                +
                O(\epsilon^\frac{3}{2}\log\epsilon) \ , \\
        F_1(z)
            &=
                \frac{(q-1)\,a_T}{q\,d}\,z^{-d}
                +
                \epsilon\,(N+2)\,G_1(z)
                +
                O(\epsilon^\frac{3}{2}\log\epsilon) \ , \\
        F_2(z)
            &=
                \frac{a_T}{q}\,z^{-d}
                -
                \epsilon^\frac{1}{2}\,\frac{\sqrt{(N+2)(N+8)}}{24\,\sqrt{6}\,\pi\,z^3}
                +
                \epsilon\,(N+2)\,G_2(z)
                +
                O(\epsilon^\frac{3}{2}\log\epsilon) \ ,
    \end{aligned}
\end{align}
where $a_{\phi^2}$ and $a_T$ are given in \eqref{eq:line_scalar_1pt} and \eqref{eq:line_stress_1pt}.
We also introduce the functions
\begin{align}\label{eq:line_bulk_wrap_func}
    \begin{aligned}
        g(z)
            &:=
                \frac{1}{8\,\pi\,z}
                +
                \frac{1}{12}
                -
                \frac{1}{16\,\pi\,z}\int_0^\infty\frac{\d u}{u}\left(\coth u-\frac{1}{u}\right)L(u,z) \ , \\
        G_1(z)
            &:=
                -\frac{1}{216\,z^2}
                +
                \frac{\pi}{72\,z}\int_0^\infty\frac{\d u}{u}\,\kappa(u)\,L(u,z) \ , \\
        G_2(z)
            &:=
                \frac{1}{48\,\pi\,z^3}
                +
                \frac{1}{216\,z^2} \\
            &\qquad
                +
                \frac{1}{1152\,\pi\,z^3}\int_0^\infty\frac{\d u}{u}\,\kappa(u)\left[\left(3\,u^2-4\,\pi^2\,z^2\right)L(u,z)-12\,\pi\,u\,z\right] \ ,
    \end{aligned}
\end{align}
with
\begin{align}
    L(u,z)
        :=
            \log\left|\frac{u+2\,\pi\,z}{u-2\,\pi\,z}\right| \ , \qquad
    \kappa(u)
        :=
            \frac{\d}{\d u}\left[\frac{1}{u}\,\frac{\d}{\d u}\left(u\,\coth u\right)\right] \ .
\end{align}

In the low-temperature limit $z\to 0$, these functions have the expansions
\begin{align}\label{eq:lowT_line_wrap}
    \begin{aligned}
        g(z)
            &=
                \frac{1}{8\,\pi\,z}
                +
                \frac{1}{12}\left(\log(2\,z)+\frac{\zeta'(2)}{\zeta(2)}\right) \\
            &\qquad
                -
                \frac{\pi^2\,z^2}{405}\left(3\,\log(2\,z)-1+3\,\frac{\zeta'(4)}{\zeta(4)}\right)
                +
                O(z^4\log z) \ , \\
        G_1(z)
            &=
                -\frac{1}{216\,z^2}
                +
                \frac{\pi^2}{405}\left(4\,\log(2\,z)-1+4\,\frac{\zeta'(4)}{\zeta(4)}\right)
                +
                O(z^2\log z) \ , \\
        G_2(z)
            &=
                \frac{1}{48\,\pi\,z^3}
                +
                \frac{1}{216\,z^2}
                +
                \frac{2\,\pi^2}{1215}
                +
                O(z^2\log z) \ .
    \end{aligned}
\end{align}
With these expressions, we find that the low-temperature expansions of \eqref{eq:line_bulk_wrap} are consistent with the DOE coefficients in table \ref{tab:line_DOE} and the thermal one-point coefficients in section \ref{sss:line_thermal_defect}.
For the contributions of the defect primaries with $\hD_0 = 4$, we have checked the consistency for $N=1$.

\subsubsection*{High-temperature limit}
The expansions \eqref{eq:bulk_1pt_phi_line} and \eqref{eq:line_bulk_wrap} are obtained by fixing $z$, but they are not valid in the high-temperature limit $z\to\infty$.
For example, the terms of order $1$, $\epsilon^\frac{1}{2}$, and $\epsilon$ in \eqref{eq:bulk_1pt_phi_line} behave as $z^{-1}$, $z^0$, and $z$ at large $z$, respectively. 
Thus, the expansion is given in terms of $\epsilon^\frac{1}{2}\,z$, which breaks down when $z$ becomes of order $\epsilon^{-\frac{1}{2}}$.
To obtain the correct behavior at large $z$, we introduce the parameter
\begin{align}
    \rho 
        := 
            m_T\,|x_\perp| 
        =
            O(\epsilon^\frac{1}{2}\,z) \ ,
\end{align}
and expand the one-point functions in $\epsilon$ while fixing $\rho$.
We then find
\begin{align}\label{eq:highT_line_wrap_scalar}
    \begin{aligned}
        \langle\,[\phi_1](x)\,\rangle_{\CD,\,\beta}^{\text{def}}
            &=
                -\frac{\sqrt{N+8}}{4\,\pi\,|x_\perp|}\left[\,e^{-\rho} + O(\epsilon^\frac{1}{2})\,\right] \ , \\
        \langle\,[\phi^2](x)\,\rangle_{\CD,\,\beta}^{\text{def}}
            &=
                \frac{N+8}{16\,\pi^2\,|x_\perp|^2}\left[\,e^{-2\,\rho} + O(\epsilon^\frac{1}{2})\,\right] \ ,
    \end{aligned}
\end{align}
and
\begin{align}\label{eq:highT_line_wrap_stress}
    \begin{aligned}
        F_1(z)
            &=
                \frac{N+8}{288\,\pi^2\,z^4}\left[\,\left(1+2\,\rho-4\,\rho^2\right)e^{-2\,\rho} + O(\epsilon^\frac{1}{2})\,\right] \ , \\
        F_2(z)
            &=
                \frac{N+8}{144\,\pi^2\,z^4}\left[\,\left(1-\rho-\rho^2\right)e^{-2\,\rho} + O(\epsilon^\frac{1}{2})\,\right] \ .
    \end{aligned}
\end{align}
Here, the correction terms are estimated for fixed $\rho$.
Relative to the leading terms, they are of order $\epsilon\,z$, and hence the expansion is valid only when $z \ll \epsilon^{-1}$.
In the region $\epsilon^{-\frac{1}{2}}\ll z\ll\epsilon^{-1}$, where $\rho$ is large, the defect-induced parts decay exponentially.

In the intermediate region $1\ll z\ll\epsilon^{-\frac{1}{2}}$, where $\rho$ is small, these results reproduce the leading behavior of \eqref{eq:bulk_1pt_phi_line} and \eqref{eq:line_bulk_wrap} for large $z$.

In the true high-temperature limit $z\to \infty$ with fixed $\epsilon$, while the corrections to the thermal mass are not negligible, the exponentially decaying behavior is expected to hold as the dimensionally reduced theory has a mass gap.
Such exponential decay has been observed for the one-point function of $[\phi_1]$ in the large-$N$ limit \cite{Barrat:2026ozj}.

\subsection{Pad\'e interpolation between $d=2$ and $d=4$}\label{ss:line_pade}
We focus on the $N=1$ case, where the Wilson-Fisher fixed point is expected to be related to the critical Ising model in $d=2$.
We assume that the low-lying defect primaries flow to those of the two-dimensional Ising model with a magnetic line defect in the limit $\epsilon \to 2$.\footnote{The relation between the two theories is subtle. It is argued in \cite{Zan:2026oyb} that the $d=2$ Ising CFT is only a subsector of the Wilson-Fisher fixed point in the limit $\epsilon \to 2$. For $N>2$, the relation between the Wilson-Fisher fixed point and the non-linear sigma model near two dimensions has also been questioned \cite{DeCesare:2025ukl}.}
At the IR fixed point, the Ising model with the magnetic line defect is described by the product of two copies of the Ising BCFT with the fixed boundary conditions \cite{Cardy:1989ir,Oshikawa:1996ww,Oshikawa:1996dj}, and the spectrum of the defect operators is known exactly.
The defect operators thus belong to the tensor product of two Virasoro vacuum modules.
Excluding the identity, there are six quasi-primary operators on the defect with $\hat{\Delta}\leq 6$ that are even under both the reflection $\tau \to - \tau$ and the exchange of the two copies.
Let $T_L$ and $T_R$ denote the boundary limits of the
holomorphic stress tensors of the two copies of the Ising BCFT, respectively.
For each copy ($X=L,R$), we define the quasi-primary operators of dimensions four and six by
\begin{align}
    \Lambda_X
        &:=
            \,:\!T_X^2\!:
            -\frac{3}{10}\,\partial_\tau^2 T_X \ ,
            \\
    \Xi_X
        &:=
            \,:\!(\partial_\tau^2 T_X)T_X\!:
            -\frac{5}{4}\,:\!(\partial_\tau T_X)^2\!:
            +\frac{5}{168}\,\partial_\tau^4 T_X \ ,
\end{align}
where the colons denote conformal normal ordering.
The resulting parity-even quasi-primaries on the defect are listed
in table \ref{tab:quasi_primary}.

\begin{table}[ht]
    \centering
    \renewcommand{\arraystretch}{1.6}
    \begin{tabular}{ccc}
        \toprule
        $\hat{\Delta}_{\hat{\CO}}$ & quasi-primaries & primaries in $d=4-\epsilon$ \\
        \midrule
        $2$
            & $T_L+T_R$ & $[\hphi_1]$ \\
        \midrule
        \multirow{2}{*}{$4$}
            & $\Lambda_L+\Lambda_R$ & \multirow{2}{*}{$\hat{s}_{+},~\hat{s}'_{+}$}\\
            & $T_L T_R$ & \\
        \midrule
        \multirow{3}{*}{$6$}
            & $\Xi_L+\Xi_R$ & \multirow{3}{*}{$\hat{s}''_{\pm},~\hat{s}''_{0}$}\\
            & $T_L\Lambda_R+\Lambda_L T_R$ & \\
            & $(\partial_\tau^2 T_L)T_R
               +T_L(\partial_\tau^2 T_R)
               -\dfrac{5}{2}\,(\partial_\tau T_L)(\partial_\tau T_R)$ & \\
        \bottomrule
    \end{tabular}
    \caption{
        A basis of parity-even defect quasi-primaries with
        $\hat{\Delta}\leq 6$ in the two-dimensional Ising model
        with a magnetic line defect, excluding the identity.
        The subscripts $L$ and $R$ label the two sides of the
        defect, which are exchanged under transverse reflection.
        The operators are given up to overall normalization.
    }
    \label{tab:quasi_primary}
\end{table}

\begin{figure}[htbp]
    \centering
    \newcommand{\padepanel}[1]{%
        \includegraphics[
            width=0.49\linewidth
        ]{#1}%
    }
    \padepanel{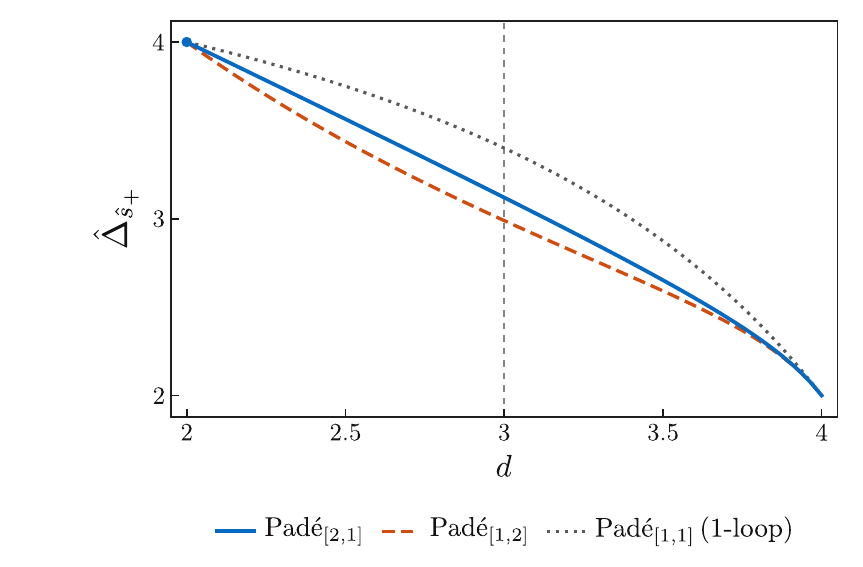}\hfill
    \padepanel{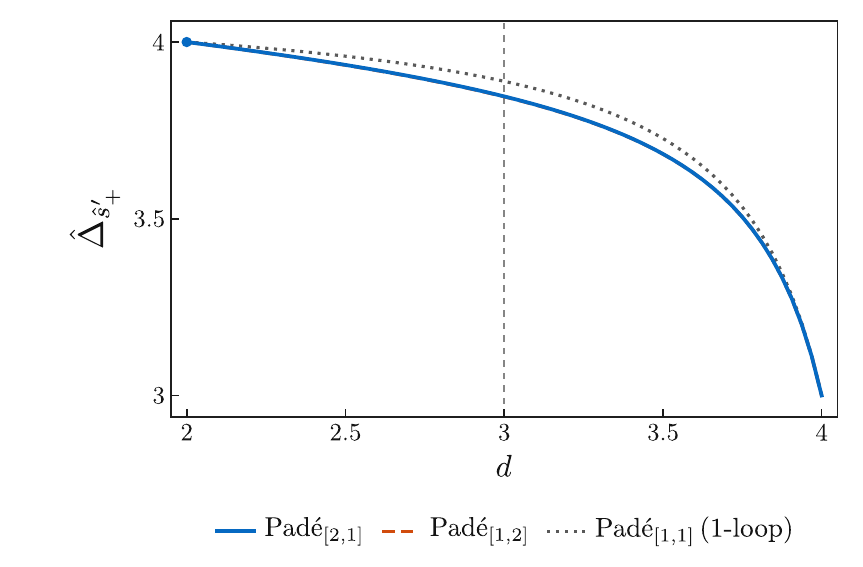}\\[1ex]
    \padepanel{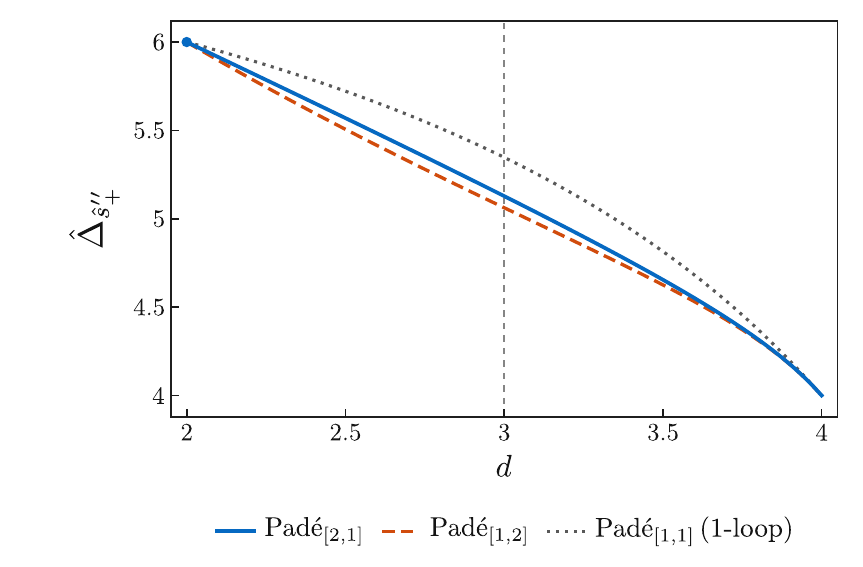}\hfill
    \padepanel{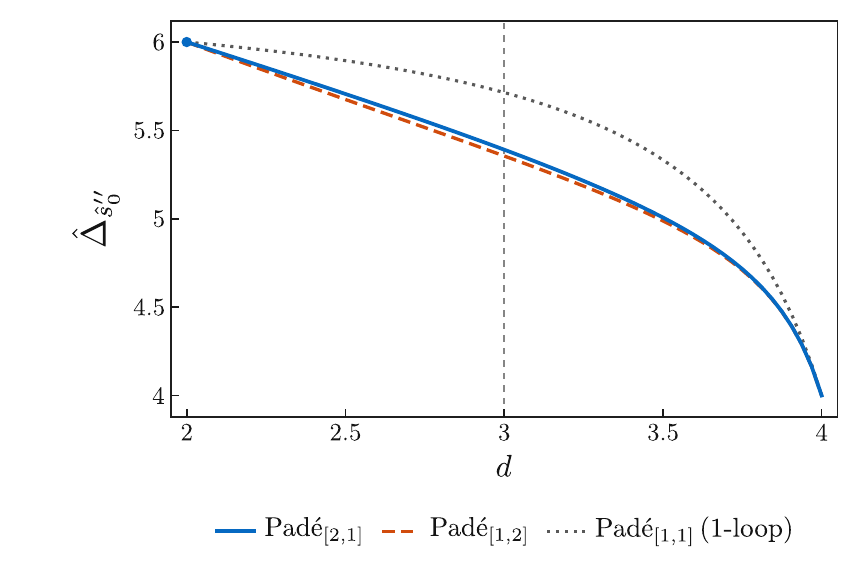}
    \caption{
        Two-sided Pad\'e approximants for the conformal dimensions of
        $\hat{s}_{+}$ and $\hat{s}'_{+}$ (top row) and
        $\hat{s}''_{+}$ and $\hat{s}''_{0}$ (bottom row)
        on the magnetic line defect in the Ising model.
        The solid blue and dashed orange curves use the two-loop
        $\epsilon$-expansion, while the dotted gray curves use
        the one-loop expansion.
        The vertical dashed lines mark $d=3$.
    }
    \label{fig:pade_dimensions}
\end{figure}

The lowest primary operator is identified with the $d=2$ limit of $[\hphi_1]$ \cite{Cuomo:2021kfm}.
For the operators of higher dimension, the defect operator spectrum in $d=2$ alone does not determine which operators approach dimension four and which
approach dimension six.
As a first step, we further assume that the ordering of the conformal dimensions is preserved as $\epsilon \to 2$, i.e., that $\hat{s}_{+}$ and $\hat{s}'_{+}$ flow to the $\hat{\Delta}=4$ sector, while $\hat{s}''_{\pm}$ and $\hat{s}''_{0}$ flow to the $\hat{\Delta}=6$ sector.\footnote{The same identification is assumed for $\hat{s}_{+}$ in \cite{Barrat:2026ozj}.}
We construct two-sided Pad\'e approximants that reproduce both the $\epsilon$-expansion results of section \ref{ss:line_def_op} and the $d=2$ conformal dimensions in table \ref{tab:quasi_primary}, and use them to estimate the conformal dimensions in $d=3$, the most physically relevant case.
We denote by Pad\'e$_{[m,n]}$ the Pad\'e approximant in $\epsilon$ whose numerator and denominator are of degree $m$ and $n$, respectively.
We use the $\epsilon$-expansion to $O(\epsilon)$ for Pad\'e$_{[1,1]}$, and to $O(\epsilon^2)$ for Pad\'e$_{[2,1]}$ and Pad\'e$_{[1,2]}$.
The resulting approximants are shown in figure \ref{fig:pade_dimensions}.
For $\hat{s}''_{-}$, Pad\'e$_{[2,1]}$ and Pad\'e$_{[1,2]}$ have poles at $\epsilon \sim 0.644$ and $0.417$,
respectively. 
We therefore omit $\hat{s}''_{-}$ from the figure, and only use Pad\'e$_{[1,1]}$ to estimate its conformal dimension.

Table \ref{tab:pade_dimensions} compares our estimates in $d=3$ with the results from the fuzzy sphere regularization \cite{Hu:2023ghk,Zhou:2023fqu} and the endpoint bootstrap \cite{Lanzetta:2025xfw}.
Our estimates for $\hat{\Delta}_{\hat{s}_{+}}$ are in good agreement with those from the fuzzy sphere regularization and the endpoint bootstrap.
For $\hat{s}'_{+}$, $\hat{s}''_{\pm}$, and $\hat{s}''_{0}$, the identification with the primaries found by the fuzzy sphere regularization is not clear, and we defer the discussion to section \ref{sec:discussion}.

For other observables such as the DOE coefficients and the thermal one-point functions of the defect operators, the operator identification in $d=2$ depends on the choice of the defect operator basis.
We therefore leave a detailed analysis of these observables for future work (see \cite{Barrat:2026ozj} for a Pad\'e approximant of $\hat{b}_{\hat{\phi}_1}^{\,\text{wrap}}/\sqrt{C_{\hat{\phi}_1}}$).

\begin{table}[htbp]
    \centering
    \small
    \renewcommand{\arraystretch}{1.5}
    \setlength{\tabcolsep}{3.5pt}
    \begin{tabular}{@{}ccccccc@{}}
        \toprule
        \multirow{2}{*}{$\hat{\Delta}_{\hat{\CO}}^{d=2}$}
        & \multirow{2}{*}{$\hat{\CO}$}
        & one-loop
        & \multicolumn{2}{c}{two-loop}
        & \multicolumn{2}{c}{numerical estimates} \\
        \cmidrule(lr){3-3}\cmidrule(lr){4-5}\cmidrule(l){6-7}
        & & Pad\'e$_{[1,1]}$ & Pad\'e$_{[2,1]}$ & Pad\'e$_{[1,2]}$
        & fuzzy sphere~\cite{Hu:2023ghk,Zhou:2023fqu}
        & endpoint bootstrap~\cite{Lanzetta:2025xfw} \\
        \midrule
        $2$ & $[\hphi_1]$
            & $1.667$~\cite{Cuomo:2021kfm} & $1.571$~\cite{Cuomo:2021kfm} & $1.532$~\cite{Cuomo:2021kfm} & $1.63(6),\,1.58(2),\,1.61(5)$ & $1.6081$ \\
        \midrule
        \multirow{2}{*}{$4$}
            & $\hat{s}_{+}$
            & $3.400$ & $3.120$ & $2.990$ & $3.12(10),\,2.96(2),\,3.08(6)$ & $3.1081$ \\
            & $\hat{s}'_{+}$
            & $3.889$ & $3.846$ & $3.845$ & -- & -- \\
        \midrule
        \multirow{3}{*}{$6$}
            & $\hat{s}''_{-}$
            & $4.424$ & -- & -- & -- & -- \\
            & $\hat{s}''_{+}$
            & $5.347$ & $5.128$ & $5.062$ & -- & -- \\
            & $\hat{s}''_{0}$
            & $5.714$ & $5.391$ & $5.355$ & -- & -- \\
        \bottomrule
    \end{tabular}
    \caption{
        The conformal dimensions of the parity-even scalar primaries on the magnetic
        line defect in the three-dimensional Ising model.
        The two-sided Pad\'e approximants use the assumed $d=2$ dimensions
        in the first column. The fuzzy sphere column lists the energy
        spectrum estimate of \cite{Hu:2023ghk} followed, where
        available, by the wave-function overlap estimates from (57)
        and (58) of \cite{Zhou:2023fqu}, in that order.
    }
    \label{tab:pade_dimensions}
\end{table}

\section{Surface defect from localized $\phi^2$ deformation}\label{sec:O(N)_phi2_bulk_int}

In this section, we deform the $\O(N)$ model by the quadratic operator $\phi^2$ integrated over a two-dimensional plane \cite{Trepanier:2023tvb,Raviv-Moshe:2023yvq,Giombi:2023dqs} (see also related works \cite{Shachar:2022fqk,Krishnan:2023cff,Diatlyk:2024ngd,Shachar:2024ubf}):
\begin{align}\label{O(N)_phi2_action}
    I
        =
            I_{\text{WF}} + I_{\text{surface}} \ ,\qquad
    I_{\text{surface}}
        =
            h_0\int \d^2\hat x\,\phi^2 \ .
\end{align}
Unlike the line defect in section \ref{sec:line_defect}, the surface defect preserves the $\O(N)$ symmetry.
This theory is classically conformal when $d=4$.
The bare coupling and the renormalized coupling are related through \cite{Giombi:2023dqs,Diatlyk:2024ngd}
\begin{align}\label{eq:h_counter_surface}
    \begin{aligned}
        h_0
            &=
                M^{\epsilon}\left(h + \frac{\delta_1 h}{\epsilon} + \frac{\delta_2 h}{\epsilon^2} + \cdots\right) \ ,\\
        \delta_1 h
            &=
                \frac{h^2}{\pi} + \frac{N+2}{48\,\pi^2}\,\lambda\,h - \frac{N+2}{48\,\pi^3}\,\lambda\,h^2 - \frac{5\,(N+2)}{9216\,\pi^4}\,\lambda^2\,h + O\left((\lambda,h)^4\right) \ , \\
        \delta_2 h
            &=
                \frac{h^3}{\pi^2} + \frac{N+2}{32\,\pi^3}\,\lambda\,h^2 + \frac{(N+2)(N+5)}{2304\,\pi^4}\,\lambda^2\,h + O\left((\lambda,h)^4\right) \ .
    \end{aligned}
\end{align}
The beta function of the defect coupling is given by
\begin{align}\label{eq:beta_h_surface}
    \beta_{h}
        =
            -\epsilon\, h 
            + 
            \frac{1}{\pi}\,h^2 + \frac{N+2}{48\,\pi^2}\,\lambda\, h
            - \frac{N+2}{24\,\pi^3}\,\lambda\, h^2
            - \frac{5\,(N+2)}{4608\,\pi^4}\,\lambda^2\, h  + O\left((\lambda,h)^4\right) \ .
\end{align}
Hence, at the Wilson-Fisher fixed point \eqref{eq:O(N)_fixed_point} for the bulk coupling, there exists the IR fixed point \cite{Diatlyk:2024ngd}
\begin{align}\label{eq:h_fixed_surface}
    h_{\ast}
        =
            \epsilon\,\frac{6\,\pi}{N+8}
            + 
            \epsilon^2\,\frac{\pi\,(N+2)(11\,N+148)}{2\,(N+8)^3}
            + 
            O(\epsilon^3) \ .
\end{align}

\subsection{DCFT data at zero temperature}
We summarize the DCFT data at zero temperature, which will be used in the later subsections.
We restrict our attention to low-lying defect operators whose conformal dimensions are at most four at $\epsilon = 0$.

The defect local operators are built out of the defect limits of the bulk field $\phi_A$ and its transverse derivatives \cite{Li:2026udh}:
\begin{align}\label{eq:surface_hphi_ht}
    \hphi_A(\hat x)
        :=
            \lim_{|x_\perp|\to 0}\,\phi_A(\hat x, x_\perp) \ ,
    \qquad
    \hatt_{s,A}^{\,i_1\cdots i_s}(\hat x)
        :=
            \lim_{|x_\perp|\to 0}\,\partial_\perp^{\langle i_1}\cdots\partial_\perp^{i_s\rangle}\,\phi_A(\hat x, x_\perp) \ .
\end{align}
The operator $\hatt_{s,A}$ transforms in the rank-$s$ symmetric traceless representation of the transverse rotation $\SO(q)$ with $q=2-\epsilon$ and in the vector representation of $\O(N)$.

In what follows, we consider two classes of operators.
The first class is the $\O(N)$ singlets that appear in the DOE of the stress tensor in the free bulk theory \cite[table 8]{Li:2026udh}, and the quartic operator $(\hphi^2)^2$.
They appear in the DOE of the bulk operators $[\phi^2]$ and $T^{\mu\nu}$, and can have non-vanishing thermal one-point functions.
The second class is the two lowest $\O(N)$ vectors $[\hphi_A]$ and $[\hatt_{1,A}^{\,i}]$, which appear in the DOE of $[\phi_A]$.
Their thermal one-point functions vanish by the $\O(N)$ symmetry, but they will be used when we examine the factorization conjecture in section \ref{sec:interface}.
We write $\hatt_1\cdot\hatt_1 := \hatt_{1,A}^{\,i}\,\hatt_{1,A}^{\,i}$ for the contraction of both the transverse and $\O(N)$ indices.
We list these operators in table \ref{tab:surface_defect_operators} with their conformal dimensions, two-point coefficients, and thermal one-point coefficients.

\begin{table}[ht]
    \centering
    \begin{tabular}{cccccc}
    \toprule
        operators & primaries & $\hD_{\hO}$ & $C_{\hO}$ & $\hat b_{\hO}^{\,\text{wrap}}$ & $\hat b_{\hO}^{\,\text{loc}}$ \\
    \midrule
        $\hphi_A$ & $[\hphi_A]$ & \eqref{eq:surface_hphi} \cite{Diatlyk:2024ngd} & \eqref{eq:surface_hphi} \cite{Diatlyk:2024ngd} & $0$ & $0$ \\
    \cmidrule(lr){1-6}
        $\hatt_{1,A}^{\,i}$ & $[\hatt_{1,A}^{\,i}]$ & \eqref{eq:surface_hatt1} & \eqref{eq:surface_hatt1} & $0$ & $0$ \\
    \midrule
        $\hphi^2$ & $[\hphi^2]$ & \eqref{eq:conformal dimension of phi^2} \cite{Diatlyk:2024ngd} & \eqref{eq:surface_C_hphi2} & \eqref{eq:surface_b_hphi2_wrap} & \eqref{eq:surface_b_hphi2_loc} \\
    \cmidrule(lr){1-6}
        $\hphi\,\hatt_1^{\,i}$ & $\hat D^i$ & $3$ & \eqref{eq:surface Zamolodchikov norm} \cite{Diatlyk:2024ngd} & $0$ & $0$ \\
    \cmidrule(lr){1-6}
        $\hatt_1^{\langle i}\,\hatt_1^{j\rangle}$,~ $\hphi\,\hatt_2^{ij}$ & $\hat{\CT}_\pm^{ij}$ & \eqref{eq:surface_dim_T} & \eqref{eq:surface_C_T} & $0$ & \eqref{eq:surface_b_T_loc} \\
    \cmidrule(lr){1-6}
        $\hphi\,\hat\partial^{\ha}\hatt_1^{\,i}$,~ $(\hat\partial^{\ha}\hphi)\,\hatt_1^{\,i}$ & $\hV^{\ha i}$ & \eqref{eq:surface_V_data} & \eqref{eq:surface_V_data} & $0$ & $0$ \\
    \cmidrule(lr){1-6}
        $\hat\partial^{\langle\ha}\hphi\,\hat\partial^{\hb\rangle}\hphi$,~ $\hphi\,\hat\partial^{\langle\ha}\hat\partial^{\hb\rangle}\hphi$ & $\hW^{\ha\hb}$ & \eqref{eq:surface_W_data} & \eqref{eq:surface_W_data} & \eqref{eq:surface_b_W_wrap} & $0$ \\
    \cmidrule(lr){1-6}
        $(\hphi^2)^2$,~ $\hatt_1\cdot\hatt_1$, & $\hO_A$ & \eqref{eq:surface_dim_O} & \eqref{eq:surface_C_O} & \eqref{eq:surface_b_OA_wrap} & \eqref{eq:surface_b_OA_loc} \\
        $\hphi\,\hat\partial^2\hphi$,~ $\hat\partial_{\ha}\hphi\,\hat\partial^{\ha}\hphi$ & $\hO_\pm$ & \eqref{eq:surface_dim_O} & \eqref{eq:surface_C_O} & \eqref{eq:surface_b_Opm_wrap} & \eqref{eq:surface_b_Opm_loc} \\
    \bottomrule
    \end{tabular}
    \caption{The low-lying defect operators on the surface defect.
    The operators in the first column mix under renormalization in each set.
    The second column shows the defect primaries obtained by the diagonalization at the fixed point.
    The other columns refer to the conformal dimensions, the two-point coefficients, and the thermal one-point coefficients for the wrapping and localized defects.}
    \label{tab:surface_defect_operators}
\end{table}

When the bulk theory is free, the defect theory is a generalized free field theory, and the bilinear primaries are given by the double-twist operators \cite{Li:2026udh}.
In the presence of the bulk interaction, however, this no longer holds and the operators with the same quantum numbers and dimensions at $\epsilon = 0$ can mix under renormalization.
In addition, the quartic operator $(\hphi^2)^2$ mixes with the bilinear operators.
We must diagonalize the mixing of these operators by following the procedure in section \ref{ss:Op_mix}.

The operators of dimension less than four at $\epsilon=0$ do not mix with other operators.
Among them, $\hphi\,\hatt_1^{\,i}$ is proportional to the displacement operator $\hat D^i$, which has the protected dimension $\hD_{\hat D} = 3$.
The operators of dimension four at $\epsilon=0$ form four sets in table \ref{tab:surface_defect_operators}, and mix with each other inside each set.
The first set with spin $(s,j) = (2,0)$ yields two primaries $\hat\CT_{\pm}^{ij}$.
The other sets yield primaries and a descendant after diagonalization.
We will provide their explicit forms in section \ref{sec:defect-defect 2-pt}, together with their conformal dimensions and two-point coefficients.

\subsubsection{Bulk one-point functions}\label{sss:surface_bulk_1pt}

The one-point functions of $[\phi^2]$ and $T^{\mu\nu}$ at zero temperature can be obtained from the two-point function $\langle\,\phi_A(x)\,\phi_A(0)\,\rangle$.
The one-point function of $[\phi^2]$ takes the form of \eqref{bulk 1-pt scalar} with the coefficient \cite{Giombi:2023dqs,Diatlyk:2024ngd}
\begin{align}\label{eq:surface phi2 1-pt}
    a_{\phi^2}
        =
            -\epsilon\,\frac{3\,N}{4\,\pi^2\,(N+8)}
            +
            \epsilon^2\,\frac{N\,\left[\,(N+2)(N-52)-36\,(N+8)\log(\pi\, e^{\gamma_{\text{E}}})\right]}{16\,\pi^2\,(N+8)^3}
            +
            O(\epsilon^3) \ .
\end{align}
The one-point function of the stress tensor also takes the form of \eqref{bulk 1-pt stress}, and we find the one-point coefficient
\begin{align}\label{eq:surface stress 1-pt}
    a_T
        ={}&
        \epsilon^2\,\frac{N}{\pi^2\,(N+8)^2}
        +
        \epsilon^3\,\frac{N}{12\,\pi^2\,(N+8)^2}
            \left[\,
            1
            +
            6\,\log(\pi\,e^{\gamma_{\text{E}}})
            +\frac{2\,(5\,N^2 + 92\,N+56)}{(N+8)^2}
            \,\right]
        +
        O(\epsilon^4)\ ,
\end{align}
where we record the result up to third order for later use.

\subsubsection{Defect-defect two-point functions}\label{sec:defect-defect 2-pt}
Here, we present the conformal dimensions and the two-point coefficients of the defect primaries shown in table \ref{tab:surface_defect_operators}.
We defer the details of the renormalization matrices and the anomalous dimension matrices to appendix \ref{app:surface_defect}.

\subsubsection*{Operator: $[\hphi]$}

The conformal dimension and the two-point coefficient of $[\hphi]$ are calculated up to $O(\epsilon^2)$ in \cite{Diatlyk:2024ngd}:
\begin{align}\label{eq:surface_hphi}
    \begin{aligned}
        \hD_{\hphi}
            &=
                1
                +
                \epsilon\left(\frac{6}{N+8}-\frac{1}{2}\right)
                +
                \epsilon^2\,\frac{(112-N)(N+2)}{4\,(N+8)^3}
                +
                O(\epsilon^3) \ , \\
        C_{\hphi}
            &=
                \frac{1}{4\,\pi^2}
                +
                \epsilon\,\frac{(N-4)\,\log(\pi\,e^{\gamma_\text{E}})}{8\,\pi^2\,(N+8)}
                +
                \frac{\epsilon^2}{192\,\pi^2\,(N+8)^3}\,\bigg[\,12\,(N-112)(N+2)\,\log(\pi\,e^{\gamma_\text{E}}) \\
            &\quad
                +
                (N+8)\left(\,249\,(N+2)+\pi^2\,(N-4)(N+8)+6\,(N-4)^2\,\log^2(\pi\,e^{\gamma_\text{E}})\,\right)\bigg]
                +
                O(\epsilon^3) \ .
    \end{aligned}
\end{align}

\subsubsection*{Operator: $[\hatt_1^{\,i}]$}
We find the conformal dimension and the two-point coefficient:
\begin{align}\label{eq:surface_hatt1}
    \begin{aligned}
    \hD_{\hatt_1}
        &=
            2
            -
            \frac{\epsilon}{2}
            -
            \epsilon^2\,\frac{11\,(N+2)}{4\,(N+8)^2}
            +
            O(\epsilon^3)\ , \\
    C_{\hat t_1}
            &=
                \frac{1}{2\,\pi^2}
                +
                \frac{\epsilon}{4\,\pi^2}
                \left(\,\log(\pi\,e^{\gamma_\text{E}}) -1\,\right)
            \\
            &
            \quad +
                \frac{\epsilon^2}{32\,\pi^2}
                    \Bigg[
                    2\,\log^2(\pi\,e^{\gamma_\text{E}})
                    -4\,\log(\pi\,e^{\gamma_\text{E}})
                    +\frac{\pi^2}{3}
                    +
                    \frac{N+2}{(N+8)^2}
                \left(\, 15 + 44\,\log(\pi\,e^{\gamma_\text{E}})\,\right)
                \Bigg]
            +
            O(\epsilon^3)\ .
    \end{aligned}
\end{align}

\subsubsection*{Operator: $[\hphi^2]$}
The conformal dimension is calculated up to $O(\epsilon^3)$ in \cite{Diatlyk:2024ngd}:
\begin{align}\label{eq:conformal dimension of phi^2}
    \begin{aligned}
        \hD_{\hphi^2}
            &=
                2
                +
                \epsilon\,\frac{6}{N+8}
                -
                \epsilon^2\,\frac{(N+2)(13\,N+44)}{2\,(N+8)^3} \\
            &\quad
                +
                \epsilon^3\,\frac{(N+2)\left(\,3\,N^3 + 124\,N^2 +6544\,N + 31552 + 96\,(N+8)(5\,N+22)\,\zeta(3)\,\right)}{8\,(N+8)^5} \\
            &\quad
                +
                O(\epsilon^4) \ .
    \end{aligned}
\end{align}
We find the two-point coefficient
\begin{align}\label{eq:surface_C_hphi2}
    C_{\hphi^2}
        =
            \frac{N}{8\,\pi^4}\left[\,1-\epsilon\,\frac{N+2+6\,\log(\pi\,e^{\gamma_\text{E}})}{N+8}\,\right]
            +
            O(\epsilon^2) \ .
\end{align}

\subsubsection*{Operator: $[\hphi\,\hatt_1^{\,i}]$}
It follows from the action \eqref{O(N)_phi2_action} that the displacement operator defined by \eqref{eq:displacement_Ward} is given by
\begin{align}\label{eq:surface_displacement}
    \hat D^i
        =
            2\,h_0\,\hphi\,\hatt_1^{\,i}
        =
            2\,M^{\epsilon}\,h\,[\hphi\,\hatt_1^{\,i}] \ .
\end{align}
Thus, we find $[\hphi\,\hatt_1^{\,i}]$ has the conformal dimension $\hD_{\hphi\,\hatt_1} = 3$.
Instead of $[\hphi\,\hatt_1^{\,i}]$, we give the two-point coefficient of the displacement operator
\begin{align}\label{eq:surface Zamolodchikov norm}
    C_{\hat D}
        =
            \epsilon^2\,\frac{18\, N}{\pi^2\,(N+8)^2}
            +
            \epsilon^3\,\frac{3\,N\, \left(5\, N^2+92\,N+56\right)}{\pi^2\,(N+8)^4} 
            +
            O(\epsilon^4)\ ,
\end{align}
which is in agreement with \cite{Diatlyk:2024ngd}.

\subsubsection*{Operators with spin $(s,j)=(2,0)$}
After diagonalizing the mixing between $\hatt_1^{\langle i}\,\hatt_1^{j\rangle}$ and $\hphi\,\hatt_2^{ij}$, we obtain the two primaries
\begin{align}\label{eq:surface_T_pm}
    \begin{aligned}
    \hat\CT_\pm^{ij}
        ={}&
            (1+\epsilon)\,[\hatt_1^{\langle i}\,\hatt_1^{j\rangle}]
            +
            \Bigg[\,\frac{N+20\pm3\,\sqrt{S_{\hat\CT}}}{4\,(N+2)}
            +
            \frac{\epsilon}{8\,(N+2)(N+8)}\bigg(2\,N^2+75\,N+286 \\
        &\qquad
            \pm\frac{6\,N^3+97\,N^2+766\,N+2056}{\sqrt{S_{\hat\CT}}}\bigg)\Bigg]\,[\hphi\,\hatt_2^{ij}]
            +
            O(\epsilon^2) \ ,
    \end{aligned}
\end{align}
where 
\begin{align}
    S_{\hat\CT}
        =
            N^2+8\,N+48 \ .
\end{align}
Their conformal dimensions are given by
\begin{align}\label{eq:surface_dim_T}
    \hD_{\hat{\CT}_\pm}
        &=
            4
            -
            \epsilon\,\frac{N+8\mp\sqrt{S_{\hat\CT}}}{2\,(N+8)} \notag\\
        &\qquad
            -
            \epsilon^2\,\frac{N+2}{12\,(N+8)^3}\left[\,17\,(N+8)\mp\frac{43\,N^2+508\,N+2752}{\sqrt{S_{\hat\CT}}}\,\right]
            +
            O(\epsilon^3)\ .
\end{align}
The two-point coefficients are
\begin{align}\label{eq:surface_C_T}
    \begin{aligned}
        C_{\hat\CT_\pm}
                &=
                    \frac{3\,N\left(3\,S_{\hat\CT}\pm(N+20)\sqrt{S_{\hat\CT}}\right)}{8\,\pi^4\,(N+2)^2}\,\Bigg[\,1+\epsilon\,\Bigg(\frac{N+8\mp\sqrt{S_{\hat\CT}}}{2\,(N+8)}\,\log(\pi\,e^{\gamma_\text{E}}) \\
                &\qquad
                    +
                    \frac{25\,N^3+416\,N^2+3272\,N+9184\mp(N^2-76\,N+24)\sqrt{S_{\hat\CT}}}{24\,(N+8)\,S_{\hat\CT}}\Bigg)\Bigg]
                    +
                    O(\epsilon^2) \ .
    \end{aligned}
\end{align}

\subsubsection*{Operators with spin $(s,j)=(1,1)$}
After diagonalizing the mixing between $\hphi\,\hat\partial^{\hat a}\hatt_1^{\,i}$ and $(\hat\partial^{\hat a}\hphi)\,\hatt_1^{\,i}$, we obtain one primary and one descendant.
The primary is given by
\begin{align}\label{eq:surface_V}
    \hV^{\ha i}
        =
            \left(1-\epsilon\,\frac{N-4}{2\,(N+8)}\right)[\hphi\,\hat\partial^{\ha}\hatt_1^{\,i}]
            -
            \left(2-\epsilon\,\frac{N+5}{N+8}\right)[(\hat\partial^{\ha}\hphi)\,\hatt_1^{\,i}]
            +
            O(\epsilon^2) \ ,
\end{align}
with the conformal dimension and two-point coefficient
\begin{align}\label{eq:surface_V_data}
    \begin{aligned}
        \hD_{\hV}
            &=
                4
                -
                \epsilon\,\frac{N+2}{N+8}
                -
                \epsilon^2\,\frac{(N+2)(7\,N-4)}{2\,(N+8)^3}
                +
                O(\epsilon^3) \ , \\
        C_{\hV}
            &=
                \frac{3\,N}{2\,\pi^4}\left[\,1+\epsilon\left(\frac{N+2}{N+8}\,\log(\pi\,e^{\gamma_\text{E}})-\frac{23\,N+64}{12\,(N+8)}\right)\right]
                +
                O(\epsilon^2) \ .
    \end{aligned}
\end{align}
The descendant is $(1+\epsilon)\,\hat\partial^{\ha}[\hphi\,\hatt_1^{\,i}]$, which is proportional to $\hat\partial^{\ha}\hat D^i$ and has dimension four.

\subsubsection*{Operators with spin $(s,j)=(0,2)$}
After diagonalizing the mixing between $\hat\partial^{\langle\ha}\hphi\,\hat\partial^{\hb\rangle}\hphi$ and $\hphi\,\hat\partial^{\langle\ha}\hat\partial^{\hb\rangle}\hphi$, we obtain one primary and one descendant.
The primary is given by
\begin{align}\label{eq:surface_W}
    \hW^{\ha\hb}
        =
            -
            [\hat\partial^{\langle\ha}\hphi\,\hat\partial^{\hb\rangle}\hphi]
            +
            \left(\frac{1}{2}+\epsilon\,\frac{3}{4\,(N+8)}\right)[\hphi\,\hat\partial^{\langle\ha}\hat\partial^{\hb\rangle}\hphi]
            +
            O(\epsilon^2) \ ,
\end{align}
with the conformal dimension and two-point coefficient
\begin{align}\label{eq:surface_W_data}
    \begin{aligned}
        \hD_{\hW}
            &=
                4
                -
                \epsilon\,\frac{N-4}{N+8}
                -
                \epsilon^2\,\frac{(N+2)(N-52)}{(N+8)^3}
                +
                O(\epsilon^3) \ , \\
        C_{\hW}
            &=
                \frac{3\,N}{4\,\pi^4}\left[\,1+\epsilon\left(\frac{N-4}{N+8}\,\log(\pi\,e^{\gamma_\text{E}})-\frac{11\,N-56}{12\,(N+8)}\right)\right]
                +
                O(\epsilon^2) \ .
    \end{aligned}
\end{align}
The descendant is $(1+\epsilon)\,\hat\partial^{\langle\ha}\hat\partial^{\hb\rangle}[\hphi^2]$, which has dimension $\hD_{\hphi^2}+2$.

\subsubsection*{Operators with spin $(s,j)=(0,0)$}

After diagonalizing the mixing between $(\hphi^2)^2$, $\hatt_1\cdot\hatt_1$, $\hphi\,\hat\partial^2\hphi$, and $\hat\partial_{\ha}\hphi\,\hat\partial^{\ha}\hphi$, we obtain three primaries and one descendant.
The three primaries are given by
\begin{align}\label{eq:surface_O}
    \begin{aligned}
        \hO_A
            &=
                (1+\epsilon)\,[(\hphi^2)^2]
                +
                \epsilon\left(
                    r_{112}\,[\hatt_1\cdot\hatt_1]
                    +
                    r_{113}\,[\hphi\,\hat\partial^2\hphi]
                    +
                    r_{114}\,[\hat\partial_{\ha}\hphi\,\hat\partial^{\ha}\hphi]
                \right)
                +
                O(\epsilon^2) \ , \\
        \hO_\pm
            &=
                (1+\epsilon)\,[\hatt_1\cdot\hatt_1]
                +
                \left(\rho_\pm+\epsilon\,r^{(1)}_\pm\right)[\hphi\,\hat\partial^2\hphi]
                -
                \left(\rho_\pm-\epsilon\,r^{(2)}_\pm\right)[\hat\partial_{\ha}\hphi\,\hat\partial^{\ha}\hphi] \\
            &\qquad
                +
                \epsilon\,r^{(3)}_\pm\,[(\hphi^2)^2]
                +
                O(\epsilon^2) \ ,
    \end{aligned}
\end{align}
where
\begin{align}\label{eq:surface_rho}
    S_{\hO}
        =
            N^2-4\,N+132 \ ,
    \qquad
    \rho_\pm
        =
            \frac{N-34\mp3\,\sqrt{S_{\hO}}}{4\,(N+2)} \ .
\end{align}
The coefficients $r_{112}$, $r_{113}$, $r_{114}$, and $r^{(k)}_\pm$ $(k=1,2,3)$ of the $O(\epsilon)$ terms are given in \eqref{eq:surface_r_scalar}.

The conformal dimensions of the primaries are given by
\begin{align}\label{eq:surface_dim_O}
    \begin{aligned}
        \hD_{\hO_A}
            &=
                4
                +
                \epsilon\,\frac{24}{N+8}
                -
                \epsilon^2\,\frac{35\,N^2+398\,N+1664}{(N+8)^3}
                +
                O(\epsilon^3) \ , \\
        \hD_{\hO_\pm}
            &=
                4
                -
                \epsilon\,\frac{N+2\mp \sqrt{S_{\hO}}}{2\,(N+8)} \\
            &\qquad
                -
                \epsilon^2\,\frac{N+2}{12\,(N+8)^3}\left[\,11\,N-92\mp\frac{37\,N^2+274\,N+6664}{\sqrt{S_{\hO}}}\,\right]
                +
                O(\epsilon^3) \ .
    \end{aligned}
\end{align}
The two-point coefficients are
\begin{align}\label{eq:surface_C_O}
    \begin{aligned}
        C_{\hO_A}
            &=
                \frac{N\,(N+2)}{32\,\pi^8}\left[\,1-\epsilon\,\frac{24}{N+8}\,\log(\pi\,e^{\gamma_\text{E}})\,\right]
                +
                O(\epsilon^2) \ , \\
        C_{\hO_\pm}
            &=
                \frac{3\,N\left(3\,S_{\hO}\mp(N-34)\sqrt{S_{\hO}}\right)}{4\,\pi^4\,(N+2)^2}\,\Bigg[\,1+\epsilon\,\Bigg(\frac{N+2\mp\sqrt{S_{\hO}}}{2\,(N+8)}\,\log(\pi\,e^{\gamma_\text{E}}) \\
            &\qquad
                +
                \frac{11\,N^3+4\,N^2+2020\,N+5840\pm(N^2+62\,N-168)\sqrt{S_{\hO}}}{12\,(N+8)\,S_{\hO}}\Bigg)\Bigg]
                +
                O(\epsilon^2) \ .
    \end{aligned}
\end{align}
The descendant is $(1+\epsilon)\,\hat\partial^2[\hphi^2]$ with dimension $\hD_{\hphi^2}+2$.

\subsubsection{Bulk-defect two-point functions and DOE coefficients}
We list the DOE coefficients of the bulk operators $[\phi_A]$, $[\phi^2]$, and $T^{\mu\nu}$ for the defect primaries shown in table \ref{tab:surface_defect_operators}.
We calculate these coefficients from the corresponding bulk-defect two-point coefficients by dividing them by the two-point coefficients $C_{\hO}$ obtained in section \ref{sec:defect-defect 2-pt}.
The coefficients for $[\phi^2]$ and $T^{\mu\nu}$ are summarized in table \ref{tab:surface_DOE}.

\subsubsection*{Bulk operator: $[\phi_A]$}
Among the operators in table \ref{tab:surface_defect_operators}, only the $\O(N)$ vectors $[\hphi_A]$ and $[\hatt_{1,A}^{\,i}]$ appear in the DOE of the bulk operator $[\phi_A]$.
The DOE coefficient of $[\hphi]$ is calculated up to $O(\epsilon^2)$ in \cite{Diatlyk:2024ngd}:
\begin{align}
    \begin{aligned}
        b_{\phi\hphi}
            &=
                1
                +
                \epsilon\,\frac{3\,\log(\pi\,e^{\gamma_\text{E}})}{N+8}
                +
                \frac{\epsilon^2}{8\,(N+8)^2}\,\bigg[\,36\,\log^2(\pi\,e^{\gamma_\text{E}}) \\
            &\qquad
                -
                \frac{2\,(N-52)(N+2)}{N+8}\,\log(\pi\,e^{\gamma_\text{E}})
                +
                \pi^2\,(N+8)
                -
                24\,(N+2)\,\bigg]
                +
                O(\epsilon^3) \ .
    \end{aligned}
\end{align}
We also calculate the DOE coefficient of $[\hatt_1]$:
\begin{align}
    b_{\phi\hat t_1}
        =
            1
            -
            \epsilon^2\,\frac{3\,(N+2)}{4\,(N+8)^2}
        \left(\,1 + 2\,\log(\pi\,e^{\gamma_\text{E}})\,\right)
        +O(\epsilon^3)\ .
\end{align}

\subsubsection*{Bulk operators: $[\phi^2]$ and $T^{\mu\nu}$}
The DOE coefficients of the $\O(N)$ singlets are listed in table \ref{tab:surface_DOE}.

\begin{table}[ht]
    \centering
    \renewcommand{\arraystretch}{1.4}
    \setlength{\tabcolsep}{4.5pt}
    \begin{tabular}{cccl}
    \toprule
        $(s,j)$ & $\hO$ & $b_{\phi^2\hO}$ & \multicolumn{1}{c}{$b_{T\hO}$} \\
    \midrule
    $(0,0)$ & $\hat{\bm{1}}$ & $a_{\phi^2}$: \eqref{eq:surface phi2 1-pt} & $a_T$: \eqref{eq:surface stress 1-pt} \\
    \cmidrule(lr){1-4}
        $(0,0)$ & $[\hphi^2]$ & $1+\epsilon\,\frac{6\,\log(\pi\,e^{\gamma_\text{E}})}{N+8}$ & $b^{(1)}=O(\epsilon^2)$,~ $b^{(2)}=-\epsilon\,\frac{2}{N+8}$ \\
    \cmidrule(lr){1-4}
        \multirow{3}{*}{$(1,0)$} & \multirow{3}{*}{$\hat D^i$} & \multirow{3}{*}{$\frac{N+8}{6\,\pi\,\epsilon}+\frac{\log(\pi\,e^{\gamma_\text{E}})}{2\,\pi}-\frac{(N+2)(11\,N+148)}{72\,\pi\,(N+8)}$} & $b^{(1)}=\frac{1}{12\,\pi}\left[\,1+\epsilon\left(\frac{\log(\pi\,e^{\gamma_\text{E}})}{2}+\frac{5}{6}\right)\right]$ \\
        & & & $b^{(2)}=-\frac{1}{6\,\pi}\left[\,1+\epsilon\left(\frac{\log(\pi\,e^{\gamma_\text{E}})}{2}-\frac{1}{6}\right)\right]$ \\
        & & & $b^{(3)}=\frac{2}{3\,\pi}\left[\,1+\epsilon\left(\frac{\log(\pi\,e^{\gamma_\text{E}})}{2}+\frac{1}{12}\right)\right]$ \\
    \cmidrule(lr){1-4}
        \multirow{2}{*}{$(2,0)$} & \multirow{2}{*}{$\hat\CT_\pm^{ij}$} & \multirow{2}{*}{\eqref{eq:surface_DOE_phi2_T}} & $b^{(1)}=-b^{(2)}=\frac{1}{8}\,b^{(3)}=\pm\epsilon\,\frac{2\,(N+2)}{3\,(N+8)\,\sqrt{S_{\hat\CT}}}$ \\
        & & & $b^{(4)}$: \eqref{eq:surface_DOE_b4_T} \\
    \cmidrule(lr){1-4}
        \multirow{2}{*}{$(1,1)$} & \multirow{2}{*}{$\hV^{\ha i}$} & \multirow{2}{*}{$0$} & $b^{(1)}=\epsilon\,\frac{4}{N+8}$ \\
        & & & $b^{(2)}=-\frac{2}{3}-\epsilon\,\frac{N+2+6\,\log(\pi\,e^{\gamma_\text{E}})}{3\,(N+8)}$ \\
    \cmidrule(lr){1-4}
        $(0,2)$ & $\hW^{\ha\hb}$ & $0$ & $b=-\frac{2}{3}+\epsilon\,\frac{1-12\,\log(\pi\,e^{\gamma_\text{E}})}{3\,(N+8)}$ \\
    \cmidrule(lr){1-4}
        \multirow{2}{*}{$(0,0)$} & $\hO_A$ & $\epsilon\,\frac{36\,\pi^2\,(N+24)}{(N+8)(13\,N+296)}$ & $b^{(1)}=-\epsilon\,\frac{48\,\pi^2}{(N+8)(13\,N+296)}$,~ $b^{(2)}=O(\epsilon^2)$ \\
        & $\hO_\pm$ & \eqref{eq:surface_DOE_phi2_O} & $b^{(1)}$: \eqref{eq:stress O pm first},~ $b^{(2)}=\mp\epsilon\,\frac{2\,(N+2)}{3\,(N+8)\,\sqrt{S_{\hO}}}$ \\
    \bottomrule
    \end{tabular}
    \caption{The DOE coefficients of $[\phi^2]$ and $T^{\mu\nu}$ up to $O(\epsilon)$, except for $b_{\phi^2\hat D}$, which is given up to $O(\epsilon^0)$.
    The first row shows the coefficients of the defect identity in the DOEs \eqref{scalar DOE} and \eqref{stress_DOE}.
    Here, $b^{(I)}$ stands for $b^{(I)}_{T\hO}$.
    The coefficients $b_{\phi^2\hO}$ vanish for $\hV^{\ha i}$ and $\hW^{\ha\hb}$, as only the defect primaries with $j=0$ appear in the DOE \eqref{scalar DOE} of a bulk scalar primary.}
    \label{tab:surface_DOE}
\end{table}

For the displacement operator $\hat D^i$, the DOE coefficients are fixed by the Ward identities as \cite{Billo:2016cpy}
\begin{align}\label{eq:surface_Ward_D}
    \begin{aligned}
        b_{\phi^2\hat D}
            &=
                -\frac{2\,\Delta_{\phi^2}}{\pi}\,\frac{a_{\phi^2}}{C_{\hat D}} \ ,
        \qquad &
        b^{(1)}_{T\hat D}
            &=
                -\frac{1}{2}\,b^{(2)}_{T\hat D} + \frac{2-q}{4\,q}\,b^{(3)}_{T\hat D} \ , \\
        b^{(2)}_{T\hat D}
            &=
                \frac{1}{2}\,b^{(3)}_{T\hat D} - \frac{1}{\Omega_{q-1}} \ ,
        \qquad &
        b^{(3)}_{T\hat D}
            &=
                \frac{12}{\pi}\,\frac{a_T}{C_{\hat D}} \ ,
    \end{aligned}
\end{align}
where $\Omega_{q-1} = 2\,\pi^\frac{q}{2}/\Gamma(\frac{q}{2})$ is the volume of the unit sphere $\mathbb{S}^{q-1}$.
Substituting \eqref{eq:surface phi2 1-pt}, \eqref{eq:surface stress 1-pt}, and \eqref{eq:surface Zamolodchikov norm}, we obtain the coefficients in table \ref{tab:surface_DOE}.

The coefficients for the defect primaries with spin $(s,j)=(0,0)$ satisfy the relation \eqref{eq:stress_DOE_conservation} with $p=2$ and $q=2-\epsilon$.
This explains why $b^{(1)}_{T\hphi^2}$ and $b^{(2)}_{T\hO_A}$ are of order $\epsilon^2$.
The coefficients for the other spins are also consistent with the constraints that follow from the conservation law in \cite{Li:2026udh}.

In what follows, we present the coefficients omitted in table \ref{tab:surface_DOE}.

For $\hat\CT_\pm^{ij}$ with spin $(s,j)=(2,0)$, we find the DOE coefficients
\begin{align}\label{eq:surface_DOE_phi2_T}
    \begin{aligned}
        b_{\phi^2\hat\CT_\pm}
            ={}&
                \frac{1}{2}\left(1\pm\frac{N-4}{\sqrt{S_{\hat\CT}}}\right)
                -
                \frac{\epsilon}{2}\,\Bigg[\,1
                \pm
                \frac{1}{3\,(N+8)\,\sqrt{S_{\hat\CT}}}\bigg(3\,N^2
                +
                22\,N
                -
                72 \\
            &\qquad
                -
                12\,(N+2)\,\log(\pi\,e^{\gamma_\text{E}})
                -
                \frac{8\,(83\,N+184)}{S_{\hat\CT}}\bigg)\Bigg]
                +
                O(\epsilon^2) \ ,
    \end{aligned}
\end{align}
and
\begin{align}\label{eq:surface_DOE_b4_T}
    \begin{aligned}
        b^{(4)}_{T\hat\CT_\pm}
            ={}&
                \frac{1}{3}\left(1\mp\frac{N+8}{\sqrt{S_{\hat\CT}}}\right)
                -
                \frac{\epsilon}{6\,(N+8)}\,\Bigg[\,2\,N+15
                \mp
                \frac{1}{3\,\sqrt{S_{\hat\CT}}}\bigg(6\,N^2
                +
                81\,N
                +
                500 \\
            &\qquad
                -
                12\,(N+2)\,\log(\pi\,e^{\gamma_\text{E}})
                -
                \frac{8\,(37\,N+812)}{S_{\hat\CT}}\bigg)\Bigg]
                +
                O(\epsilon^2) \ .
    \end{aligned}
\end{align}

For $\hO_\pm$ with spin $(s,j)=(0,0)$, we find
\begin{align}\label{eq:surface_DOE_phi2_O}
    \begin{aligned}
        b_{\phi^2\hO_\pm}
            ={}&
                \frac{1}{4}\left(1\pm\frac{N-10}{\sqrt{S_{\hO}}}\right)
                -
                \frac{\epsilon}{8}\,\Bigg[\,1
                \pm
                \frac{1}{3\,(N+8)\,\sqrt{S_{\hO}}}\bigg(3\,N^2
                +
                14\,N
                +
                96 \\
            &\qquad
                -
                24\,(N+2)\,\log(\pi\,e^{\gamma_\text{E}})
                -
                \frac{32\,(79\,N+1490)}{S_{\hO}}\bigg)\Bigg]
                +
                O(\epsilon^2) \ ,
    \end{aligned}
\end{align}
and
\begin{align}\label{eq:stress O pm first}
    \begin{aligned}
        b^{(1)}_{T\hO_\pm}
            ={}&
                \frac{1}{24}\left(1\mp\frac{N+14}{\sqrt{S_{\hO}}}\right)
                -
                \frac{\epsilon}{48\,(N+8)}\,\Bigg[\,N+4
                \mp
                \frac{1}{3\,\sqrt{S_{\hO}}}\bigg(3\,N^2
                +
                6\,N
                +
                536 \\
            &\qquad
                -
                48\,(N+2)\,\log(\pi\,e^{\gamma_\text{E}})
                +
                \frac{64\,(103\,N-838)}{S_{\hO}}\bigg)\Bigg]
                +
                O(\epsilon^2) \ .
    \end{aligned}
\end{align}

\subsection{Thermal one-point functions}
We present the results of the thermal one-point functions of the defect and bulk operators for the wrapping and localized defects.

\subsubsection{Defect operators}
The thermal one-point coefficients $\hat b_{\hO}^{\,\text{wrap}}$ and $\hat b_{\hO}^{\,\text{loc}}$ are defined by \eqref{thermal 1-pt defect wrapping} and \eqref{thermal 1-pt defect localized}.
We summarize these coefficients for the $\O(N)$ singlets up to $O(\epsilon^\frac{1}{2})$ in table \ref{tab:surface_thermal}.
The entries with zeros follow from the selection rules in sections \ref{sss:wrapping} and \ref{sss:localized}.

\begin{table}[ht]
    \centering
    \renewcommand{\arraystretch}{1.5}
    \begin{tabular}{cccc}
    \toprule
        $(s,j)$ & $\hO$ & $\hat b_{\hO}^{\,\text{wrap}}$ & $\hat b_{\hO}^{\,\text{loc}}$ \\
    \midrule
        $(0,0)$ & $[\hphi^2]$ & \multicolumn{2}{c}{$\frac{N}{12}\left[\,1-\epsilon^\frac{1}{2}\,\sqrt{\frac{6\,(N+2)}{N+8}}\,\right]$} \\
    \cmidrule(lr){1-4}
        $(1,0)$ & $\hat D^i$ & $0$ & $0$ \\
    \cmidrule(lr){1-4}
        $(2,0)$ & $\hat\CT_\pm^{ij}$ & $0$ & $-\frac{N\,\pi^2}{30\,(N+2)}\left(N-4\mp\sqrt{S_{\hat\CT}}\right)$ \\
    \cmidrule(lr){1-4}
        $(1,1)$ & $\hV^{\ha i}$ & $0$ & $0$ \\
    \cmidrule(lr){1-4}
        $(0,2)$ & $\hW^{\ha\hb}$ & $\frac{N\,\pi^2}{15}$ & $0$ \\
    \cmidrule(lr){1-4}
        \multirow{2}{*}{$(0,0)$} & $\hO_A$ & \multicolumn{2}{c}{$\frac{N\,(N+2)}{144}\left[\,1-2\,\epsilon^\frac{1}{2}\,\sqrt{\frac{6\,(N+2)}{N+8}}\,\right]$} \\
        & $\hO_\pm$ & $\frac{N\,\pi^2}{30\,(N+2)}\left(N-10\mp\sqrt{S_{\hO}}\right)$ & $-\frac{N\,\pi^2}{30\,(N+2)}\left(N-10\mp\sqrt{S_{\hO}}\right)$ \\
    \bottomrule
    \end{tabular}
    \caption{The thermal one-point coefficients of the defect operators up to $O(\epsilon^\frac{1}{2})$.
    For $[\hphi^2]$ and $\hO_A$, the coefficients for the wrapping and localized defects are the same at this order.}
    \label{tab:surface_thermal}
\end{table}

In what follows, we present the non-vanishing coefficients up to $O(\epsilon)$.
The terms of order $\epsilon^\frac{1}{2}$ and $\epsilon\log\epsilon$ can appear due to the thermal resummation described in section \ref{ss:Thermal_1pt_resum}.

\subsubsection*{Operator: $[\hphi^2]$}
For the wrapping defect, we find
\begin{align}\label{eq:surface_b_hphi2_wrap}
    \begin{aligned}
        \hat b_{\hphi^2}^{\,\text{wrap}}
            ={}&
                \frac{N}{12}\,\Bigg[\,1
                -
                \epsilon^\frac{1}{2}\,\sqrt{\frac{6\,(N+2)}{N+8}}
                +
                \frac{\epsilon}{N+8}\,\bigg((N+2)\left(3+\log(2\,\pi)\right) \\
            &\qquad
                -
                3\,\log(\pi\,e^{\gamma_\text{E}})
                -
                (N-4)\,\frac{\zeta'(2)}{\zeta(2)}\bigg)\Bigg]
                +
                O(\epsilon^\frac{3}{2}) \ .
    \end{aligned}
\end{align}
For the localized defect, we find
\begin{align}\label{eq:surface_b_hphi2_loc}
    \begin{aligned}
        \hat b_{\hphi^2}^{\,\text{loc}}
            ={}&
                \frac{N}{12}\,\Bigg[\,1
                -
                \epsilon^\frac{1}{2}\,\sqrt{\frac{6\,(N+2)}{N+8}}
                +
                \frac{\epsilon}{N+8}\,\bigg(3\,N+(N+2)\,\log(2\,\pi) \\
            &\qquad
                +
                15\,\log(\pi\,e^{\gamma_\text{E}})
                +
                9\,\log\left(\epsilon\,\frac{8\,(N+2)}{3\,(N+8)}\right)
                -
                (N+14)\,\frac{\zeta'(2)}{\zeta(2)}\bigg)\Bigg]
                +
                O(\epsilon^\frac{3}{2}) \ .
    \end{aligned}
\end{align}
\subsubsection*{Operators with spin $(s,j)=(2,0)$}
The primaries $\hat\CT_\pm^{ij}$ have non-vanishing coefficients only for the localized defect:
\begin{align}\label{eq:surface_b_T_loc}
    \begin{aligned}
        \hat b_{\hat\CT_\pm}^{\,\text{loc}}
            ={}&
                -\frac{N\,\pi^2\left(N-4\mp\sqrt{S_{\hat\CT}}\right)}{30\,(N+2)}\,\Bigg[\,1
                +
                \frac{\epsilon}{N+8}\,\Bigg(\frac{N+8\mp\sqrt{S_{\hat\CT}}}{4}\,\log(\pi\,e^{\gamma_\text{E}}) \\
            &\qquad
                +
                \frac{5\left(N+8\pm\sqrt{S_{\hat\CT}}\right)}{8}\,\frac{\zeta'(2)}{\zeta(2)}
                -
                \frac{9\,(N+8)\pm\sqrt{S_{\hat\CT}}}{8}\,\frac{\zeta'(4)}{\zeta(4)} \\
            &\qquad
                -
                \frac{1}{96}\left(47\,N-128\mp\frac{49\,N^2+400\,N+1072}{\sqrt{S_{\hat\CT}}}\right)\Bigg)\Bigg]
                +
                O(\epsilon^\frac{3}{2}) \ .
    \end{aligned}
\end{align}
\subsubsection*{Operators with spin $(s,j)=(0,2)$}
The primary $\hW^{\ha\hb}$ has a non-vanishing coefficient only for the wrapping defect:
\begin{align}\label{eq:surface_b_W_wrap}
    \hat b_{\hW}^{\,\text{wrap}}
        =
            \frac{N\,\pi^2}{15}\,\Bigg[\,1
            +
            \frac{\epsilon}{N+8}\,\Bigg((N-4)\left(\frac{\log(\pi\,e^{\gamma_\text{E}})}{2}-\frac{\zeta'(4)}{\zeta(4)}\right)-2\,N+1\Bigg)\Bigg]
            +
            O(\epsilon^\frac{3}{2}) \ .
\end{align}

\subsubsection*{Operators with spin $(s,j)=(0,0)$}
For the wrapping defect, we find
\begin{align}\label{eq:surface_b_OA_wrap}
    \begin{aligned}
        \hat b_{\hO_A}^{\,\text{wrap}}
            ={}&
                \frac{N\,(N+2)}{144}\,\Bigg[\,1
                -
                2\,\epsilon^\frac{1}{2}\,\sqrt{\frac{6\,(N+2)}{N+8}} \\
            &\quad
                +
                \frac{\epsilon}{N+8}\,\bigg(13\,N+\frac{108}{5}-\frac{288}{5\,(13\,N+296)}
                +
                2\,(N+2)\,\log(2\,\pi) \\
            &\qquad
                -
                12\,\log(\pi\,e^{\gamma_\text{E}})
                -
                2\,(N-16)\,\frac{\zeta'(2)}{\zeta(2)}
                -
                12\,\frac{\zeta'(4)}{\zeta(4)}\bigg)\Bigg]
                +
                O(\epsilon^\frac{3}{2}) \ ,
    \end{aligned}
\end{align}
and
\begin{align}\label{eq:surface_b_Opm_wrap}
    \begin{aligned}
        \hat b_{\hO_\pm}^{\,\text{wrap}}
            ={}&
                \frac{N\,\pi^2\left(N-10\mp\sqrt{S_{\hO}}\right)}{30\,(N+2)}\,\Bigg[\,1 \\
            &\quad
                +
                \frac{\epsilon}{N+8}\,\Bigg(\frac{N+2\mp\sqrt{S_{\hO}}}{2}\left(\frac{\log(\pi\,e^{\gamma_\text{E}})}{2}-\frac{\zeta'(4)}{\zeta(4)}\right) \\
            &\qquad
                +
                \frac{1}{48}\left(5\,N^2-18\,N+4\pm\frac{5\,N^3+12\,N^2+680\,N+2072}{\sqrt{S_{\hO}}}\right)\Bigg)\Bigg] \\
            &
                +
                \epsilon\,\frac{N\,(N+2)}{144}\,r^{(3)}_\pm
                +
                O(\epsilon^\frac{3}{2}) \ .
    \end{aligned}
\end{align}

For the localized defect, we find
\begin{align}\label{eq:surface_b_OA_loc}
    \begin{aligned}
        \hat b_{\hO_A}^{\,\text{loc}}
            ={}&
                \frac{N\,(N+2)}{144}\,\Bigg[\,1
                -
                2\,\epsilon^\frac{1}{2}\,\sqrt{\frac{6\,(N+2)}{N+8}} \\
            &\quad
                +
                \frac{\epsilon}{N+8}\,\bigg(13\,N+\frac{48}{5}+\frac{288}{5\,(13\,N+296)}
                +
                2\,(N+2)\,\log(2\,\pi) \\
            &\qquad
                +
                24\,\log(\pi\,e^{\gamma_\text{E}})
                +
                18\,\log\left(\epsilon\,\frac{8\,(N+2)}{3\,(N+8)}\right) \\
            &\qquad
                -
                2\,(N+2)\,\frac{\zeta'(2)}{\zeta(2)}
                -
                12\,\frac{\zeta'(4)}{\zeta(4)}\bigg)\Bigg]
                +
                O(\epsilon^\frac{3}{2}) \ ,
    \end{aligned}
\end{align}
and
\begin{align}\label{eq:surface_b_Opm_loc}
    \begin{aligned}
        \hat b_{\hO_\pm}^{\,\text{loc}}
            ={}&
                -\frac{N\,\pi^2\left(N-10\mp\sqrt{S_{\hO}}\right)}{30\,(N+2)}\,\Bigg[\,1
                +
                \frac{\epsilon}{N+8}\,\Bigg(\frac{N+2\mp\sqrt{S_{\hO}}}{4}\,\log(\pi\,e^{\gamma_\text{E}}) \\
            &\qquad
                +
                \frac{5\left(N+14\pm\sqrt{S_{\hO}}\right)}{8}\,\frac{\zeta'(2)}{\zeta(2)}
                -
                \frac{9\,N+78\pm\sqrt{S_{\hO}}}{8}\,\frac{\zeta'(4)}{\zeta(4)} \\
            &\qquad
                -
                \frac{1}{96}\left(10\,N^2+45\,N-634\pm\frac{10\,N^3-87\,N^2+1212\,N-1900}{\sqrt{S_{\hO}}}\right)\Bigg)\Bigg] \\
            &
                +
                \epsilon\,\frac{N\,(N+2)}{144}\,r^{(3)}_\pm
                +
                O(\epsilon^\frac{3}{2}) \ .
    \end{aligned}
\end{align}
The last terms in \eqref{eq:surface_b_Opm_wrap} and \eqref{eq:surface_b_Opm_loc} are the contributions of $[(\hphi^2)^2]$ in \eqref{eq:surface_O}, and $r^{(3)}_\pm$ is given in \eqref{eq:surface_r_scalar}. 

\subsubsection{Bulk operators}
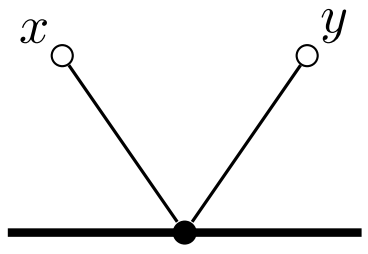
\begin{figure}[!ht]
    \centering
    \begin{tikzpicture}[scale=0.9, every node/.style={font=\small}]
        \tikzset{
            defect/.style={line width=1.6pt},
            prop/.style={line width=0.6pt},
            vtx/.style={circle, fill=black, inner sep=1.6pt},
            bulk/.style={circle, draw, fill=white, inner sep=1.4pt}
        }
        \draw[defect] (-1.3,0) -- (1.3,0);
        \node[vtx] (v1) at (0,0) {};
        \node[bulk] (x) at (-0.9,1.3) {};
        \node[bulk] (y) at (0.9,1.3) {};
        \draw[prop] (x) -- (v1) -- (y);
        \node[above left=-2pt] at (x) {$x$};
        \node[above right=-2pt] at (y) {$y$};
    \end{tikzpicture}
    \caption{The diagram contributing to the defect-induced parts of the thermal one-point functions of $[\phi^2]$ and $T^{\mu\nu}$ at $O(\epsilon)$.
    The surface defect is shown as the thick line.
    }
    \label{fig:surface defect 1 insertion}
\end{figure}

We turn to the thermal one-point functions of the bulk operators $[\phi^2]$ and $T^{\mu\nu}$, whose decomposition into the bulk and defect-induced parts takes the form of \eqref{thermal 1-pt decomposition}.
The bulk parts for $[\phi^2]$ and $T^{\mu\nu}$ are given in \eqref{eq:bulk homogeneous phi2} and \eqref{eq:thermal 1-pt of homogeneous stress}.
Up to first order in $\epsilon$, the only diagram contributing to the defect-induced part is the one in figure \ref{fig:surface defect 1 insertion}. 

\subsubsection*{Wrapping defect}
For the wrapping defect, we calculate the functions $f(z)$ and $F_i(z)$ that appear in the defect-induced part of the thermal one-point functions \eqref{thermal 1-pt bulk wrapping}.
By expanding the one-point functions in $\epsilon$ with $z$ fixed, we find
\begin{align}\label{eq:surface_bulk_wrap}
    \begin{aligned}
        f(z)
            &=
                -\epsilon\,\frac{3\,N}{4\,\pi^2\,(N+8)}\,\CI_1[0,0](z)
                +
                O(\epsilon^\frac{3}{2}\log\epsilon) \ , \\
        F_1(z)
            &=
                -\epsilon\,\frac{N}{2\,\pi^2\,(N+8)}\left(\CI_2[1,1](z)-z^2\,\CI_3[1,1](z)\right)
                +
                O(\epsilon^\frac{3}{2}) \ , \\
        F_2(z)
            &=
                -\epsilon\,\frac{N}{2\,\pi^2\,(N+8)}\,z^2\left(\CI_3[0,0](z)-6\,\CI_3[1,1](z)\right)
                +
                O(\epsilon^\frac{3}{2}) \ , \\
        F_3(z)
            &=
                6\,F_1(z)
                +
                O(\epsilon^\frac{3}{2}) \ ,
    \end{aligned}
\end{align}
where
\begin{align}
    \CI_\nu[a,b](z)
        :=
            \sum_{w=-\infty}^{\infty}\int^1_0\d u\,\frac{u^a\,(1-u)^b}{\left(z^2 + u\,(1-u)\,w^2\right)^\nu} \ .
\end{align}

In the low-temperature limit $z\to 0$, we use the expansion formula of $\CI_\nu[a,b]$ in \cite[appendix D]{Li:2026udh} to find
\begin{align}\label{eq:lowT_surface_wrap}
    \begin{aligned}
        f(z)
            &=
                \epsilon\,\frac{N}{N+8}\,\Bigg[\,-\frac{3}{4\,\pi^2\,z^2}
                +
                \log z
                +
                \frac{\zeta'(2)}{\zeta(2)} \\
            &\qquad
                -
                \frac{\pi^2\,z^2}{15}\left(2\,\log z+1+2\,\frac{\zeta'(4)}{\zeta(4)}\right)
                +
                O(z^4\log z)\,\Bigg] \ , \\
        F_1(z)
            &=
                \epsilon\,\frac{N\,\pi^2}{90\,(N+8)}\left[\,4\,\log z+3+4\,\frac{\zeta'(4)}{\zeta(4)}
                +
                O(z^2\log z)\,\right] \ , \\
        F_2(z)
            &=
                \epsilon\,\frac{N}{N+8}\left[\,-\frac{1}{6\,z^2}+\frac{2\,\pi^2}{45}
                +
                O(z^2\log z)\,\right] \ ,
    \end{aligned}
\end{align}
where we suppress the higher-order terms in $\epsilon$.
These low-temperature expansions are consistent with the DOE \eqref{eq:lowT_wrapping} with the DOE coefficients in table \ref{tab:surface_DOE} and the thermal one-point coefficients in table \ref{tab:surface_thermal}.

In the high-temperature limit $z\to\infty$, the expansion \eqref{eq:surface_bulk_wrap} fails as in the case of the line defect in section \ref{sss:line_thermal_bulk}.
Instead, we expand the one-point functions in $\epsilon$ while keeping $\rho = m_T\,|x_\perp|$ fixed.
We then find\footnote{
For the stress tensor, the diagram in figure \ref{fig:surface defect 1 insertion} is not sufficient at this order.
We also need the diagram where the operator is inserted in a loop connected to the defect through the bulk coupling as in the second diagram in figure \ref{fig:line_thermal_phi2}.
At leading order, it gives the contribution $m_T^2\,\langle\,[\phi^2](x)\,\rangle_{\CD,\,\beta}^{\text{def}}\left(e^\mu e^\nu - \delta^{\mu\nu}/4\right)$, which is necessary for the conservation of the stress tensor.
Compared with the diagram in figure \ref{fig:surface defect 1 insertion}, this contribution is of relative order $m_T^2\,|x_\perp|^2 = \rho^2$.
Hence, it is of the same order when $\rho$ is fixed, while it is suppressed by $\epsilon$ and does not appear in \eqref{eq:surface_bulk_wrap} when $z$ is fixed.}
\begin{align}\label{eq:highT_surface_wrap}
    \begin{aligned}
        f(z)
            &=
                -\epsilon\,\frac{3\,N}{2\,\pi\,(N+8)\,z}\left[\,\mathrm{Ki}_1(2\,\rho) + O(\epsilon^\frac{1}{2})\,\right] \ , \\
        F_1(z)
            &=
                \epsilon\,\frac{N}{64\,\pi\,(N+8)\,z^3}\Big[\,(12\,\rho^2-1)\,\mathrm{Ki}_1(2\,\rho) 
                -
                2\,\rho\,K_0(2\,\rho)
                -
                4\,\rho^2\,K_1(2\,\rho)
                +
                O(\epsilon^\frac{1}{2})\,\Big] \ , \\
        F_2(z)
            &=
                -\epsilon\,\frac{N}{32\,\pi\,(N+8)\,z^3}\Big[\,3\,(1+4\,\rho^2)\,\mathrm{Ki}_1(2\,\rho) 
                +
                6\,\rho\,K_0(2\,\rho)
                -
                20\,\rho^2\,K_1(2\,\rho)
                +
                O(\epsilon^\frac{1}{2})\,\Big] \ , \\
        F_3(z)
            &=
                6\,F_1(z)
                +
                O(\epsilon^\frac{3}{2}\,z^{-3}) \ ,
    \end{aligned}
\end{align}
where $K_\nu$ is the modified Bessel function of the second kind and $\mathrm{Ki}_1$ is the Bickley function \cite[section 10.43(iii)]{NIST:DLMF} defined by
\begin{align}
    \mathrm{Ki}_1(x)
        :=
            \int_x^\infty \d t\,K_0(t) \ .
\end{align}
For $\rho \gg 1$, the leading terms decay exponentially:
\begin{align}
    \begin{aligned}
        f(z)
            &\simeq
                -\epsilon\,\frac{3\,N}{4\,\sqrt{\pi}\,(N+8)\,z}\,\frac{e^{-2\,\rho}}{\sqrt{\rho}} \ , \\
        F_1(z)
            &\simeq
                \frac{F_2(z)}{2}
            \simeq
                \epsilon\,\frac{N}{16\,\sqrt{\pi}\,(N+8)\,z^3}\,\rho^\frac{3}{2}\,e^{-2\,\rho} \ .
    \end{aligned}
\end{align}
For $\rho \ll 1$, they reproduce the leading behavior of \eqref{eq:surface_bulk_wrap} for large $z$.

\subsubsection*{Localized defect}
For the localized defect, we calculate the functions $f(\theta, v)$ and $F_i(\theta, v)$ characterizing the defect-induced parts of \eqref{thermal 1-pt bulk localized} and \eqref{eq:localized thermal 1-pt of stress}.

For $[\phi^2]$, we find
\begin{align}\label{eq:surface thermal 1-pt phi2 localized}
    f(\theta,v)
        =
            -\epsilon\,\frac{3\,N}{2\,(N+8)}\left[\,\int_v^\infty\frac{\d u}{u}\left(P(u)^2-1\right)
            +
            \mathrm{E}_1(2\,m_T\,|\vec{x}_\perp|)\,\right]
            +
            O(\epsilon^\frac{3}{2}) \ ,
\end{align}
where $\theta$ and $v$ are defined by \eqref{eq:theta_v}, $m_T$ is the thermal mass \eqref{eq:thermal_mass} at the fixed point, and we introduce the functions
\begin{align}
    P(u)
        :=
            \frac{\sinh u}{\cosh u-\cos\theta} \ , \qquad
    \mathrm{E}_1(x)
        :=
            \int_x^\infty\frac{\d t}{t}\,e^{-t} \ .
\end{align}
The second term in \eqref{eq:surface thermal 1-pt phi2 localized} is the contribution from the zero mode, which would be IR divergent without the thermal mass.
Note that $f(\theta, v)$ is periodic in $\tau$ through $\cos\theta$, which is consistent with the relation derived from the KMS condition in \cite{Artico:2026rye}.

For the stress tensor, the thermal mass contribution starts at $O(\epsilon^\frac{3}{2})$ for $\theta$ and $v$ fixed.
By expanding the one-point function of $T^{\mu\nu}$ in $\epsilon$ with $\theta$ and $v$ fixed, we find
\begin{align}\label{eq:surface thermal 1-pt stress localized}
    \begin{aligned}
        F_1(\theta,v)
            &=
                -\frac{F_2(\theta,v)}{2}
                -
                \epsilon\,\frac{N\,\pi^2}{2\,(N+8)}\int_v^\infty\frac{\d u}{u}\,k'(u)\,P(u)^2
                +
                O(\epsilon^\frac{3}{2}) \ , \\
        F_2(\theta,v)
            &=
                -\epsilon\,\frac{N\,\pi^2\,(\theta^2+v^2)}{2\,(N+8)}\left[\,\frac{k(v)\,P(v)^2}{v^3}
                +
                3\int_v^\infty\frac{\d u}{u^2}\left(\frac{k(u)}{u}\right)'P(u)^2\,\right]
                +
                O(\epsilon^\frac{3}{2}) \ , \\
        F_3(\theta,v)
            &=
                -\eta^2\,F_2(\theta,v)
                +
                \epsilon\,\frac{N\,\pi^2}{2\,(N+8)}\left[\,\frac{k(v)\,P(v)^2}{v}
                -
                \int_v^\infty\frac{\d u}{u^2}\left(u\,k(u)\right)'P(u)^2\,\right]
                +
                O(\epsilon^\frac{3}{2}) \ , \\
        F_4(\theta,v)
            &=
                4\,\eta\,\sqrt{1-\eta^2}\,F_2(\theta,v)
                +
                \epsilon\,\frac{4\,N\,\pi^2\,v\,\sin\theta}{N+8}\int_v^\infty\frac{\d u}{u^2}\,\frac{k(u)\,P(u)^2}{\cosh u-\cos\theta}
                +
                O(\epsilon^\frac{3}{2}) \ ,
    \end{aligned}
\end{align}
where $\eta$ is defined by \eqref{eq:eta}, the prime stands for the derivative with respect to $u$, and
\begin{align}
    k(u)
        :=
            \coth u-\frac{1}{u} \ .
\end{align}

In the low-temperature limit $z\to 0$ with $\eta$ fixed, we find to order $\epsilon$
\begin{align}\label{eq:lowT_surface localized phi2}
    \begin{aligned}
        f(\theta,v)
            &=
                \epsilon\,\frac{N}{N+8}\,\Bigg[\,-\frac{3}{4\,\pi^2\,z^2}
                +
                \log z
                +
                \frac{3}{2}\,\log(2\,m_T\,\beta\,e^{\gamma_\text{E}})
                -
                \frac{1}{2}\left(1+\frac{\zeta'(2)}{\zeta(2)}\right) \\
            &\qquad
                +
                \frac{\pi^2\,z^2}{60}\left(3+8\,\eta^2\,\ell(z)\right)
                +
                O(z^4\log z)\,\Bigg] \ ,
    \end{aligned}
\end{align}
and
\begin{align}\label{eq:lowT_surface localized stress}
    \begin{aligned}
        F_1(\theta,v)
            &=
                -\epsilon\,\frac{N\,\pi^2}{180\,(N+8)}\left[\,2\,\ell(z)+9+8\,\eta^2
                +
                O(z^2\log z)\,\right] \ , \\
        F_2(\theta,v)
            &=
                \epsilon\,\frac{N}{N+8}\left[\,-\frac{1}{6\,z^2}+\frac{\pi^2}{45}\left(3-2\,\eta^2\right)
                +
                O(z^2\log z)\,\right] \ , \\
        F_3(\theta,v)
            &=
                \epsilon\,\frac{N\,\pi^2}{45\,(N+8)}\left[\,\ell(z)-8\,\eta^2
                +
                O(z^2\log z)\,\right] \ , \\
        F_4(\theta,v)
            &=
                \epsilon\,\frac{16\,N\,\pi^2}{45\,(N+8)}\,\eta\,\sqrt{1-\eta^2}\left[\,1
                +
                O(z^2\log z)\,\right] \ ,
    \end{aligned}
\end{align}
where
\begin{align}
    \ell(z)
        :=
            2\,\log z
            +
            \frac{29}{24}
            +
            \frac{5}{2}\,\frac{\zeta'(2)}{\zeta(2)}
            -
            \frac{1}{2}\,\frac{\zeta'(4)}{\zeta(4)} \ .
\end{align}
These low-temperature expansions are consistent with \eqref{eq:lowT_localized} and \eqref{eq:lowT_localized_stress} with the DOE coefficients in table \ref{tab:surface_DOE} and the thermal one-point coefficients of the defect operators obtained above.

In the high-temperature limit $v\to \infty$, we expand the one-point functions in $\epsilon$ while keeping $\rho = m_T\,|\vec{x}_\perp|$ fixed as in the case of the wrapping defect.
By taking into account the additional diagram considered for the wrapping defect, we find
\begin{align}\label{eq:highT_surface_loc}
    \begin{aligned}
        f(\theta,v)
            &=
                -\epsilon\,\frac{3\,N}{2\,(N+8)}\left[\,\mathrm{E}_1(2\,\rho) + O(\epsilon^\frac{1}{2})\,\right] \ , \\
        F_1(\theta,v)
            &=
                -\epsilon\,\frac{N\,\pi^2}{8\,(N+8)\,v^2}\left[\,(1-2\,\rho)\,e^{-2\,\rho} + O(\epsilon^\frac{1}{2})\,\right] \ , \\
        F_2(\theta,v)
            &=
                2\,F_1(\theta,v)
                +
                O(\epsilon^\frac{3}{2}\,v^{-2}) \ , \\
        F_3(\theta,v)
            &=
                -\epsilon\,\frac{N\,\pi^2}{2\,(N+8)\,v^2}\left[\,e^{-2\,\rho} - 6\,\rho^2\,\mathrm{E}_1(2\,\rho) + O(\epsilon^\frac{1}{2})\,\right] \ , \\
        F_4(\theta,v)
            &=
                \frac{8\,\theta}{v}\,F_1(\theta,v)
                +
                O(\epsilon^\frac{3}{2}\,v^{-3}) \ .
    \end{aligned}
\end{align}
For $\rho \gg 1$, the leading terms decay exponentially:
\begin{align}
    \begin{aligned}
        f(\theta,v)
            &\simeq
                -\epsilon\,\frac{3\,N}{4\,(N+8)}\,\frac{e^{-2\,\rho}}{\rho} \ , \\
        F_1(\theta,v)
            &\simeq
                \epsilon\,\frac{N\,\pi^2}{4\,(N+8)\,v^2}\,\rho\,e^{-2\,\rho} \ , \\
        F_2(\theta,v)
            &\simeq
                \epsilon\,\frac{N\,\pi^2}{2\,(N+8)\,v^2}\,\rho\,e^{-2\,\rho} \ , \\
        F_3(\theta,v)
            &\simeq
                \epsilon\,\frac{3\,N\,\pi^2}{2\,(N+8)\,v^2}\,\rho\,e^{-2\,\rho} \ , \\
        F_4(\theta,v)
            &\simeq
                \epsilon\,\frac{2\,N\,\pi^2\,\theta}{(N+8)\,v^3}\,\rho\,e^{-2\,\rho} \ .
    \end{aligned}
\end{align}
For $\rho \ll 1$, the functions $F_i$ reproduce the leading behavior of \eqref{eq:surface thermal 1-pt stress localized} for large $v$.

The exponential decay is consistent with the expectation that the high-temperature limit is equivalent to moving the operator away from the defect, where the thermal one-point functions approach the bulk parts.
The situation is different when the bulk operator is located at $\vec{x}_\perp = 0$ and $\tau\neq 0$.
In this case, the operator is pulled toward the defect as the thermal circle shrinks and always lies within the thermal screening length $1/m_T$ of the defect.
Hence, the defect-induced parts do not decay in the high-temperature limit and scale with $\beta$ in the same way as the bulk parts.

\section{Interface from surface defect at $\epsilon=1$}\label{sec:interface}
At $\epsilon=1$, the surface defect we considered in section \ref{sec:O(N)_phi2_bulk_int} becomes an interface that separates the three-dimensional bulk into two regions.
The $\O(N)$ model with the interface is conjectured to factorize into two copies of the BCFT with the Dirichlet (ordinary) boundary condition \cite{Bray:1977fvl,Krishnan:2023cff,Popov:2025cha}.\footnote{
Note that the factorization is not a general property of interfaces.
As an example, the interface defined by the localized $\phi^2$ deformation does not factorize in the two-dimensional long-range Ising model, which has no local stress tensor \cite{Ge:2025fsm}.}
In section \ref{ss:factorization}, we summarize the relations between the interface and boundary operators that follow from the factorization conjecture.
We then extrapolate our results in section \ref{sec:O(N)_phi2_bulk_int} to $\epsilon=1$ by the Pad\'e approximation, and examine whether they satisfy the expected relations by using the known numerical data of the Dirichlet BCFT.

\subsection{Factorization and operator relations}\label{ss:factorization}

\subsubsection*{Free bulk case}
When the bulk theory is free, the factorization has been confirmed by the exact results in \cite{Li:2026udh}.
Let $\hatt^{\,\text{bdy}}_{\text{L}}$ and $\hatt^{\,\text{bdy}}_{\text{R}}$ be the $\O(N)$ vectors of the lowest dimension on the boundaries of the left and right BCFTs, respectively.
They are related to the interface operators by
\begin{align}\label{eq:bulk free dictionary}
    \hatt^{\,\text{bdy}}_{\text{L},\text{R}}
        =
            \pi\,[\hphi] \mp \hatt_1 \ .
\end{align}
In the free bulk theory, the displacement operators of the two BCFTs are given by $\hat D^{\text{bdy}}_{\text{L}} = \frac{1}{2}\,\hatt^{\,\text{bdy}}_{\text{L}}\cdot\hatt^{\,\text{bdy}}_{\text{L}}$ and $\hat D^{\text{bdy}}_{\text{R}} = \frac{1}{2}\,\hatt^{\,\text{bdy}}_{\text{R}}\cdot\hatt^{\,\text{bdy}}_{\text{R}}$.
They have the same dimension as the product $\hatt^{\,\text{bdy}}_{\text{L}}\cdot\hatt^{\,\text{bdy}}_{\text{R}}$ of the left and right boundary operators.
With these operators, the interface operator $[\hphi^2]$ can be written as
\begin{align}\label{eq: bulk free degeneracy}
    [\hphi^2]
        =
            \frac{1}{2\,\pi^2}\left(\hatt^{\,\text{bdy}}_{\text{L}}\cdot\hatt^{\,\text{bdy}}_{\text{R}}
            +
            \hat D^{\text{bdy}}_{\text{L}}
            +
            \hat D^{\text{bdy}}_{\text{R}}\right) \ .
\end{align}

At finite temperature, the two BCFTs remain decoupled for the interface wrapping the thermal circle.
Hence, the thermal one-point function of the product of the $\O(N)$ vectors on the two boundaries vanishes:
\begin{align}\label{eq:free_tLtR_wrap}
    \langle\,\hatt^{\,\text{bdy}}_{\text{L}}\cdot\hatt^{\,\text{bdy}}_{\text{R}}\,\rangle_{\CD,\,\beta}^{\text{wrap}}
        =
            \left(\pi^2\,\langle\,[\hphi^2]\,\rangle_{\CD,\,\beta}^{\text{wrap}}
            -
            \langle\,\hatt_1\cdot\hatt_1\,\rangle_{\CD,\,\beta}^{\text{wrap}}\right)\Big|_{\epsilon=1}
        =
            0 \ ,
\end{align}
where we use \eqref{eq:bulk free dictionary} in the first equality.
The second equality holds since the one-point function on the left-hand side factorizes into the product of the one-point functions of $\hatt^{\,\text{bdy}}_{\text{L}}$ and $\hatt^{\,\text{bdy}}_{\text{R}}$, which vanish due to the $\O(N)$ symmetry of each BCFT.

\subsubsection*{Localized defect and slab with Dirichlet boundaries}
We next consider the localized defect in the free bulk theory.
At $\epsilon=1$, the interface sits at $\tau=0$ on the thermal circle and extends along the two spatial directions.

\begin{figure}[tbp]
\centering
\begingroup

\definecolor{dcftInk}{HTML}{173451}
\definecolor{dcftSea}{HTML}{00766D}
\definecolor{dcftWarm}{HTML}{B65717}

\resizebox{0.98\linewidth}{!}{%
\begin{tikzpicture}[
  >=Stealth,
  font=\small,
  text=dcftInk,
  wall/.style={draw=dcftSea,very thick},
  dot/.style={circle,fill=dcftInk,inner sep=1.7pt}
]

\begin{scope}[shift={(.35,0)},scale=.69]
  \fill[dcftInk!6] (0,-1) rectangle (4,1);
  \fill[dcftInk!6] (0,0) ellipse (.38 and 1);

  \draw[dcftInk!60] (0,1)--(4,1) (0,-1)--(4,-1);
  \draw[dcftInk!60] (0,1) arc (90:270:.38 and 1);
  \draw[dcftInk!45,dashed] (0,1) arc (90:-90:.38 and 1);
  \draw[dcftInk!60,fill=dcftInk!10] (4,0) ellipse (.38 and 1);

  \draw[->,dcftWarm,thick] (4,1) arc (90:-60:.38 and 1);
  \node[dcftWarm,right] at (4.38,0) {$\tau$};

  \draw[wall] (-.38,0)--(3.62,0)
    node[midway,above] {$\tau=0$};
\end{scope}

\draw[->,thick] (3.8,0)--(4.5,0);

\begin{scope}[shift={(4.95,0)}]

  \path[fill=dcftInk!5,draw=dcftInk!50]
    (.36,1.12)--(3.01,1.12)
    arc (90:-90:.36 and 1.12)
    --(.36,-1.12)
    arc (-90:90:.36 and 1.12)--cycle;

  \foreach \side in {1,-1}{
    \begin{scope}[yscale=\side]
      \filldraw[fill=dcftInk!16,draw=dcftInk!55]
        (0,.48)
        .. controls (.05,.88) and (.18,1.12) .. (.36,1.12)
        -- (3.01,1.12)
        .. controls (2.83,1.12) and (2.70,.88) .. (2.65,.48)
        -- cycle;

      \draw[wall] (0,.48)--(2.65,.48);
      \draw[->,dcftWarm,thick] (1.35,.60)--(1.35,1.38);
    \end{scope}
  }
\end{scope}

\draw[->,thick] (8.55,0)--(9.2,0);

\fill[dcftInk!6] (9.6,-1.15) rectangle (13.25,1.15);

\draw[wall] (9.6,1.15)--(13.25,1.15)
  node[midway,above] {Dirichlet};
\draw[wall] (9.6,-1.15)--(13.25,-1.15)
  node[midway,below] {Dirichlet};

\node[dot,label=right:{$\mathcal O(x)$}] at (10.65,.26) {};

\draw[<->,dcftWarm] (10.35,-1.15)--(10.35,.26)
  node[midway,left] {$\tau$};
\draw[<->,dcftWarm] (13.53,-1.15)--(13.53,1.15)
  node[midway,right] {$\beta$};

\node at (1.75,-2.05)  {(a) localized interface};
\node at (6.5,-2.05)   {(b) open the cut};
\node at (11.45,-2.05) {(c) slab};

\end{tikzpicture}%
}
\endgroup

\caption{The localized interface in the three-dimensional $\O(N)$ model.
The factorization cuts the thermal circle at $\tau=0$, giving a connected slab $[0,\beta]\times\BR^2$ with Dirichlet boundary conditions at top and bottom.
The bulk operator $\CO(x)$ lies at a distance $\tau$ from the lower boundary.
One spatial direction is suppressed.}
\label{fig:spatial-interface-slab}
\end{figure}
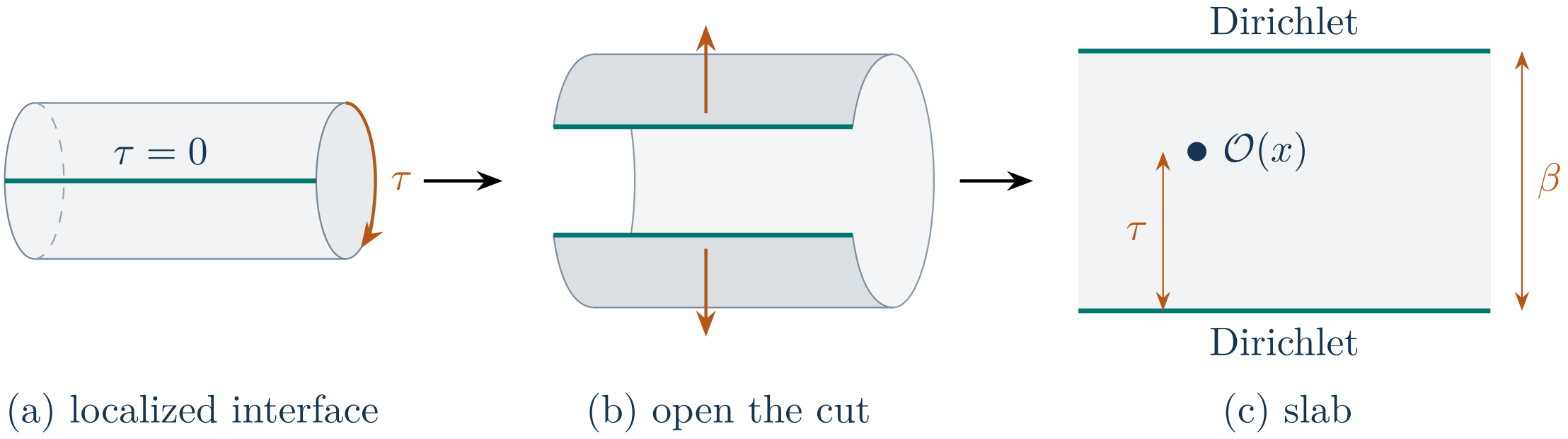

In this case, the left and right boundaries are connected through the thermal circle.
The factorization cuts the thermal circle at $\tau = 0$, and yields the free theory on the slab $[0,\beta]\times\BR^2$ between the two Dirichlet boundaries as in figure \ref{fig:spatial-interface-slab}. 
If we regard $\tau$ as a spatial direction, the slab describes a critical thin film of thickness $\beta$.
Such films have been studied extensively in statistical and condensed matter physics, in particular in the context of the critical Casimir effect \cite{Krech:1992zz,DantchevDietrich:2022}.
In this picture, $\langle\,T^{\tau\tau}\,\rangle_{\CD,\,\beta}^{\text{loc}}$ is the Casimir pressure on the boundaries, and $\langle\,\phi^2\,\rangle_{\CD,\,\beta}^{\text{loc}}$ is the profile of the energy density across the film.

By calculating the thermal one-point functions for the localized defect and setting $\epsilon = 1$, we find
\begin{align}\label{eq:free_slab}
    \begin{aligned}
        \langle\,\phi^2\,\rangle_{\CD,\,\beta}^{\text{loc}}
            &=
                \frac{N}{8\,\pi\,\beta}\left[\,\psi\left(\frac{\tau}{\beta}\right)
                +
                \psi\left(1-\frac{\tau}{\beta}\right)
                +
                2\,\gamma_\text{E}\,\right] \ , \\
        \langle\,T^{\mu\nu}\,\rangle_{\CD,\,\beta}^{\text{loc}}
            &=
                \frac{N\,\zeta(3)}{16\,\pi\,\beta^3}\left(\delta^{\mu\nu} - 3\,e^\mu e^\nu\right) \ ,
    \end{aligned}
\end{align}
for $0<\tau<\beta$, where $\psi$ is the digamma function and the bulk parts are included.
These results reproduce those for the free theory on the slab.
Indeed, $\langle\,\phi^2\,\rangle_{\CD,\,\beta}^{\text{loc}}$ agrees with the one obtained in \cite{deAlbuquerque:2001zs}, and $\langle\,T^{\tau\tau}\,\rangle_{\CD,\,\beta}^{\text{loc}}$ agrees with the Casimir pressure for the Dirichlet boundary conditions \cite{Ambjorn:1981xw,DantchevDietrich:2022}.
Similarly, the thermal one-point function of $\hatt^{\,\text{bdy}}_{\text{L}}\cdot\hatt^{\,\text{bdy}}_{\text{R}}$ is given by the two-point function of $\hatt^{\,\text{bdy}}$ across the slab, which does not vanish.

\subsubsection*{Interacting bulk case}
We now proceed to the interacting bulk theory, and list the relations that hold at $\epsilon = 1$ if the theory with the interface factorizes into two Dirichlet BCFTs.
The reflection with respect to the interface exchanges the left and right BCFTs.
Under this reflection, the interface primaries are either even or odd.
Since there is only one transverse direction at $\epsilon=1$, the primaries with transverse spin $s$ have the parity $(-1)^s$ under this reflection.
Table \ref{tab:factorization_dictionary} summarizes the expected correspondence between the interface and boundary operators.

\begin{table}[ht]
    \centering
    \renewcommand{\arraystretch}{1.3}
    \begin{tabular}{cccc}
    \toprule
        interface & boundary & reflection & dimension \\
    \midrule
        $[\hphi]$ & $\hatt^{\,\text{bdy}}_{\text{R}} + \hatt^{\,\text{bdy}}_{\text{L}}$ & even & $\hD_{\hatt}^{\text{bdy}}$ \\
        $[\hatt_1]$ & $\hatt^{\,\text{bdy}}_{\text{R}} - \hatt^{\,\text{bdy}}_{\text{L}}$ & odd & $\hD_{\hatt}^{\text{bdy}}$ \\
    \cmidrule(lr){1-4}
        $\hO_-$ & $\hat D^{\text{bdy}}_{\text{R}} + \hat D^{\text{bdy}}_{\text{L}}$ & even & $3$ \\
        $\hat D$ & $\hat D^{\text{bdy}}_{\text{R}} - \hat D^{\text{bdy}}_{\text{L}}$ & odd & $3$ \\
    \cmidrule(lr){1-4}
        $[\hphi^2]$ & $\hatt^{\,\text{bdy}}_{\text{L}}\cdot\hatt^{\,\text{bdy}}_{\text{R}}$ & even & $2\,\hD_{\hatt}^{\text{bdy}}$ \\
        $\hV^{\ha}$ & $[\hatt^{\,\text{bdy}}_{\text{L}}\,\hatt^{\,\text{bdy}}_{\text{R}}]_{0,1}$ & odd & $2\,\hD_{\hatt}^{\text{bdy}}+1$ \\
        $\hW^{\ha\hb}$ & $[\hatt^{\,\text{bdy}}_{\text{L}}\,\hatt^{\,\text{bdy}}_{\text{R}}]_{0,2}$ & even & $2\,\hD_{\hatt}^{\text{bdy}}+2$ \\
        $\hO_+$ & $[\hatt^{\,\text{bdy}}_{\text{L}}\,\hatt^{\,\text{bdy}}_{\text{R}}]_{1,0}$ & even & $2\,\hD_{\hatt}^{\text{bdy}}+2$ \\
    \bottomrule
    \end{tabular}
    \caption{The expected correspondence between the interface primaries at $\epsilon=1$ and the boundary operators of the two Dirichlet BCFTs up to normalization.
    The last column is the conformal dimension that follows from the factorization.
    Here, $[\hatt^{\,\text{bdy}}_{\text{L}}\,\hatt^{\,\text{bdy}}_{\text{R}}]_{n,j}$ denotes the $\O(N)$ singlet double-twist primary with $2\,n+j$ derivatives and spin $j$.
    The operators $\hat\CT_\pm^{ij}$ are omitted since they are absent at $\epsilon=1$, and $\hO_A$ will be discussed in section \ref{sec:discussion}.
    }
    \label{tab:factorization_dictionary}
\end{table}

The correspondences in table \ref{tab:factorization_dictionary} are obtained as follows.
First, the $\O(N)$ vectors $\hatt^{\,\text{bdy}}_{\text{L}}$ and $\hatt^{\,\text{bdy}}_{\text{R}}$ have the same dimension.
Their even and odd combinations should be identified with the two lowest $\O(N)$ vectors on the interface:
\begin{align}\label{eq:factorization_vector}
    \frac{[\hphi]}{\sqrt{C_{\hphi}}}
        =
            \frac{\hatt^{\,\text{bdy}}_{\text{R}} + \hatt^{\,\text{bdy}}_{\text{L}}}{\sqrt{2\,C_{\hatt}^{\text{bdy}}}} \ ,
    \qquad
    \frac{[\hatt_1]}{\sqrt{C_{\hatt_1}}}
        =
            \frac{\hatt^{\,\text{bdy}}_{\text{R}} - \hatt^{\,\text{bdy}}_{\text{L}}}{\sqrt{2\,C_{\hatt}^{\text{bdy}}}} \ .
\end{align}
The coefficients are fixed by the two-point functions while the overall signs are chosen to be consistent with \eqref{eq:bulk free dictionary}.
Hence, $[\hphi]$ and $[\hatt_1]$ should have the same dimension $\hD_{\hatt}^{\text{bdy}}$.

Second, the left and right BCFTs have the displacement operators $\hat D^{\text{bdy}}_{\text{L}}$ and $\hat D^{\text{bdy}}_{\text{R}}$ of dimension three, respectively.
Their odd combination is the displacement operator on the interface \cite{Diatlyk:2024ngd}:
\begin{align}\label{eq:displacement right minus left}
    \hat D
        =
            \hat D^{\text{bdy}}_{\text{R}} - \hat D^{\text{bdy}}_{\text{L}} \ ,
    \qquad
    C_{\hat D}
        =
            2\,C_{\hat D}^{\text{bdy}} \ .
\end{align}
On the other hand, there must be an operator of dimension three that corresponds to the even combination.
We propose to identify it with $\hO_-$ as
\begin{align}\label{eq:factorization_Ominus}
    \frac{\hO_-}{\sqrt{C_{\hO_-}}}
        =
            \frac{\hat D^{\text{bdy}}_{\text{R}} + \hat D^{\text{bdy}}_{\text{L}}}{\sqrt{2\,C_{\hat D}^{\text{bdy}}}} \ ,
\end{align}
as it has dimension close to three as we will see in section \ref{ss:extrapolation}.

Third, we consider the products of the left and right boundary operators.
In the free bulk theory, $[\hphi^2]$ is the linear combination \eqref{eq: bulk free degeneracy} of $\hatt^{\,\text{bdy}}_{\text{L}}\cdot\hatt^{\,\text{bdy}}_{\text{R}}$, $\hat D^{\text{bdy}}_{\text{L}}$, and $\hat D^{\text{bdy}}_{\text{R}}$ of dimension three.
When the bulk is interacting, the displacement operators still have dimension three, but $\hD_{\hatt}^{\text{bdy}}$ is not protected.
Hence, the degeneracy between them is lifted.
Numerical studies of the Dirichlet BCFT show that $\hD_{\hatt}^{\text{bdy}}$ is smaller than $3/2$ \cite{PhysRevB.83.134425,Toldin:2023fny}.
Thus, $\hatt^{\,\text{bdy}}_{\text{L}}\cdot\hatt^{\,\text{bdy}}_{\text{R}}$ is the lowest $\O(N)$ singlet, which should be identified with $[\hphi^2]$ \cite{Diatlyk:2024ngd}:
\begin{align}\label{eq:hatphi2 left and right bdy}
    \frac{[\hphi^2]}{\sqrt{C_{\hphi^2}}}
        =
            \frac{\hatt^{\,\text{bdy}}_{\text{L}}\cdot\hatt^{\,\text{bdy}}_{\text{R}}}{\sqrt{N}\,C_{\hatt}^{\text{bdy}}} \ ,
    \qquad
    \hD_{\hphi^2}
        =
            2\,\hD_{\hatt}^{\text{bdy}} \ .
\end{align}
Similarly, $\hV^{\ha}$, $\hW^{\ha\hb}$, and $\hO_+$ should be identified with the double-twist operators that have the same quantum numbers.
For the wrapping defect, the thermal one-point functions of $[\hphi^2]$, $\hW^{\ha\hb}$, and $\hO_+$ should vanish for the same reason as in \eqref{eq:free_tLtR_wrap}.

Besides these correspondences, the factorization constrains the DOE coefficients as follows.
The DOE of the bulk operators in the right region should contain only the right boundary operators.
On the other hand, the DOE of $[\phi]$ includes $[\hphi]$ and $[\hatt_1]$, both of which contain $\hatt^{\,\text{bdy}}_{\text{L}}$ as in \eqref{eq:factorization_vector}.
Thus, the contribution of the left boundary operator $\hatt^{\,\text{bdy}}_{\text{L}}$ must cancel between $[\hphi]$ and $[\hatt_1]$.
Similarly, the contributions of $\hat D^{\text{bdy}}_{\text{L}}$ to the DOE of $T^{\mu\nu}$ must cancel between $\hat D$ and $\hO_-$.
To examine this cancellation, we introduce the ratios
\begin{align}\label{eq:factorization_ratios}
    R_\phi
        :=
            \frac{b_{\phi\hphi}^2\,C_{\hphi}}{b_{\phi\hatt_1}^2\,C_{\hatt_1}} \ ,
    \qquad
    R_D
        :=
            \frac{b_{T\hat D}^2\,C_{\hat D}}{b_{T\hO_-}^2\,C_{\hO_-}} \ .
\end{align}
Note that these ratios do not depend on the normalization of the defect operators.
Here, $b_{T\hat D}$ and $b_{T\hO_-}$ are the DOE coefficients of the component $n_\mu\,n_\nu\,T^{\mu\nu}$, which are given for general $\epsilon$ by
\begin{align}\label{eq:factorization_bT}
    \begin{aligned}
        b_{T\hat D}
            &:=
                2\,b^{(1)}_{T\hat D}
                -
                (1-\epsilon)\,b^{(2)}_{T\hat D}
                +
                \frac{1-\epsilon}{2-\epsilon}\,b^{(3)}_{T\hat D} \ , \\
        b_{T\hO_-}
            &:=
                2\,b^{(1)}_{T\hO_-}
                -
                (1-\epsilon)\,b^{(2)}_{T\hO_-} \ .
    \end{aligned}
\end{align}
By substituting \eqref{eq:factorization_vector} into the DOE of $[\phi]$ in the right region, we find the coefficient of $\hatt^{\,\text{bdy}}_{\text{L}}$ is proportional to $b_{\phi\hphi}\,\sqrt{C_{\hphi}} - b_{\phi\hatt_1}\,\sqrt{C_{\hatt_1}}$ at $\epsilon=1$.
Similarly, it follows from \eqref{eq:displacement right minus left} and \eqref{eq:factorization_Ominus} that the coefficient of $\hat D^{\text{bdy}}_{\text{L}}$ in the DOE of $n_\mu\,n_\nu\,T^{\mu\nu}$ is proportional to $b_{T\hat D}\,\sqrt{C_{\hat D}} - b_{T\hO_-}\,\sqrt{C_{\hO_-}}$.
The factorization requires these coefficients to vanish, and we find
\begin{align}\label{eq:factorization_ratio_conditions}
    R_\phi\big|_{\epsilon=1}
        =
            R_D\big|_{\epsilon=1}
        =
            1 \ .
\end{align}

\subsection{Extrapolation to $\epsilon=1$}\label{ss:extrapolation}
Table \ref{tab:interface_dimensions} shows the conformal dimensions of the interface operators at $\epsilon=1$, which are obtained from the results in section \ref{sec:defect-defect 2-pt} by the Pad\'e approximation.
The expected values from the factorization in table \ref{tab:factorization_dictionary} are also shown, for which we use the Monte Carlo results of $\hD_{\hatt}^{\text{bdy}}$ \cite{PhysRevB.83.134425,Toldin:2023fny}.\footnote{
The results of the conformal bootstrap \cite{Gliozzi:2015qsa,Gliozzi:2016cmg,Toldin:2023fny} agree with the Monte Carlo results within about one percent.
The results of the fuzzy sphere regularization \cite{Zhou:2024dbt,Dedushenko:2024nwi,Feng:2026iii} are close to them for $N=1$, but are smaller than them by seven to eight percent for $N=2,3$.}

\begin{table}[ht]
    \centering
    \renewcommand{\arraystretch}{1.3}
        \begin{tabular}{cccccc}
    \toprule
        dimension & & $N=1$ & $N=2$ & $N=3$ & $N=4$ \\
    \midrule
        $\hD_{\hphi}$ & Pad\'e$_{[2,0]}$ & $1.281$ & $1.210$ & $1.148$ & $1.094$ \\
        $\hD_{\hatt_1}$ & Pad\'e$_{[1,1]}$ & $1.372$ & $1.359$ & $1.353$ & $1.351$ \\
        $\hD_{\hatt}^{\text{bdy}}$ & MC & $1.275$ & $1.229$ & $1.194$ & $1.158$ \\
    \cmidrule(lr){1-6}
        $\hD_{\hO_-}$ & Pad\'e$_{[1,1]}$ & $2.965$ & $2.975$ & $2.988$ & $3.002$ \\
    \cmidrule(lr){1-6}
        $\hD_{\hphi^2}$ & Pad\'e$_{[2,1]}$ & $2.641$ & $2.564$ & $2.501$ & $2.447$ \\
        $2\,\hD_{\hatt}^{\text{bdy}}$ & MC & $2.550$ & $2.457$ & $2.388$ & $2.316$ \\
    \cmidrule(lr){1-6}
        $\hD_{\hV}$ & Pad\'e$_{[1,1]}$ & $3.660$ & $3.579$ & $3.511$ & $3.455$ \\
        $2\,\hD_{\hatt}^{\text{bdy}}+1$ & MC & $3.550$ & $3.457$ & $3.388$ & $3.316$ \\
    \cmidrule(lr){1-6}
        $\hD_{\hW}$ & Pad\'e$_{[2,0]}$ & $4.543$ & $4.400$ & $4.275$ & $4.167$ \\
        $\hD_{\hO_+}$ & Pad\'e$_{[2,0]}$ & $4.703$ & $4.606$ & $4.523$ & $4.453$ \\
        $2\,\hD_{\hatt}^{\text{bdy}}+2$ & MC & $4.550$ & $4.457$ & $4.388$ & $4.316$ \\
    \cmidrule(lr){1-6}
        \multirow{2}{*}{$\hD_{\hO_A}$} & Pad\'e$_{[1,1]}$ & $5.283$ & $5.152$ & $5.043$ & $4.950$ \\
         & Pad\'e$_{[2,0]}$ & $3.790$ & $3.800$ & $3.798$ & $3.792$ \\
    \bottomrule
    \end{tabular}
    \caption{The conformal dimensions of the interface operators at $\epsilon=1$.
    Pad\'e$_{[m,n]}$ stands for the Pad\'e approximant whose numerator and denominator are of degree $m$ and $n$, respectively.
    We use Pad\'e$_{[1,1]}$ for the dimensions known up to $O(\epsilon^2)$, and Pad\'e$_{[2,1]}$ for $\hD_{\hphi^2}$, which is known up to $O(\epsilon^3)$.
    For $[\hphi]$, $\hW^{\ha\hb}$, and $\hO_+$, we use Pad\'e$_{[2,0]}$ instead, since Pad\'e$_{[1,1]}$ have poles near $\epsilon=1$ for some $N$.
    The rows with MC are the values expected from the factorization, which are obtained from the Monte Carlo results of $\hD_{\hatt}^{\text{bdy}}$ in \cite{PhysRevB.83.134425} for $N=1$ and in \cite{Toldin:2023fny} for $N=2,3,4$.
    The value of $\hD_{\hphi^2}$ for $N=1$ agrees with the one in \cite{Diatlyk:2024ngd}.
    }
    \label{tab:interface_dimensions}
\end{table}

The most notable result is the conformal dimension of the operator $\hat{\mathcal O}_-$, which is close to three for all $N$ in the table.
In general, the displacement operator $\hat D$ is the unique operator on the interface that is required to have dimension three.
Thus, the existence of $\hat{\mathcal O}_-$ with dimension close to three strongly supports the factorization conjecture and the validity of the operator identification \eqref{eq:factorization_Ominus}.

The other operators in table \ref{tab:factorization_dictionary} also have dimensions close to the expected values.
For $[\hphi^2]$, this comparison was already made in \cite{Diatlyk:2024ngd}, and supports the identification \eqref{eq:hatphi2 left and right bdy}.
We note that $\hD_{\hW}$ and $\hD_{\hO_+}$ should be equal at $\epsilon=1$, but there are slight discrepancies between them.

We next examine the ratios $R_\phi$ and $R_D$ defined in \eqref{eq:factorization_ratios}, which should be one at $\epsilon=1$.
The $\epsilon$-expansion of $R_\phi$ is given by
\begin{align}\label{eq:R_phi_expansion}
    R_\phi
        =
            \frac{1}{2}
            +
            \frac{\epsilon}{4}
            +
            \epsilon^2\,\frac{N^2+15\,N+62}{8\,(N+8)^2}
            +
            O(\epsilon^3) \ .
\end{align}
The expansion of $R_D$ starts at $O(\epsilon^2)$ due to the factor $C_{\hat D}$.
Their extrapolated values are listed in table \ref{tab:interface_ratios}.

\begin{table}[ht]
    \centering
    \renewcommand{\arraystretch}{1.3}
        \begin{tabular}{ccccccc}
    \toprule
        ratio & expected & approximant & $N=1$ & $N=2$ & $N=3$ & $N=4$ \\
    \midrule
        $R_\phi$ & $1$ & Pad\'e$_{[1,1]}$ & $0.982$ & $0.981$ & $0.980$ & $0.980$ \\
        $R_D$ & $1$ & Pad\'e$_{[1,0]}$ & $2.016$ & $1.826$ & $1.586$ & $1.357$ \\
    \cmidrule(lr){1-7}
        $R_\text{thermal}$ & $0$ & Pad\'e$_{[1,0]}$ & $0.240$ & $0.316$ & $0.378$ & $0.430$ \\
    \bottomrule
    \end{tabular}
    \caption{The ratios \eqref{eq:factorization_ratios} and \eqref{eq:thermal ratio} at $\epsilon=1$.
    The second column shows the values expected from the factorization.
    For $R_D$, we apply the Pad\'e approximation to $\epsilon^{-2}\,R_D$.}
    \label{tab:interface_ratios}
\end{table}

The extrapolated value of $R_\phi$ is close to one as expected from the factorization.
In addition, $\hD_{\hphi}$ and $\hD_{\hatt_1}$ in table \ref{tab:interface_dimensions} are close to each other.
Thus, the contribution of $\hatt^{\,\text{bdy}}_{\text{L}}$ to the DOE of $[\phi]$ in the right region almost cancels between $[\hphi]$ and $[\hatt_1]$, which supports the factorization.\footnote{
Both conditions must hold for the cancellation.
For example, the trivial defect satisfies $R_\phi = 1/(2\,\Delta_\phi)$ \cite{Li:2026udh}, which agrees with \eqref{eq:R_phi_expansion} up to $O(\epsilon^2)$ and is also close to one at $\epsilon=1$, but the dimensions of the two operators differ by one.}

On the other hand, $R_D$ deviates from one.
This does not necessarily contradict the factorization, as only the first two terms of the $\epsilon$-expansion are known for $R_D$ and its extrapolation is less reliable.
For instance, the Ward identities \eqref{eq:surface_Ward_D} fix $b_{T\hat D} = 1/2$ at $\epsilon=1$, while the first two terms of its $\epsilon$-expansion add up to $0.33$.
A similar deviation is found for $N=1$ in the relation $C_{\hat D} = 2\,C_{\hat D}^{\text{bdy}}$ in \eqref{eq:displacement right minus left} \cite{Diatlyk:2024ngd}.

We also examine the thermal one-point function of $[\hphi^2]$ for the wrapping defect.
It should vanish at $\epsilon = 1$ as $[\hphi^2]$ is the product \eqref{eq:hatphi2 left and right bdy} of the $\O(N)$ vectors in the two decoupled BCFTs.
To check whether it vanishes, we introduce the ratio
\begin{align}\label{eq:thermal ratio}
    R_\text{thermal}
        :=
            \frac{\hat b_{\hphi^2}^{\,\text{wrap}}}{\sqrt{C_{\hphi^2}}}\,\left(\frac{b_{\phi^2}}{\sqrt{C_{\phi^2}}}\right)^{-1}
        =
            1
            +
            \epsilon\,\frac{12}{N+8}\,\frac{\zeta'(2)}{\zeta(2)}
            +
            O(\epsilon^\frac{3}{2}) \ ,
\end{align}
where $b_{\phi^2}$ is given in \eqref{eq:bulk homogeneous phi2}.
This ratio is one for the trivial defect, and should be zero at $\epsilon=1$ if the theory factorizes.
The extrapolated values in table \ref{tab:interface_ratios} are less than $1/2$.
Thus, the result does not contradict the factorization, but higher-order terms are necessary to see if the ratio vanishes at $\epsilon=1$.

Finally, the conformal dimension of $\hO_A$ in table \ref{tab:interface_dimensions} strongly depends on the choice of the Pad\'e approximant.
We discuss the corresponding boundary operator in section \ref{sec:discussion}.

\section{Discussion}\label{sec:discussion}
In this paper, we obtained the thermal DCFT data of the interacting $\O(N)$ model with the line and surface defects to order $\epsilon$.
For the line defect with $N=1$ and the surface defect, we also estimated the conformal dimensions of the defect primaries in $d=3$ by applying the Pad\'e approximation to the $\epsilon$-expansion results, and compared them with the known results obtained by other methods and those from the factorization conjecture, respectively.
We discuss the operator identifications that remain open below.

For the line defect with $N=1$, the correspondence between the defect primaries in $d=4-\epsilon$ and those in $d=2$ is not clear except for the two lowest primaries $[\hphi_1]$ and $\hat s_+$.
In section \ref{ss:line_pade}, we assumed that the ordering of the conformal dimensions is preserved as $\epsilon \to 2$.
If this is the case, the third- and fourth-lowest parity-even scalar primaries in $d=3$ are $\hat s'_+$ and $\hat s''_-$, and their conformal dimensions are estimated to be $3.85$ from the two-loop approximants and $4.42$ from the one-loop approximant, respectively.
Another possibility is that $\hat s''_-$ flows to the $\hD = 4$ sector while $\hat s'_+$ flows to the $\hD = 6$ sector.
In this case, the third- and fourth-lowest primaries are $\hat s''_-$ and $\hat s'_+$, and the two-loop Pad\'e approximants give $4.04$ for $\hat s''_-$ and $4.68$ or $4.46$ for $\hat s'_+$.
The fuzzy sphere regularization gives $4.06(18)$ \cite{Hu:2023ghk} and $4.4(3)$ \cite{Zhou:2023fqu} for these two primaries, which are close to our estimates in both cases.
Thus, we cannot determine the correspondence between the operators solely from the conformal dimensions at the current precision.
It would be necessary to include the higher-order terms in $\epsilon$ or compare other data such as the DOE coefficients to settle this issue.

For the surface defect, we did not identify the boundary operator that corresponds to $\hO_A$ in section \ref{ss:extrapolation}.
Let $\hat\CT^{\,\text{bdy}}_{AB}$ be the lowest symmetric traceless tensor of $\O(N)$ on the boundary, and $\hat S^{\,\text{bdy}}$ be the lowest $\O(N)$ singlet scalar above the displacement operator.
If the theory factorizes, there are two candidates with the same quantum numbers as $\hO_A$:
\begin{align}\label{eq:O_A relation}
    \hat\CT^{\,\text{bdy}}_{\text{L},\,AB}\,\hat\CT^{\,\text{bdy}}_{\text{R},\,AB} \ ,
    \qquad
    \hat S^{\,\text{bdy}}_{\text{L}} + \hat S^{\,\text{bdy}}_{\text{R}} \ .
\end{align}
The fuzzy sphere regularization gives $\hD_{\hat\CT}^{\text{bdy}} = 2.499(8)$ for $N=3$ \cite{Feng:2026iii} and a scalar operator of dimension $5.31$ for $N=1$ \cite{Dedushenko:2024nwi}, which may be identified with $\hat S^{\,\text{bdy}}$.
The value of $\hD_{\hO_A}$ obtained by Pad\'e$_{[1,1]}$ in table \ref{tab:interface_dimensions} is close to $2\,\hD_{\hat\CT}^{\text{bdy}}$ for $N=3$ and $\hD_{\hat S}^{\text{bdy}}$ for $N=1$.
However, Pad\'e$_{[2,0]}$ takes much smaller values.
It would be interesting to examine this correspondence by calculating the higher-order terms in $\epsilon$ and the boundary spectrum for other values of $N$.

For the localized defect, if the theory factorizes, it is equivalent at $\epsilon=1$ to the $\O(N)$ model on the slab in figure \ref{fig:spatial-interface-slab}.
Thus, we can compare the defect-induced part $\langle\,T^{\tau\tau}\,\rangle_{\CD,\,\beta}^{\text{def}}$ with that calculated in a three-dimensional slab \cite{Krech:1992zz}.
However, one cannot simply set $\epsilon = 1$ in \eqref{eq:surface thermal 1-pt stress localized} as it satisfies the conservation law in $d=4$ and depends on $\tau$, while the conservation law yields a constant at $\epsilon=1$, where $\tau$ is the only transverse direction.
Instead, we integrate $\langle\,T^{\tau\tau}\,\rangle_{\CD,\,\beta}^{\text{def}}$ over $\vec{x}_\perp$ to find
\begin{align}\label{eq:bulk stress at eps=1}
    \int \d^{1-\epsilon}\vec{x}_\perp\,\langle\,T^{\tau\tau}(x)\,\rangle_{\CD,\,\beta}^{\text{def}}
        =
            \frac{1}{\beta^3}\left[\,\epsilon\,\frac{\pi\,N}{N+8}
            +
            O(\epsilon^\frac{3}{2})\,\right] \ .
\end{align}
This integral is independent of $\tau$ for general $\epsilon$ due to the conservation law, and reduces to $\langle\,T^{\tau\tau}\,\rangle_{\CD,\,\beta}^{\text{def}}$ itself at $\epsilon=1$.

For the slab, let $\Delta_{\text{O,O}}/\beta^2$ and $\Delta_{\text{per}}/\beta^2$ be the finite-size parts of the free energy per unit area divided by the temperature for the Dirichlet and periodic boundary conditions, respectively.
The coefficients $\Delta_{\text{O,O}}$ and $\Delta_{\text{per}}$ are called the Casimir amplitudes, and their $\epsilon$-expansions \cite{Krech:1992zz} yield
\begin{align}\label{eq:slab stress 1-pt}
    \begin{aligned}
        \langle\,T^{\tau\tau}\,\rangle_{\text{slab}} - \langle\,T^{\tau\tau}\,\rangle_{\beta}
            &=
                \frac{2}{\beta^3}\left(\Delta_{\text{O,O}} - \Delta_{\text{per}}\right) \\
            &=
                \frac{\pi^2\,N}{48\,\beta^3}\,\Bigg[\,1
                +
                \epsilon\,\Bigg(\frac{\log(\pi\,e^{\gamma_\text{E}})}{2}
                -
                \frac{\zeta'(4)}{\zeta(4)}
                -
                \frac{\log 2}{15}
                -
                \frac{7\,N+26}{4\,(N+8)}\Bigg)
                +
                O(\epsilon^\frac{3}{2})\,\Bigg] \ .
    \end{aligned}
\end{align}
For $N=1$, the extrapolated values of \eqref{eq:bulk stress at eps=1} and \eqref{eq:slab stress 1-pt} in units of $\beta^{-3}$ are $0.349$ and $0.198$, respectively.

For the energy density profile, there is no preferred method to extrapolate to $\epsilon=1$.
We restore the full dependence of the Matsubara zero mode on the thermal mass in \eqref{eq:surface thermal 1-pt phi2 localized}, then directly set $\epsilon=1$ and $v=0$ after merging the integrands appropriately to find
\begin{align}\label{eq:localized phi2 at eps=1}
    \begin{aligned}
        f(\theta,0)\big|_{\epsilon=1}
            &=
                -\frac{3\,N}{2\,(N+8)}\,\frac{\d}{\d s}\,\bigg[\,a^{-s}
                +
                2\,\mathrm{Re}\,\mathrm{Li}_{s-1}(e^{\i\theta})
                +
                2\,\cot\theta\,\,\mathrm{Im}\,\mathrm{Li}_s(e^{\i\theta}) \\
            &\qquad\qquad
                +
                4\,\mathrm{Re}\left(e^{\i\theta}\,\Phi\left(e^{\i\theta},s,1+\frac{a}{2}\right)
                -
                \mathrm{Li}_s(e^{\i\theta})\right)\bigg]_{s=0} \ ,
    \end{aligned}
\end{align}
where $a:=\sqrt{2\,(N+2)/(3\,(N+8))}$, $\operatorname{Li}_s$ denotes the polylogarithm function, and $\Phi(z,s,\alpha):=\sum_{j=0}^\infty\,z^j/(j+\alpha)^s$ denotes the Lerch transcendent.
On the other hand, the energy profile in the slab \cite{PhysRevE.52.1345}, which is defined by subtracting the contribution of the periodic boundary condition from that of two ordinary boundaries, is given in our convention by
\begin{align}\label{eq:slab phi2 1-pt}
    \begin{aligned}
        f_{\text{slab}}(\theta)
            &=
                -\frac{N}{16\,\pi^2}\,\Bigg\{\left(\frac{\pi^2}{\sin^2\frac{\theta}{2}}
                -
                \frac{\pi^2}{3}\right)\Bigg[\,1
                +
                \frac{\epsilon}{N+8}\,\Bigg(3\,\log(4\,\pi\,e^{\gamma_\text{E}}) \\
            &\qquad\qquad
                +
                (N+2)\left(\log\frac{\pi}{\sin\frac{\theta}{2}}
                -
                \frac{1}{2}\right)\Bigg)\Bigg]
                -
                \epsilon\,\Bigg[\,\zeta'\left(2,\frac{\theta}{2\,\pi}\right)
                +
                \zeta'\left(2,1-\frac{\theta}{2\,\pi}\right) \\
            &\qquad\qquad
                -
                2\,\zeta'(2)
                +
                \frac{\pi^2\,(N+2)}{6\,(N+8)}\,\Bigg]\Bigg\}
                -
                b_{\phi^2} \ ,
    \end{aligned}
\end{align}
where $\zeta'(s,x)=\partial_s\zeta(s,x)$ denotes the derivative of the Hurwitz zeta function with respect to its first argument, and $b_{\phi^2}$ is defined in \eqref{eq:bulk homogeneous phi2 coeff}.
Since this has a different functional structure from our result, we extrapolate to $\epsilon=1$ and compare the two numerically at several points of $\tau/\beta$.
For $N=1$, our calculation gives $-3.296$ while the slab result gives $0.128$ at $\tau/\beta=1/20$, and our calculation gives $-0.044$ while the slab result gives $-0.252$ at $\tau/\beta=1/2$.

For both the Casimir pressure and the energy density profile, the results from our localized defect calculation deviate from the slab results substantially.
This does not necessarily mean the factorization fails as the two results are derived from different systems for $\epsilon < 1$ and should agree only at $\epsilon = 1$. 
It would be interesting to see if the agreement becomes better by including the higher-order terms on both sides.

As a future direction, it is worthwhile to extend our results for the line defect operators of dimension four at $\epsilon =0$ to $N\ge 2$, where seven primaries are known to exist together with their conformal dimensions to $O(\epsilon)$ \cite{Belton:2025hbu}, but their explicit forms have not been obtained.
For the surface defect, a numerical calculation of the thermal one-point function in $d=3$ by the Monte Carlo simulation or the fuzzy sphere regularization would provide an independent test of our results and the factorization conjecture.\footnote{For the three-dimensional Ising model without defects, the thermal one-point function of the energy operator was recently extracted from the spectrum and the OPE coefficients obtained by the fuzzy sphere regularization \cite{Fitzpatrick:2026ldc}.}

\acknowledgments
We are grateful to D.\,Artico, A.\,Chalabi, and  C.\,P.\,Herzog for valuable discussions.
The work of T.\,N. was supported in part by the JSPS Grant-in-Aid for Scientific Research (B) No.\,24K00629, and
Grant-in-Aid for Transformative Research Areas (A) ``Extreme Universe''
No.\,21H05182 and No.\,21H05190, and Fund for the Promotion of Joint International Research (International Leading Research) No.\,26K25627.
T.\,N. would like to thank the Isaac Newton Institute for Mathematical Sciences, Cambridge, for support and hospitality during the programme ``Quantum Field Theory with Boundaries, Impurities, and Defects'' where work on this paper was undertaken.
This work was supported by EPSRC grant no EP/R014604/1.
The work of H.\,N. was supported by JST SPRING, Grant Number JPMJSP2138. Y.L. gratefully acknowledges scholarship support from the Ito Foundation for International Education Exchange and support from the Multidisciplinary PhD Program for Pioneering Quantum Beam Application (PQBA) at The University of Osaka.

\subsubsection*{Statement on the use of AI}
In this work, we used Claude (Opus 5.6 and Fable 5.2, Anthropic) and GPT (6.3 Astra and 6.2 Astra, OpenAI) to write codes, assist in deriving some of the formulas, and cross-check our analytic calculations.
We also used them to draft and revise parts of the text and proofread the manuscript.
The authors formulated the research problem, directed the calculations, and made all the scientific decisions.
We have reviewed and verified all the results and the text, and take full responsibility for the content of this paper.

\newpage
\appendix

\section{Notation}\label{app:notation}
We summarize the notation used in this paper in table \ref{tab:notation}.

\begin{table}[h]
    \centering
    \renewcommand{\arraystretch}{1.15}
    \begin{tabular}{lp{9.2cm}}
        \toprule
        symbol & meaning \\
        \midrule
            $d,~p,~q:=d-p$ & dimensions of bulk, defect, and transverse directions \\
            $\CD^{(p)}$ & $p$-dimensional defect \\
            $x^\mu$ ~ $(\mu=0,\cdots,d-1)$ & bulk coordinates \\
            $\hat x^{\ha}$ ~ $(\ha=0,\cdots,p-1)$ & coordinates on defect \\
            $x_\perp^i$ ~ $(i=p,\cdots,d-1)$ & coordinates transverse to defect \\
            $\beta$,~$\tau$ & inverse temperature and coordinate of thermal circle \\
            $\vec{x}$,~$\vec{x}_\perp$ & spatial coordinates and those transverse to defect \\
            $z:=|x_\perp|/\beta$ & dimensionless distance to defect \\
            $\theta:=2\,\pi\,\tau/\beta$,~$v:=2\,\pi\,|\vec{x}_\perp|/\beta$ & dimensionless coordinates for localized defect \\
            $m_T$,~$\rho$ & thermal mass, and distance to defect in units of $1/m_T$ \\
        \midrule
            $e^\mu$ & future-pointing unit vector in $\tau$ direction \\
            $n^\mu:=\delta^\mu_i\,x_\perp^i/|x_\perp|$ & unit vector normal to defect \\
            $\eta:=n_\mu\,e^\mu$ & angular variable for localized defect \\
            $h^{\mu\nu}$,~$h_\perp^{\mu\nu}:=\delta^{\mu\nu}-h^{\mu\nu}$ & projectors parallel and transverse to defect \\
            $\sfs_{1,2,3,4}^{\mu\nu}$ & tensor structures in \eqref{tensor basis}, \eqref{tensor basis thermal}, and \eqref{tensor basis localized} \\
            $(\mu\nu)$,~$\langle\mu\nu\rangle$ & unit-weight and traceless symmetrizations of indices \\
        \midrule
            $A,B=1,\cdots,N$ & $\O(N)$ indices \\
            $\lambda$,~$h$ & renormalized bulk and defect couplings \\
            $\hphi_A$,~$\hatt_{s,A}^{\,i_1\cdots i_s}$ & defect limits of $\phi_A$ and its transverse derivatives \\
            $[\CO]$ & renormalized operator (without brackets in subscripts) \\
            $\CO$,~$\Delta_\CO$,~$l$ & bulk primary, its dimension, and $\SO(d)$ spin \\
            $\hO_{(s,j)}$,~$\hD_{\hO}$ & defect primary, its $\SO(q)\times\SO(p)$ spin, and dimension \\
        \midrule
            $\langle\cdots\rangle_\beta$,~$\langle\cdots\rangle_\CD$,~$\langle\cdots\rangle_{\CD,\,\beta}$ & thermal, defect, and thermal defect correlators \\
            $\langle\cdots\rangle_{\CD,\,\beta}^{\text{def}}$ & defect-induced part of thermal one-point function \\
            $C_\CO$,~$C_{\hO}$ & two-point coefficients of bulk and defect primaries \\
            $a_\CO$,~$a_T$ & one-point coefficients at zero temperature \\
            $b_\CO$,~$b_T$ & thermal one-point coefficients without defect \\
            $\hat b_{\hO}^{\,\text{wrap}}$,~$\hat b_{\hO}^{\,\text{loc}}$ & those of $\hO$ for wrapping and localized defects \\
            $c_{\CO\hO}$,~$b_{\CO\hO}$,~$b_{T\hO}^{(I)}$ & bulk-defect two-point coefficient and DOE coefficients \\
        \bottomrule
    \end{tabular}
    \caption{Notation used in this paper.}
    \label{tab:notation}
\end{table}

\FloatBarrier

\section{Renormalization and mixing of defect operators}\label{app:renormalization}

In this appendix, we list the wave-function renormalization and the anomalous dimension matrices of the defect operators in sections \ref{sec:line_defect} and \ref{sec:O(N)_phi2_bulk_int}.
For each set of the operators with mixing, we label the operators as $\CO_1, \CO_2, \cdots$ in the order listed in tables \ref{tab:line_defect_primary} and \ref{tab:surface_defect_operators}.

\subsection{Line defect}\label{app:line_defect}
We determine the wave-function renormalization of the defect operators in table \ref{tab:line_defect_primary} by following the general procedure in section \ref{ss:Op_mix}.
Since the fixed point $h_\ast$ is of order one, $z^{(k)}$ here denotes the term of order $k$ in $\lambda$ while keeping all orders in $h$.
The matrices $\gamma_1$ and $\gamma_2$ in \eqref{eq:g_gamma_D_expansions} are obtained by substituting $\lambda_\ast$ and $h_\ast$ into \eqref{eq:gamma_from_z} and expanding it in $\epsilon$.

\subsubsection{Operator with $\hD_0 = 1$}
There is a unique operator $\hphi_1$ without mixing.
We find the wave-function renormalization
\begin{align}\label{eq:line_Z_unmixed}
    \begin{aligned}
        Z_{\hphi_1}
            &=
                1 - \frac{1}{\epsilon}\left[\,\frac{\lambda\,h^2}{64\,\pi^2} - \frac{5\,\lambda^2\,h^4}{12288\,\pi^4} - \frac{N+8}{9216\,\pi^4}\,\lambda^2\,h^2 + \frac{N+2}{18432\,\pi^4}\,\lambda^2\,\right] \\
            &\qquad
                + \frac{1}{\epsilon^2}\left[\,\frac{\lambda^2\,h^4}{24576\,\pi^4} - \frac{N+8}{9216\,\pi^4}\,\lambda^2\,h^2\,\right]
                + O\left(\lambda^3\right) \ .
    \end{aligned}
\end{align}
Using \eqref{eq:gamma_from_z}, the conformal dimension \eqref{eq:dim_phi_1} is obtained up to $O(\epsilon^2)$.

\subsubsection{Operators with $\hD_0 = 2$}
There are two operators $\hphi_1^2$ and $\hphi^2$ mixing with each other.
We require that the three-point functions $\langle\,[\hphi_A]\,[\hphi_B]\,[\CO_i]\,\rangle$ be finite through second order in $\lambda$.
We then find
\begin{align}
    \begin{aligned}
        z^{(1)}
            &=
                \frac{\lambda\,h^2}{96\,\pi^2}
                \begin{pmatrix}
                    3 & 0 \\
                    2 & 1
                \end{pmatrix}
                + \frac{\lambda}{48\,\pi^2}
                \begin{pmatrix}
                    2 & 1 \\
                    0 & N+2
                \end{pmatrix} \ , \\
        z^{(2)}
            &=
                \frac{1}{\epsilon}\left[\,
                    - \frac{\lambda^2\,h^4}{3072\,\pi^4}
                    \begin{pmatrix}
                        1 & 0 \\
                        1 & 0
                    \end{pmatrix}
                    + \frac{\lambda^2\,h^2}{13824\,\pi^4}
                    \begin{pmatrix}
                        3\,N+2 & -5 \\
                        -2\,(N-2) & -2\,N
                    \end{pmatrix}
                \right. \\
            &\qquad\qquad
                \left.
                    + \frac{\lambda^2}{2304\,\pi^4}
                    \begin{pmatrix}
                        N+6 & 2 \\
                        0 & 3\,(N+2)
                    \end{pmatrix}
                \,\right]
                - \frac{\lambda^2\,h^4}{6144\,\pi^4}
                \begin{pmatrix}
                    5 & 0 \\
                    4 & 1
                \end{pmatrix} \\
            &\qquad
                - \frac{\lambda^2\,h^2}{41472\,\pi^4}
                \begin{pmatrix}
                    9\,N+96+16\,\pi^2 & 3+2\,\pi^2 \\
                    6\,(N+10)+2\,\pi^2\,(N+6) & 6\,(N+6)+4\,\pi^2
                \end{pmatrix} \\
            &\qquad
                - \frac{\lambda^2}{9216\,\pi^4}
                \begin{pmatrix}
                    N+10 & 4 \\
                    0 & 5\,(N+2)
                \end{pmatrix} \ ,
    \end{aligned}
\end{align}
and
\begin{align}
    \begin{aligned}
        \gamma_1
            &=
                \frac{1}{N+8}
                \begin{pmatrix}
                    3\,N+26 & 1 \\
                    2\,(N+8) & 2\,(N+5)
                \end{pmatrix} \ , \\
        \gamma_2
            &=
                - \frac{1}{2\,(N+8)^3}
                \begin{pmatrix}
                    2\,(3\,N^3+78\,N^2+646\,N+1772) & N^2+2\,N+12 \\
                    6\,(N+7)(N+8)(N+10) & N^3+8\,N^2+68\,N+184
                \end{pmatrix} \\
            &\qquad
                - \frac{\pi^2}{3\,(N+8)}
                \begin{pmatrix}
                    8 & 1 \\
                    N+6 & 2
                \end{pmatrix} \ .
    \end{aligned}
\end{align}
The leading-order result $\gamma_1$ agrees with \cite{Cuomo:2021kfm}.

For $N=1$, the two operators coincide since $\hphi^2 = \hphi_1^2$.
The wave-function renormalization of $\hphi_1^2$ is then given by
\begin{align}\label{eq:line_Z_phi1sq}
    \begin{aligned}
    Z_{\hphi_1^2}
        &=
            \left(Z_{11} + Z_{12}\right)\Big|_{N=1}
        =
            \left(Z_{21} + Z_{22}\right)\Big|_{N=1} \\
        &=
                1 - \frac{1}{\epsilon}\left[\,\frac{\lambda\,h^2}{32\,\pi^2} + \frac{\lambda}{16\,\pi^2} - \frac{5\,\lambda^2\,h^4}{6144\,\pi^4} - \frac{6+\pi^2}{2304\,\pi^4}\,\lambda^2\,h^2 - \frac{5\,\lambda^2}{3072\,\pi^4}\,\right] \\
            &\qquad
                + \frac{1}{\epsilon^2}\left[\,\frac{\lambda^2\,h^4}{3072\,\pi^4} - \frac{\lambda^2}{256\,\pi^4}\,\right]
                + O\left(\lambda^3\right) \ .
    \end{aligned}
\end{align}

\subsubsection{Operators with $\hD_0 = 3$}
There are three operators $\hphi_1^3$, $\hphi^2\,\hphi_1$, and $\partial_\tau^2\hphi_1$, which mix under renormalization.
The last operator is a descendant of $\hphi_1$.
The descendant condition \eqref{eq:descendant_constraint} with $c_1 = c_2 = 0$ and $c_3 = 1$ gives
\begin{align}
    Z_{31}
        =
            Z_{32}
        =
            0 \ ,
    \qquad
    Z_{33}
        =
            Z_{\hphi_1} \ ,
\end{align}
where $Z_{\hphi_1}$ is given in \eqref{eq:line_Z_unmixed}.
We fix the first two rows of $Z$ by requiring that the two-point functions $\langle\,[\hphi_1]\,[\CO_i]\,\rangle$ and the four-point functions $\langle\,[\hphi_A]\,[\hphi_B]\,[\hphi_C]\,[\CO_i]\,\rangle$ with $i=1,2$ be finite through second order in $\lambda$:
\begin{align}
    \begin{aligned}
        z^{(1)}
            &=
                \frac{\lambda\,h^2}{192\,\pi^2}
                \begin{pmatrix}
                    9 & 0 & 0 \\
                    4 & 5 & 0 \\
                    0 & 0 & 3
                \end{pmatrix}
                + \frac{\lambda}{48\,\pi^2}
                \begin{pmatrix}
                    6 & 3 & 0 \\
                    0 & N+8 & 0 \\
                    0 & 0 & 0
                \end{pmatrix} \ , \\
        z^{(2)}
            &=
                \frac{1}{\epsilon}\left[\,
                    - \frac{\lambda^2\,h^4}{24576\,\pi^4}
                    \begin{pmatrix}
                        21 & 0 & 0 \\
                        16 & 5 & 0 \\
                        0 & 0 & 1
                    \end{pmatrix}
                    + \frac{\lambda^2\,h^2}{27648\,\pi^4}
                    \begin{pmatrix}
                        3\,(3\,N-38) & -57 & 0 \\
                        -4\,(N+14) & -2\,(5\,N+46) & 0 \\
                        0 & 0 & 3\,(N+8)
                    \end{pmatrix}
                \right. \\
            &\qquad\qquad
                \left.
                    + \frac{\lambda^2}{768\,\pi^4}
                    \begin{pmatrix}
                        N+2 & -3 & 0 \\
                        0 & 0 & 0 \\
                        0 & 0 & 0
                    \end{pmatrix}
                \,\right]
                - \frac{\lambda^2\,h^4}{12288\,\pi^4}
                \begin{pmatrix}
                    15 & 0 & 0 \\
                    8 & 7 & 0 \\
                    0 & 0 & 5
                \end{pmatrix} \\
            &\qquad
                - \frac{\lambda^2\,h^2}{82944\,\pi^4}
                \begin{pmatrix}
                    9\,(3\,N+40)+96\,\pi^2 & 18+12\,\pi^2 & \frac{27}{16\,\pi^2}\,M^{-\epsilon} \\
                    12\,(N+12)+4\,\pi^2\,(N+14)~ & 3\,(7\,N+76)+48\,\pi^2 & \frac{3\,(N+8)}{16\,\pi^2}\,M^{-\epsilon} \\
                    0 & 0 & 9\,(N+8)
                \end{pmatrix} \\
            &\qquad
                - \frac{\lambda^2}{18432\,\pi^4}
                \begin{pmatrix}
                    3\,(3\,N+38) & 78 & 0 \\
                    0 & 35\,N+166 & 0 \\
                    0 & 0 & -(N+2)
                \end{pmatrix} \ ,
    \end{aligned}
\end{align}
and
\begin{align}
    \begin{aligned}
        \gamma_1
            &=
                \frac{1}{2\,(N+8)}
                \begin{pmatrix}
                    3\,(3\,N+28) & 6 & 0 \\
                    4\,(N+8) & 7\,(N+8) & 0 \\
                    0 & 0 & 3\,(N+8)
                \end{pmatrix} \ , \\
        \gamma_2
            &=
                - \frac{1}{2\,(N+8)^3}
                \begin{pmatrix}
                    3\,(3\,N^3+83\,N^2+714\,N+2056) & 3\,(N^2+11\,N+84) & 0 \\
                    2\,(N+8)(3\,N^2+53\,N+226) & 4\,(N+8)(N^2+19\,N+85) & 0 \\
                    0 & 0 & 0
                \end{pmatrix} \\
            &\qquad
                - \frac{3\,N^2+49\,N+194}{2\,(N+8)^2}
                \begin{pmatrix}
                    0 & 0 & 0 \\
                    0 & 0 & 0 \\
                    0 & 0 & 1
                \end{pmatrix}
                - \frac{\pi^2}{3\,(N+8)}
                \begin{pmatrix}
                    24 & 3 & 0 \\
                    N+14 & 12 & 0 \\
                    0 & 0 & 0
                \end{pmatrix} \\
            &\qquad
                - \frac{1}{48\,\pi^2\,(N+8)}
                \begin{pmatrix}
                    0 & 0 & 9 \\
                    0 & 0 & N+8 \\
                    0 & 0 & 0
                \end{pmatrix} \ .
    \end{aligned}
\end{align}
The factor $M^{-\epsilon}$ accounts for the difference between the classical dimension $3-\frac{3}{2}\,\epsilon$ of the cubic operators and that of $\partial_\tau^2\hphi_1$, $3-\frac{1}{2}\,\epsilon$.
The mixing of the cubic operators with $\partial_\tau^2\hphi_1$ starts at second order in $\lambda$.

\subsubsection{Operators with $\hD_0 = 4$ $(N=1)$}
There are four operators $\hphi_1^4$, $\partial_\tau\hphi_1\,\partial_\tau\hphi_1$, $\partial_i\hphi_1\,\partial_i\hphi_1$, and $\partial_\tau^2(\hphi_1^2)$ for $N=1$, which mix under renormalization.
The last operator is a descendant of $\hphi_1^2$.
The descendant condition \eqref{eq:descendant_constraint} with $c_1 = c_2 = c_3 = 0$ and $c_4 = 1$ gives
\begin{align}
    Z_{41}
        =
            Z_{42}
        =
            Z_{43}
        =
            0 \ ,
    \qquad
    Z_{44}
        =
            Z_{\hphi_1^2} \ ,
\end{align}
where $Z_{\hphi_1^2}$ is given in \eqref{eq:line_Z_phi1sq}.
Thus, the descendant is renormalized multiplicatively, while the other three operators can mix with it.
We fix the first three rows of $Z$ by requiring that the three-point functions $\langle\,[\hphi_1]\,[\hphi_1]\,[\CO_i]\,\rangle$ and the five-point functions $\langle\,[\hphi_1]\,[\hphi_1]\,[\hphi_1]\,[\hphi_1]\,[\CO_i]\,\rangle$ with $i=1,2,3$ be finite through second order in $\lambda$:
\begin{align}
    \begin{aligned}
        z^{(1)}
            &=
                \frac{\lambda\,h^2}{96\,\pi^2}
                \begin{pmatrix}
                    6 & 0 & 0 & 0 \\
                    0 & 3 & 0 & 0 \\
                    0 & 0 & 1 & 0 \\
                    0 & 0 & 0 & 3
                \end{pmatrix}
                + \frac{\lambda}{96\,\pi^2}
                \begin{pmatrix}
                    36 & 0 & 0 & 0 \\
                    0 & 1 & 1 & 1 \\
                    0 & 5 & 5 & -1 \\
                    0 & 0 & 0 & 6
                \end{pmatrix} \ , \\
        z^{(2)}
            &=
                \frac{1}{\epsilon}\left[\,
                    - \frac{\lambda^2\,h^4}{3072\,\pi^4}
                    \begin{pmatrix}
                        5 & 0 & 0 & 0 \\
                        0 & 1 & 0 & 0 \\
                        0 & 0 & 0 & 0 \\
                        0 & 0 & 0 & 1
                    \end{pmatrix}
                    + \frac{\lambda^2\,h^2}{27648\,\pi^4}
                    \begin{pmatrix}
                        -540 & 0 & 0 & 0 \\
                        0 & 45 & -5 & -9 \\
                        0 & -35 & 3 & 7 \\
                        0 & 0 & 0 & 0
                    \end{pmatrix}
                \right. \\
            &\qquad\qquad
                \left.
                    + \frac{\lambda^2}{1536\,\pi^4}
                    \begin{pmatrix}
                        -54 & 0 & 0 & 0 \\
                        0 & 1 & 1 & 1 \\
                        0 & 5 & 5 & -1 \\
                        0 & 0 & 0 & 6
                    \end{pmatrix}
                \,\right]
                - \frac{\lambda^2\,h^4}{6144\,\pi^4}
                \begin{pmatrix}
                    10 & 0 & 0 & 0 \\
                    0 & 5 & 0 & 0 \\
                    0 & 0 & 1 & 0 \\
                    0 & 0 & 0 & 5
                \end{pmatrix} \\
            &\qquad
                + \frac{\lambda^2\,h^2}{165888\,\pi^4}
                \begin{pmatrix}
                    -432\,(3+\pi^2) & 0 & 0 & 0 \\
                    0 & 201-72\,\pi^2 & -251+24\,\pi^2 & -123 \\
                    0 & -1303+120\,\pi^2 & 421-72\,\pi^2 & 269-24\,\pi^2 \\
                    0 & 0 & 0 & -72\,(6+\pi^2)
                \end{pmatrix} \\
            &\qquad
                - \frac{\lambda^2}{18432\,\pi^4}
                \begin{pmatrix}
                    612 & 0 & 0 & 0 \\
                    0 & 1 & 1 & 7 \\
                    0 & 29 & 29 & -7 \\
                    0 & 0 & 0 & 30
                \end{pmatrix}
                + z^{(2)}_\text{off} \ .
    \end{aligned}
\end{align}
Here, $z^{(2)}_\text{off}$ stands for the mixing between $\hphi_1^4$ and the bilinear operators, which starts at second order in $\lambda$:
\begin{align}
    \begin{aligned}
        z^{(2)}_\text{off}
            &=
                \frac{\lambda^2\,h^2}{24576\,\pi^6}\,M^{-\epsilon}
                \begin{pmatrix}
                    0 & 2 & 0 & -1 \\
                    0 & 0 & 0 & 0 \\
                    0 & 0 & 0 & 0 \\
                    0 & 0 & 0 & 0
                \end{pmatrix}
                - \frac{\lambda^2}{3072\,\pi^6}\,M^{-\epsilon}
                \begin{pmatrix}
                    0 & 1 & 1 & 0 \\
                    0 & 0 & 0 & 0 \\
                    0 & 0 & 0 & 0 \\
                    0 & 0 & 0 & 0
                \end{pmatrix} \\
            &\qquad
                - \frac{\lambda^2}{1152\,\pi^2}\,M^{\epsilon}
                \begin{pmatrix}
                    0 & 0 & 0 & 0 \\
                    7 & 0 & 0 & 0 \\
                    17 & 0 & 0 & 0 \\
                    0 & 0 & 0 & 0
                \end{pmatrix} \ .
    \end{aligned}
\end{align}

The factors $M^{\pm\epsilon}$ account for the difference between the classical dimension $4-2\,\epsilon$ of $\hphi_1^4$ and that of the other operators, $4-\epsilon$.
The coefficients of the anomalous dimension matrix are
\begin{align}
    \gamma_1
        =
            \frac{1}{18}
            \begin{pmatrix}
                144 & 0 & 0 & 0 \\
                0 & 55 & 1 & 1 \\
                0 & 5 & 23 & -1 \\
                0 & 0 & 0 & 60
            \end{pmatrix} \ ,
    \qquad
    \gamma_2
        =
            \begin{pmatrix}
                a & {\bf b}^{T} \\
                {\bf c} & {\bf m}
            \end{pmatrix} \ ,
\end{align}
where
\begin{align}
    \begin{aligned}
        a
            &=
                -\left(\frac{263}{27} + 2\,\pi^2\right) \ ,
        \qquad
        {\bf b}
        =
            \frac{1}{72\,\pi^2}
            \begin{pmatrix}
                4 \\
                -2 \\
                -3
            \end{pmatrix} \ ,
        \qquad
        {\bf c}
            =
                -\frac{2\,\pi^2}{81}
                \begin{pmatrix}
                    7 \\
                    17 \\
                    0
                \end{pmatrix} \ , \\
        {\bf m}
            &=
                \frac{1}{1944}
                \begin{pmatrix}
                    -1153-648\,\pi^2 & -2197+216\,\pi^2 & -1081 \\
                    -11561+1080\,\pi^2 & 4891-648\,\pi^2 & 2395-216\,\pi^2 \\
                    0 & 0 & -12\,(557+54\,\pi^2)
                \end{pmatrix} \ .
    \end{aligned}
\end{align}

\subsection{Surface defect}\label{app:surface_defect}
We determine the wave-function renormalization of the defect operators in table \ref{tab:surface_defect_operators} by following the general procedure in section \ref{ss:Op_mix}.
In contrast to the line defect, the fixed point $h_\ast$ in \eqref{eq:h_fixed_surface} is of order $\epsilon$, and $z^{(k)}$ here denotes the term of order $k$ in $\lambda$ and $h$.

\subsubsection{Operators without mixing}
The defect operators of dimension less than four in table \ref{tab:surface_defect_operators} do not have mixing.
For them, we find the wave-function renormalization 
\begin{align}\label{eq:surface_Z_unmixed}
    \begin{aligned}
        Z_{\hphi}
            &=
                1 - \frac{1}{\epsilon}\left[\,\frac{h}{\pi} - \frac{N+2}{96\,\pi^3}\,\lambda\,h + \frac{N+2}{18432\,\pi^4}\,\lambda^2\,\right]
                - \frac{1}{\epsilon^2}\,\frac{N+2}{96\,\pi^3}\,\lambda\,h
                + O\left((\lambda,h)^3\right) \ , \\
        Z_{\hatt_1}
            &=
                1 - \frac{1}{\epsilon}\left[\,- \frac{N+2}{192\,\pi^3}\,\lambda\,h + \frac{N+2}{18432\,\pi^4}\,\lambda^2\,\right]
                + O\left((\lambda,h)^3\right) \ , \\
        Z_{\hphi^2}
            &=
                1 - \frac{1}{\epsilon}\left[\,\frac{2\,h}{\pi} + \frac{N+2}{48\,\pi^2}\,\lambda - \frac{N+2}{24\,\pi^3}\,\lambda\,h - \frac{5\,(N+2)}{9216\,\pi^4}\,\lambda^2\,\right] \\
            &\qquad
                + \frac{1}{\epsilon^2}\left[\,\frac{h^2}{\pi^2} + \frac{N+2}{48\,\pi^3}\,\lambda\,h - \frac{N+2}{768\,\pi^4}\,\lambda^2\,\right]
                + O\left((\lambda,h)^3\right) \ , \\
        Z_{\hphi\,\hatt_1}
            &=
                1 - \frac{1}{\epsilon}\left[\,\frac{h}{\pi} + \frac{N+2}{48\,\pi^2}\,\lambda - \frac{N+2}{48\,\pi^3}\,\lambda\,h - \frac{5\,(N+2)}{9216\,\pi^4}\,\lambda^2\,\right] \\
            &\qquad
                + \frac{1}{\epsilon^2}\left[\,\frac{N+2}{96\,\pi^3}\,\lambda\,h - \frac{N+2}{768\,\pi^4}\,\lambda^2\,\right]
                + O\left((\lambda,h)^3\right) \ .
    \end{aligned}
\end{align}
Using \eqref{eq:gamma_from_z}, the conformal dimensions of the four operators are obtained in section \ref{sec:defect-defect 2-pt} up to $O(\epsilon^2)$.

\subsubsection{Operators with mixing}
The defect operators of dimension four in table \ref{tab:surface_defect_operators} have mixing within each of the four sets.

\subsubsection*{Operators with spin $(s,j)=(2,0)$}
The first set consists of two operators $\hatt_1^{\langle i}\,\hatt_1^{j\rangle}$ and $\hphi\,\hatt_2^{ij}$.
In addition to the two-point functions, we require that the three-point function $\langle\,[\hatt_1^{\,i}]\,[\hatt_1^{\,j}]\,[\hphi\,\hatt_2^{ij}]\,\rangle$ be finite through second order in the couplings.
We then find
\begin{align}
    \begin{aligned}
        z^{(1)}
            &=
                \frac{h}{\pi}
                \begin{pmatrix}
                    0 & 0 \\
                    0 & 1
                \end{pmatrix}
                + \frac{N+2}{144\,\pi^2}\,\lambda
                \begin{pmatrix}
                    1 & 1 \\
                    2 & 2
                \end{pmatrix} \ , \\
        z^{(2)}
            &=
                \frac{1}{\epsilon}\left[\,
                    - \frac{N+2}{288\,\pi^3}\,\lambda\,h
                    \begin{pmatrix}
                        0 & 1 \\
                        2 & 1
                    \end{pmatrix}
                    + \frac{N+2}{2304\,\pi^4}\,\lambda^2
                    \begin{pmatrix}
                        1 & 1 \\
                        2 & 2
                    \end{pmatrix}
                \,\right] \\
            &\qquad
                - \frac{N+2}{3456\,\pi^3}\,\lambda\,h
                \begin{pmatrix}
                    36 & 1 \\
                    0 & 53
                \end{pmatrix}
                - \frac{N+2}{27648\,\pi^4}\,\lambda^2
                \begin{pmatrix}
                    7 & 7 \\
                    8 & 8
                \end{pmatrix} \ ,
    \end{aligned}
\end{align}
and
\begin{align}
    \begin{aligned}
        \gamma_1
            &=
                \frac{1}{3\,(N+8)}
                \begin{pmatrix}
                    N+2 & N+2 \\
                    2\,(N+2) & 2\,(N+11)
                \end{pmatrix} \ , \\
        \gamma_2
            &=
                \frac{N+2}{6\,(N+8)^3}
                \begin{pmatrix}
                    -5\,(5\,N+52) & 10\,(N+2) \\
                    4\,(7\,N+26) & 4\,(2\,N+31)
                \end{pmatrix} \ .
    \end{aligned}
\end{align}

\subsubsection*{Operators with spin $(s,j)=(1,1)$}
The second set consists of the operators $\hphi\,\hat\partial^{\ha}\hatt_1^{\,i}$ and $(\hat\partial^{\ha}\hphi)\,\hatt_1^{\,i}$.
The sum of the two operators in this set is a descendant:
\begin{align}
        \hphi\,\hat\partial^{\ha}\hatt_1^{\,i} + (\hat\partial^{\ha}\hphi)\,\hatt_1^{\,i}
            =
                \hat\partial^{\ha}\left(\hphi\,\hatt_1^{\,i}\right) \ .
\end{align}
Then, the descendant condition \eqref{eq:descendant_constraint} with $c_1 = c_2 = 1$ gives
\begin{align}
    Z_{11} + Z_{21}
        =
            Z_{12} + Z_{22}
        =
            Z_{\hphi\,\hatt_1} \ ,
\end{align}
where $Z_{\hphi\,\hatt_1}$ is given in \eqref{eq:surface_Z_unmixed}.
This condition and the finiteness of the two-point functions fix $Z$ without the three-point functions:
\begin{align}
    \begin{aligned}
        z^{(1)}
            &=
                \frac{h}{\pi}
                \begin{pmatrix}
                    1 & 0 \\
                    0 & 1
                \end{pmatrix}
                + \frac{N+2}{144\,\pi^2}\,\lambda
                \begin{pmatrix}
                    2 & 2 \\
                    1 & 1
                \end{pmatrix} \ , \\
        z^{(2)}
            &=
                \frac{1}{\epsilon}\left[\,
                    - \frac{N+2}{288\,\pi^3}\,\lambda\,h
                    \begin{pmatrix}
                        1 & 4 \\
                        2 & -1
                    \end{pmatrix}
                    + \frac{N+2}{2304\,\pi^4}\,\lambda^2
                    \begin{pmatrix}
                        2 & 2 \\
                        1 & 1
                    \end{pmatrix}
                \,\right] \\
            &\qquad
                - \frac{N+2}{1728\,\pi^3}\,\lambda\,h
                \begin{pmatrix}
                    37 & 10 \\
                    -1 & 26
                \end{pmatrix}
                - \frac{N+2}{27648\,\pi^4}\,\lambda^2
                \begin{pmatrix}
                    8 & 8 \\
                    7 & 7
                \end{pmatrix} \ ,
    \end{aligned}
\end{align}
and
\begin{align}
    \begin{aligned}
        \gamma_1
            &=
                \frac{1}{3\,(N+8)}
                \begin{pmatrix}
                    2\,(N+11) & 2\,(N+2) \\
                    N+2 & N+20
                \end{pmatrix} \ , \\
        \gamma_2
            &=
                \frac{N+2}{6\,(N+8)^3}
                \begin{pmatrix}
                    -(13\,N+44) & 8\,(N-7) \\
                    13\,N+44 & -8\,(N-7)
                \end{pmatrix} \ .
    \end{aligned}
\end{align}

\subsubsection*{Operators with spin $(s,j)=(0,2)$}
The third set consists of two operators $\hat\partial^{\langle\ha}\hphi\,\hat\partial^{\hb\rangle}\hphi$ and $\hphi\,\hat\partial^{\langle\ha}\hat\partial^{\hb\rangle}\hphi$, whose linear combination is a descendant:
\begin{align}
    2\,\hat\partial^{\langle\ha}\hphi\,\hat\partial^{\hb\rangle}\hphi + 2\,\hphi\,\hat\partial^{\langle\ha}\hat\partial^{\hb\rangle}\hphi
        =
            \hat\partial^{\langle\ha}\hat\partial^{\hb\rangle}\left(\hphi^2\right) \ .
\end{align}
The descendant condition \eqref{eq:descendant_constraint} with $c_1 = c_2 = 2$ gives
\begin{align}
    Z_{11} + Z_{21}
        =
            Z_{12} + Z_{22}
        =
            Z_{\hphi^2} \ ,
\end{align}
where $Z_{\hphi^2}$ is given in \eqref{eq:surface_Z_unmixed}.
Similarly to the second set, we find
\begin{align}
    \begin{aligned}
        z^{(1)}
            &=
                \frac{2\,h}{\pi}
                \begin{pmatrix}
                    1 & 0 \\
                    0 & 1
                \end{pmatrix}
                + \frac{N+2}{144\,\pi^2}\,\lambda
                \begin{pmatrix}
                    1 & 1 \\
                    2 & 2
                \end{pmatrix} \ , \\
        z^{(2)}
            &=
                \frac{1}{\epsilon}\left[\,
                    - \frac{h^2}{\pi^2}
                    \begin{pmatrix}
                        1 & 0 \\
                        0 & 1
                    \end{pmatrix}
                    + \frac{N+2}{144\,\pi^3}\,\lambda\,h
                    \begin{pmatrix}
                        1 & -2 \\
                        -4 & -1
                    \end{pmatrix}
                    + \frac{N+2}{2304\,\pi^4}\,\lambda^2
                    \begin{pmatrix}
                        1 & 1 \\
                        2 & 2
                    \end{pmatrix}
                \,\right] \\
            &\qquad
                - \frac{N+2}{864\,\pi^3}\,\lambda\,h
                \begin{pmatrix}
                    23 & 5 \\
                    13 & 31
                \end{pmatrix}
                - \frac{N+2}{27648\,\pi^4}\,\lambda^2
                \begin{pmatrix}
                    7 & 7 \\
                    8 & 8
                \end{pmatrix} \ ,
    \end{aligned}
\end{align}
and
\begin{align}
    \begin{aligned}
        \gamma_1
            &=
                \frac{1}{3\,(N+8)}
                \begin{pmatrix}
                    N+38 & N+2 \\
                    2\,(N+2) & 2\,(N+20)
                \end{pmatrix} \ , \\
        \gamma_2
            &=
                \frac{N+2}{2\,(N+8)^3}
                \begin{pmatrix}
                    -5\,(N-12) & -(3\,N+44) \\
                    -8\,(N+13) & -10\,N
                \end{pmatrix} \ .
    \end{aligned}
\end{align}

\subsubsection*{Operators with spin $(s,j)=(0,0)$}
The last set consists of the four operators $(\hphi^2)^2$, $\hatt_1\cdot\hatt_1$, $\hphi\,\hat\partial^2\hphi$, and $\hat\partial_{\ha}\hphi\,\hat\partial^{\ha}\hphi$.
A linear combination of the last two operators is a descendant:
\begin{align}
    2\,\hphi\,\hat\partial^2\hphi + 2\,\hat\partial_{\ha}\hphi\,\hat\partial^{\ha}\hphi
        =
            \hat\partial^2\left(\hphi^2\right) \ .
\end{align}
The descendant condition \eqref{eq:descendant_constraint} with $c_1 = c_2 = 0$ and $c_3 = c_4 = 2$ gives
\begin{align}
    Z_{31} + Z_{41}
        =
            Z_{32} + Z_{42}
        =
            0 \ ,
    \qquad
    Z_{33} + Z_{43}
        =
            Z_{34} + Z_{44}
        =
            Z_{\hphi^2} \ .
\end{align}
These conditions and the finiteness of the two-point functions are not sufficient to completely fix $Z_{ij}$.
Some elements of the two-point functions vanish or are finite through the first order in the couplings, and we need three more conditions that the three-point functions $\langle\,[\hphi]\,[\hphi]\,[(\hphi^2)^2]\,\rangle$, $\langle\,[\hphi]\,[\hphi]\,[\hatt_1\cdot\hatt_1]\,\rangle$, and $\langle\,[\hatt_1]\,[\hatt_1]\,[(\hphi^2)^2]\,\rangle$ be finite through second order in the couplings.
It is worth noting that the parallel Laplacian in $\hphi\,\hat\partial^2\hphi$ yields a contact term when it acts on the free propagator $G(x,y)$:
\begin{align}
    \hat\partial_x^2\,G(x,y)
        =
            \frac{1}{\Omega_{d-1}}\,\frac{d\,|\hat x-\hat y|^2 - p\,|x-y|^2}{|x-y|^{d+2}} - \frac{p}{d}\,\delta^{(d)}(x-y) \ ,
\end{align}
where $\Omega_{d-1} = 2\,\pi^\frac{d}{2}/\Gamma(\frac{d}{2})$ is the volume of the unit sphere $\mathbb{S}^{d-1}$.
Taking this contribution into account, we find
\begin{align}
    z^{(1)}
        =
            \frac{2\,h}{\pi}
            \begin{pmatrix}
                2 & 0 & 0 & 0 \\
                0 & 0 & 0 & 0 \\
                0 & 0 & 1 & 0 \\
                0 & 0 & 0 & 1
            \end{pmatrix}
            + \frac{N+2}{144\,\pi^2}\,\lambda
            \begin{pmatrix}
                \frac{6\,(N+8)}{N+2} & 0 & 0 & 0 \\
                0 & 2 & -1 & 1 \\
                0 & -1 & 2 & 1 \\
                0 & 1 & 1 & 2
            \end{pmatrix} \ ,
\end{align}
and
\begin{align}
    \begin{aligned}
        z^{(2)}
            &=
                \frac{1}{\epsilon}\left[\,
                    - \frac{h^2}{\pi^2}
                    \begin{pmatrix}
                        6 & 0 & 0 & 0 \\
                        0 & 0 & 0 & 0 \\
                        0 & 0 & 1 & 0 \\
                        0 & 0 & 0 & 1
                    \end{pmatrix}
                    + \frac{N+2}{144\,\pi^3}\,\lambda\,h
                    \begin{pmatrix}
                        -\frac{18\,(N+10)}{N+2} & 0 & 0 & 0 \\
                        0 & 0 & 1 & -1 \\
                        0 & 1 & -1 & -2 \\
                        0 & -1 & -2 & -1
                    \end{pmatrix}
                    + \frac{N+2}{2304\,\pi^4}\,\lambda^2
                    \begin{pmatrix}
                        -\frac{(N+8)^2}{N+2} & 0 & 0 & 0 \\
                        0 & 2 & -1 & 1 \\
                        0 & -1 & 2 & 1 \\
                        0 & 1 & 1 & 2
                    \end{pmatrix}
                \,\right] \\
            &\qquad
                + \frac{N+2}{1728\,\pi^3}\,\lambda\,h
                \begin{pmatrix}
                    -\frac{144\,(N+5)}{N+2} & 0 & -\frac{3}{\pi^2}\,M^{-\epsilon} & 0 \\
                    0 & -18 & 10 & 2 \\
                    0 & -6 & -56 & -16 \\
                    0 & 6 & -16 & -56
                \end{pmatrix} 
                \\
            &\qquad
                + \frac{N+2}{27648\,\pi^4}\,\lambda^2
                \begin{pmatrix}
                    -\frac{54\,(3\,N+14)}{N+2} & -\frac{3}{\pi^2}\,M^{-\epsilon} & 0 & -\frac{3}{\pi^2}\,M^{-\epsilon} \\
                    \frac{16\,\pi^2\,(N-16)}{N+2}\,M^{\epsilon} & -14 & 7 & -7 \\
                    \frac{16\,\pi^2\,(N+20)}{N+2}\,M^{\epsilon} & 1 & -8 & -7 \\
                    -\frac{16\,\pi^2\,(N+20)}{N+2}\,M^{\epsilon} & -1 & -7 & -8
                \end{pmatrix} \ .
    \end{aligned}
\end{align}
The factors $M^{\pm\epsilon}$ account for the difference between the classical dimension $4-2\,\epsilon$ of $(\hphi^2)^2$ and that of the other operators, $4-\epsilon$.
The mixing between $(\hphi^2)^2$ and the bilinear operators starts at second order in the couplings.
The coefficients of the anomalous dimension matrix are
\begin{align}
    \gamma_1
        =
            \frac{1}{3\,(N+8)}
            \begin{pmatrix}
                6\,(N+20) & 0 & 0 & 0 \\
                0 & 2\,(N+2) & -(N+2) & N+2 \\
                0 & -(N+2) & 2\,(N+20) & N+2 \\
                0 & N+2 & N+2 & 2\,(N+20)
            \end{pmatrix} \ ,
    \qquad
    \gamma_2
        =
            \begin{pmatrix}
                a & {\bf b}^{T} \\
                {\bf c} & {\bf m}
            \end{pmatrix} \ ,
\end{align}
where
\begin{align}
    \begin{aligned}
        a
            &=
                -\frac{35\,N^2+398\,N+1664}{(N+8)^3} \ , \\
        {\bf b}
            &=
                -\frac{3\,(N+2)}{4\,\pi^2\,(N+8)^2}
                \begin{pmatrix}
                    1 \\
                    2 \\
                    1
                \end{pmatrix} \ ,
        \qquad
        {\bf c}
            =
                \frac{4\,\pi^2}{3\,(N+8)^2}
                \begin{pmatrix}
                    N-16 \\
                    N+20 \\
                    -(N+20)
                \end{pmatrix} \ , \\
        {\bf m}
            &=
                \frac{N+2}{6\,(N+8)^3}
                \begin{pmatrix}
                    -2\,(7\,N+116) & 3\,(3\,N+44) & 15\,(N+4) \\
                    -(29\,N+172) & -6\,(3\,N-16) & -3\,(7\,N+76) \\
                    29\,N+172 & -3\,(7\,N+76) & -6\,(3\,N-16)
                \end{pmatrix} \ .
    \end{aligned}
\end{align}

The rotation matrix in \eqref{eq:g_gamma_D_expansions} is determined by \eqref{eq:R0_solution} and \eqref{eq:R1_solution}.
With the rows corresponding to $\hO_A$, $\hO_-$, the descendant $\hat\partial^2[\hphi^2]$, and $\hO_+$, it is given by
\begin{align}\label{eq:surface_R_scalar}
    R
        =
            \begin{pmatrix}
                1+\epsilon & \epsilon\,r_{112} & \epsilon\,r_{113} & \epsilon\,r_{114} \\
                \epsilon\,r^{(3)}_- & 1+\epsilon & \rho_-+\epsilon\,r^{(1)}_- & -\rho_-+\epsilon\,r^{(2)}_- \\
                0 & 0 & 2\,(1+\epsilon) & 2\,(1+\epsilon) \\
                \epsilon\,r^{(3)}_+ & 1+\epsilon & \rho_++\epsilon\,r^{(1)}_+ & -\rho_++\epsilon\,r^{(2)}_+
            \end{pmatrix}
            +
            O(\epsilon^2) \ ,
\end{align}
where $S_{\hO}$ and $\rho_\pm$ are defined in \eqref{eq:surface_rho} and
\begin{align}\label{eq:surface_r_scalar}
    \begin{aligned}
        r_{112}
            &=
                -\frac{(N+2)(N+56)}{8\,\pi^2\,(N+8)(13\,N+296)} \ ,
        \qquad
        r_{113}
            =
                -\frac{3\,(N+2)(N+32)}{4\,\pi^2\,(N+8)(13\,N+296)} \ , \\
        r_{114}
            &=
                -\frac{(N+2)(7\,N+104)}{8\,\pi^2\,(N+8)(13\,N+296)} \ , \\
        r^{(1)}_\pm
            &=
                \frac{1}{8\,(N+2)(N+8)}\left[\,N^2-114\,N+20\mp\frac{7\,N^3-28\,N^2+1304\,N-248}{\sqrt{S_{\hO}}}\,\right] \ , \\
        r^{(2)}_\pm
            &=
                -\frac{1}{8\,(N+2)(N+8)}\left[\,3\,N^2-82\,N+76\mp\frac{5\,N^3-24\,N^2+1056\,N-776}{\sqrt{S_{\hO}}}\,\right] \ , \\
        r^{(3)}_\pm
            &=
                -\frac{2\,\pi^2\left[\,5\,(N^2-50\,N-752)\mp3\,(7\,N+104)\sqrt{S_{\hO}}\,\right]}{(N+2)(N+8)(13\,N+296)} \ .
    \end{aligned}
\end{align}
The third row gives the descendant with the normalization $(1+\epsilon)\,\hat\partial^2[\hphi^2]$.

\bibliographystyle{JHEP}
\bibliography{DCFT}

\end{document}